\documentclass[11pt]{article}

\usepackage{color, amsmath, amssymb, amsbsy, graphicx, bm}
\usepackage{amsthm}
\usepackage[top=1in, bottom=1in, left=1in, right=1in]{geometry}
\RequirePackage[numbers]{natbib}
\RequirePackage[colorlinks,allcolors=blue,urlcolor=blue]{hyperref} 
\usepackage{setspace}
\usepackage{booktabs}
\usepackage{algorithm}
\usepackage{algorithmicx}
\usepackage{algpseudocode}
\usepackage[dvipsnames]{xcolor}
\newcommand{\indep}{\mathrel{\perp\!\!\!\perp}}

\graphicspath{{./art/}}

\DeclareMathOperator*{\argmin}{arg\,min}

\def \hat{\widehat}

\def \cov{ \mathbb{C}\mathrm{ov} }

\def \var{ \mathbb{V}\mathrm{ar} }

\def \Prob{ \mathbb{P} }
\def \Expectation{ \mathbb{E} }

\def \Indicator{ \mathbf{1} }

\newtheorem{assumption}{Assumption} 
\newtheorem{theorem}{Theorem}
\newtheorem{lemma}{Lemma}

\newtheorem{remark}{Remark}

\theoremstyle{definition}

\allowdisplaybreaks
\begin{document}
\pagenumbering{gobble}
	\title{Language Model Enhanced Adaptive Designs for Power and Participant Welfare}
    \author{%
  \makebox[\textwidth]{\normalsize
    Yanping Li$^{1}$\hfill
    Waverly Wei$^{2}$\hfill
    Xinrui Ruan$^{1}$\hfill
    Xinwei Ma$^{3}$\hfill
    Xiudi Li$^{1}$\thanks{%
  \protect\parbox[t]{\dimexpr\linewidth-1.8em\relax}{%
    \raggedright
    Xiudi Li and Jingshen Wang are co-corresponding authors.\\
    Emails: \href{mailto:xiudil@berkeley.edu}{xiudil@berkeley.edu}, \href{mailto:jingshenwang@berkeley.edu}{jingshenwang@berkeley.edu}.%
  }%
}\hfill
    Jingshen Wang$^{1}$\footnotemark[1]%
  }\\[0.6em]
  \small $^{1}$UC Berkeley\quad
  $^{2}$University of Southern California\quad
  $^{3}$UC San Diego
}
	\date{
 \vspace{0.5cm}
}
		\maketitle

\begin{abstract}
Rich baseline information offers opportunities to improve statistical power and participant welfare in adaptive clinical trials, but realizing these gains with limited trial data while preserving valid inference remains challenging. We propose \underline{L}anguage model \underline{E}nhanced \underline{A}daptive designs for \underline{P}ower and participant welfare (LEAP), which combines arm-specific large language model (LLM) predictions with regression adjustment and covariate-adjusted response-adaptive randomization. LEAP tailors these predictions to the trial population through few-shot in-context learning or retrieval-augmented generation, combining pretrained knowledge with examples from earlier trial participants. Reusing adaptively collected trial records, however, creates dependence between LLM prediction, allocation, and estimation, which participant-specific retrieval further complicates. Through a U-statistic-like representation of averaged predictions, we establish adjustment stability, allocation convergence, asymptotic normality of the treatment effect estimators, and consistent variance estimation under regularity conditions. We further characterize four layers of efficiency and welfare gains associated with LLM prediction, adaptive design, few-shot learning, and retrieval. In BRIGHTEN-calibrated simulations, LEAP with few-shot learning reduces the estimated variance by $26.41\%$ under the statistical efficiency objective and the optimized unfavorable-outcome risk by $14.80\%$ under the precision-constrained participant welfare objective, relative to the corresponding regression-adjusted benchmark. LEAP with RAG increases these reductions to $33.20\%$ and $19.50\%$, respectively.

\bigskip

\end{abstract}

\clearpage
\pagenumbering{arabic}

\section{Introduction}

\subsection{Motivation}

Modern clinical trials often collect rich baseline information during screening and enrollment to assess participants' eligibility and characterize their health status. This information includes medical and family histories, previous treatments, laboratory results, and symptom assessments. In response-adaptive designs, treatment allocation can be updated as participants enroll and outcomes from earlier participants become available. Baseline information often guides these allocation decisions and informs the final analysis of treatment effects. To illustrate the breadth of baseline data collected in clinical trials, the phase 2 Rudi Kundini, Pamoja Kundini (RKPK) trial of cash incentives and counseling to improve retention in HIV care in Tanzania \citep{kadota2024rudi} collected data from 692 participants through a 208-item baseline survey covering depression and anxiety scales, household assets, and clinic travel costs, as well as 18 medical record fields, including CD4 counts and antiretroviral treatment history. Some trials also collect open-ended responses. For example, the BRIGHTEN depression studies collected free-text responses about participants’ motivation for app use alongside measures of depression, anxiety, and functional impairment \citep{pratap2022real}. 

A central statistical challenge is to use this rich baseline information to improve both adaptive treatment allocation and treatment effect estimation while preserving valid inference when the available trial data are limited. This is because even for structured data, the number of available variables may be large relative to the trial sample size. Including too many variables in conventional regression adjustment can lead to overfitting and unstable estimates \citep{bloniarz2016lasso,cattaneo2018inference,cattaneo2019twostep,lei2021regression}. Unstructured data, such as free-text responses and clinical notes, present an additional challenge because they must be represented in a form suitable for statistical analysis \citep{fortin2018harmonization, savova2010mayo, van2017computational, yu2018enabling}. Depending on the approach, the resulting representations may further increase the number of covariates. 

Despite these challenges, effective use of rich baseline information could improve trial analysis and design in at least two ways. \textit{First}, as documented in the existing literature \citep{tsiatis2008covariate,YeShaoYiZhao2023JASA}, adjusting for baseline characteristics that are prognostic of trial outcomes can improve the precision of treatment effect estimates and increase statistical power. \textit{Second}, clinical trials often enroll participants over time, so outcomes from earlier participants may become available while new participants are still being enrolled. Rich baseline information and accumulated outcomes can then jointly guide treatment allocation as the trial progresses. For example, within a subgroup of participants, allocating more participants to the treatment arm with greater outcome variability after adjusting for baseline information can improve the precision of the treatment effect estimate and thereby increase power \citep{hu2006theory,zhang2007asymptotic}. Alternatively, allocating more participants to the arm with a lower risk of unfavorable outcomes can improve participant welfare. These approaches are examples of covariate-adjusted response-adaptive randomization (CARA) \citep{hu2015unified}. 

Recent advances in large language models (LLMs) offer new ways to incorporate rich baseline information into clinical trial analysis and design, even with limited sample sizes. LLMs can draw on knowledge acquired during pretraining to supplement the information available from trial participants. Their expanding context windows also allow them to combine structured and unstructured baseline information with examples from earlier participants to generate flexible outcome predictions. This opportunity is especially relevant to adaptive designs since early allocation decisions must be made using data from a substantially smaller sample than will be available at the end of the trial.  

Realizing these benefits requires a statistical framework that accounts for both imperfect LLM predictions and the adaptive reuse of trial data. Predictions built from earlier participants guide later treatment assignments, creating dependence between prediction, allocation, and the data used for final analysis. To address these challenges, we propose LEAP (\underline{L}anguage model \underline{E}nhanced \underline{A}daptive designs for \underline{P}ower and participant welfare). The framework makes three main contributions:
\begin{itemize}
\item \textit{LEAP customizes few-shot learning and retrieval-augmented generation (RAG) to make LLM predictions more relevant to the trial population and each incoming participant}. Although pretrained LLMs contain broad knowledge, their predictions may not reflect the population, treatment arms, or outcomes of the trial. Few-shot learning uses examples from earlier participants in the same treatment arm and stratum to provide trial-specific information, and RAG retrieves records of participants with similar baseline characteristics, along with relevant external knowledge to tailor the context to the incoming participant. These strategies aim to strengthen the prognostic value of LLM predictions with the limited trial data available.
    
\item \textit{LEAP stabilizes noisy LLM predictions through averaging and uses their U-statistic-like structure to analyze dependence from shared few-shot and RAG examples}. Both approaches incorporate examples from earlier trial participants, and the same examples may inform predictions for different participants. To account for this dependence, we average predictions over repeatedly sampled sets of examples. The resulting U-statistic-like structure allows us to establish stability of the prediction-based adjustment under suitable conditions. Averaging also reduces variability from example selection and LLM generation.

\item \textit{LEAP provides valid inference and performance guarantees despite potentially biased and dependent LLM predictions}. LEAP incorporates the customized LLM predictions as regression-adjustment covariates and updates treatment allocation through covariate-adjusted response-adaptive randomization (CARA). Under our regularity conditions, LLM-based adjustment is asymptotically at least as efficient as adjustment using structured covariates alone under the same treatment allocation. These precision gains can also expand the set of allocations that meet a prespecified precision requirement, allowing lower unfavorable-outcome risk. To identify the sources of these gains, we decompose them into four layers associated with LLM prediction, adaptive design, few-shot learning, and RAG.
\end{itemize}

We illustrate LEAP in simulations calibrated to the BRIGHTEN depression studies, using synthetic participant profiles that combine structured baseline measurements and free-text information. The study compares the few-shot and RAG implementations with regression adjustment and zero-shot LLM predictions under the statistical efficiency and participant welfare objectives. The results illustrate gains in estimation precision and reductions in unfavorable outcomes under the respective objectives, while also showing the additional computational demands of retrieval. 

The rest of the paper unfolds as follows. After reviewing related work in Section~\ref{Section:Related literature}, we introduce the LEAP framework in Section~\ref{Section:Main Framework and Overview of Results} and detail its implementation for two-arm trials in Section~\ref{Section:CARA with Few-Shot Learning Informed Regression Adjustment}. The extension to multiple treatment arms in Section~\ref{Section:Extension to Multiple Treatment Arms} provides the setting for the theoretical analysis in Section~\ref{Section:Theoretical Investigations}, which establishes large-sample properties and characterizes efficiency and welfare gains. We then examine finite-sample performance through the BRIGHTEN-calibrated simulations in Section~\ref{Section:Numerical Evidence}, before concluding with directions for future research in Section~\ref{Section:Conclusion}.

\subsection{Related literature}
\label{Section:Related literature}

The proposed LEAP framework extends the literature on covariate adjustment in randomized trials. Recent methodological developments have advanced covariate adjustment along several directions. These include generalized Oaxaca--Blinder estimators and calibration procedures that provide efficiency guarantees for nonlinear adjustment \cite{cohen2024no,guo2023generalized}. Methods incorporating high-dimensional covariates have also been developed using regularization, machine learning, and data-adaptive covariate selection \cite{bloniarz2016lasso,lei2021regression,liu2026coadvise,wager2016high}, while an alternative approach learns an outcome prediction model from external data and adjusts for the resulting prediction score \cite{schuler2022increasing}. Another line of work extends covariate adjustment methods to accommodate covariate-adaptive randomization \cite{BannickShaoLiuDuYiYe2025Biometrika,YeShaoYiZhao2023JASA}. In contrast to these works, LEAP uses LLM outcome predictions constructed through few-shot in-context learning or RAG not only to improve treatment effect estimation in the final analysis, but also to adapt treatment allocation throughout the trial.

A related line of work uses LLMs and other foundation models to construct outcome predictions from patient information. LLMs have been studied for clinical risk and outcome prediction using structured and unstructured data \cite{chung2024large,jiang2023health,zhu2024prompting}, including few-shot prediction of individual treatment response using randomized controlled trial data \cite{ahn2026large}. Foundation-model-generated outcome predictions have also been incorporated into the analysis of randomized experiments to improve statistical efficiency \cite{de2025efficient,ruan2025can}. By contrast, LEAP uses LLM predictions to update treatment allocation during a CARA trial.

LEAP is also related to retrieval-augmented generation and retrieval-based in-context learning. External knowledge retrieval provides context beyond pretrained model knowledge \cite{lewis2020retrieval}, while demonstration retrieval selects relevant examples using similarity measures or trained retrieval models \cite{liu2022makes,rubin2022learning}. Related work also samples demonstrations from sets of similar examples \cite{adolphs2021query}. LEAP with RAG combines external knowledge with examples retrieved from accumulated trial data to predict outcomes for incoming participants.

LEAP also builds on the literature on response-adaptive randomization and CARA designs \cite{hu2006theory,ma2026covariate,wei2023fair,zhang2007asymptotic}. More recent work incorporates machine-learning predictions or surrogate outcomes into adaptive treatment allocation \cite{fan2025sloaci,park2025margo,shi2024using,wang2022application}. A key distinction in LEAP is its use of accumulated trial data as in-context examples, with retrieval further selecting external knowledge and participant examples relevant to incoming participants. The resulting dependence between predictions, treatment allocation, and trial history creates new challenges for establishing theoretical guarantees, which we address by developing the corresponding large-sample theory.

\section{Overview and Key Components of LEAP}
\label{Section:Main Framework and Overview of Results}

We introduce CARA and its challenges, followed by an overview of LEAP and its key components for two-arm trials. Section~\ref{Section:Extension to Multiple Treatment Arms} presents the extension to multiple arms.

\subsection{CARA designs and opportunities for information borrowing}

A classical CARA setup typically uses a small set of structured covariates, such as age and gender, to guide treatment allocation. Consider a two-arm CARA trial with $T$ stages, $n_t$ participants enrolled at stage $t$, and cumulative sample sizes $N_t=\sum_{s=1}^t n_s$, where $N_T=N$. Participant $(i,t)$ has low-dimensional structured covariates $X_{it}\in\mathbb R^p$ and belongs to a prespecified stratum $Z_{it}\in\{1,\ldots,J\}$. Let $D_{it}\in\{0,1\}$ indicate treatment assignment and $Y_{it}(d)$ denote the potential outcome under arm $d$. Under the stable unit treatment value assumption (SUTVA), $Y_{it}=D_{it}Y_{it}(1)+(1-D_{it})Y_{it}(0)$. The average treatment effect (ATE) is
\begin{align*}
\tau
=
\Expectation[Y_{it}(1)-Y_{it}(0)]
=
\sum_{j=1}^Jp_j\tau_j,
\end{align*}
where $p_j=\Prob(Z_{it}=j)$ and $\tau_j=\Expectation[Y_{it}(1)-Y_{it}(0)\mid Z_{it}=j]$.

Treatment allocation is updated within each stratum using trial history to improve statistical efficiency or participant welfare. The trial history $\mathcal H_{t-1}$ includes observed participant records, stored predictions, and other algorithmic quantities from earlier stages. At stage $t$, participants in stratum $j$ are randomized with a common treatment probability $\hat e_{t,j}=\Prob(D_{it}=1\mid Z_{it}=j,\mathcal H_{t-1})$. Following the optimization framework of \citet{wei2025adaptive}, allocation updates optimize a prespecified objective over rules $\bm e=(e_1,\ldots,e_J)^\top$ in $\mathcal E_\delta=\{\bm e:\delta\le e_j\le1-\delta,\ j=1,\ldots,J\}$, where $0<\delta<1/2$ keeps assignment probabilities for both arms bounded away from zero \citep{ma2020robust}. Here, the allocation objective is either to minimize the asymptotic variance of the final ATE estimator or to minimize unfavorable-outcome risk subject to a precision constraint.

In an era of increasingly rich patient data, a central challenge is how to extend the classical CARA setup to make effective use of all available baseline information and an expanding trial history while outcome evidence remains limited. Beyond the low-dimensional covariates $X_{it}$, trials may collect additional structured measurements as well as unstructured records, such as clinical notes and free-text responses. Let $L_{it}$ denote this additional observed baseline information and write $V_{it}=(X_{it},L_{it},Z_{it})$ for the full baseline profile. As the trial progresses, participant records and outcomes accumulate under allocation rules updated from earlier data, providing a growing source of information for subsequent allocation and final treatment effect estimation.

Extending classical CARA designs beyond a small set of structured covariates requires a way to incorporate high-dimensional measurements and unstructured patient records with a limited patient sample size. These data may improve treatment effect estimation and allocation, but their inclusion alone does not ensure such gains. Fitting models with many variables can be unstable when few outcomes have been observed, particularly early in a trial, while unstructured records require suitable representations for statistical analysis. The challenge is to use rich baseline information for outcome prediction without relying on a complex model fitted solely to limited trial data.

The dynamic nature of CARA and the emergence of LLMs create an opportunity to improve how CARA borrows information across participants. Through in-context learning, LLMs can combine pretrained knowledge and an incoming participant's baseline profile with examples from the growing trial history to construct arm-specific predictions. Within each stratum and treatment arm, examples with baseline profiles similar to the incoming participant's may provide more relevant context for prediction. Retrieved external knowledge can further supplement this context. The resulting predictions can enter regression adjustment for both treatment effect estimation and subsequent CARA allocation updates.

However, borrowing information across participants for outcome prediction and allocation updates in CARA creates further challenges for valid treatment effect estimation. Predictions depend on earlier assignments and outcomes, then inform allocation updates that affect which arm-specific outcomes become available for future predictions. Retrieval further makes example selection and external context participant-specific, while demonstration sampling and LLM prediction add randomness. LEAP adapts the construction and use of LLM predictions to address these challenges in adaptive designs.

\subsection{Key components of LEAP and how they address the challenges}

Our proposed LEAP framework extends classical CARA beyond a small set of structured covariates by using arm-specific LLM predictions in regression adjustment for allocation updates and ATE estimation. The two key components are customized few-shot learning and customized retrieval-augmented generation (RAG).

\begin{enumerate}
\item \textbf{Customized few-shot learning with LEAP.}
We borrow information across participants by using earlier trial examples to construct arm-specific predictions for incoming participants. Eligible examples come from earlier participants in the same stratum who were assigned to arm $d$ and whose outcomes have been observed. When at least $M$ participants are eligible, we independently sample $B$ demonstration sets $\mathcal S_{it,b}(d)$ of the prespecified size $M$, uniformly without replacement within each set. Each set is ordered uniformly at random and combined with the incoming participant's full baseline profile to generate a prediction without retrieved external context. To reduce variability from demonstration sampling and LLM prediction, we average the resulting predictions,
\begin{align}
\{V_{it},d,\mathcal H_{t-1}\}
&\xrightarrow{\;\texttt{Sample}\;}
\{V_{it},d,\mathcal S_{it,b}(d)\}
\nonumber\\
&\xrightarrow[\texttt{LLM prediction}]{\texttt{Serialization}}
\widetilde Y_{it,b}(d)
\xrightarrow[\texttt{Aggregation}]{\texttt{Resampling}}
\widetilde Y_{it}(d)
=
\frac{1}{B}\sum_{b=1}^{B}\widetilde Y_{it,b}(d).
\label{eq:few-shot-single-prediction}
\end{align}

\item \textbf{Customized RAG with LEAP.}
RAG further tailors the prompt context to the incoming participant through demonstration and external knowledge retrieval. We restrict the eligible examples described above to participants whose baseline similarity to $V_{it}$ meets a prespecified threshold and use a fixed deterministic rule based on $V_{it}$ and $d$ to retrieve external context $\mathcal K_{it}(d;V_{it})$ from a fixed knowledge base $\mathcal K$. When at least $M$ participants remain eligible, we independently sample $B$ demonstration sets using the same sampling and ordering rules, then generate and average their predictions,
\begin{align}
\{V_{it},d,\mathcal H_{t-1},\mathcal K\}
&\xrightarrow[\texttt{Sample}]{\texttt{Retrieve}}
\{V_{it},d,\mathcal S_{it,b}(d;V_{it}),
\mathcal K_{it}(d;V_{it})\}
\nonumber\\
&\xrightarrow[\texttt{LLM prediction}]{\texttt{Serialization}}
\widetilde Y_{it,b}(d)
\xrightarrow[\texttt{Aggregation}]{\texttt{Resampling}}
\widetilde Y_{it}(d)
=
\frac{1}{B}\sum_{b=1}^{B}\widetilde Y_{it,b}(d).
\label{eq:retrieval-single-prediction}
\end{align}
Retrieval may improve outcome predictions by selecting relevant context but requires additional computation. Below, we suppress the explicit dependence of the demonstration sets and retrieved context on $V_{it}$.
\end{enumerate}

\noindent\textit{How does LEAP use all available baseline information with limited trial data?}
Drawing on pretrained knowledge and trial examples, LLMs summarize each participant's full baseline profile, including high-dimensional measurements and unstructured records, in two arm-specific outcome predictions. Together with $X_{it}$, these predictions form a low-dimensional adjustment vector. This construction allows rich baseline information to inform CARA allocation updates and ATE estimation without fitting a high-dimensional outcome model solely to limited trial data.

\par\medskip\noindent
\textit{How does LEAP borrow information across participants while preserving valid inference?}
Dependence from borrowing information across participants is analyzed using the U-statistic-like structure of aggregated predictions. Aggregation reduces variability from demonstration sampling and LLM prediction. This structure helps us study how adaptively collected data and retrieval based on the incoming participant's baseline profile affect predictions. Under the regularity conditions in Section~\ref{Section:Theoretical Investigations}, this analysis establishes adjustment stability and supports results on treatment allocation and ATE estimation.

\begin{figure}[ht]
\centering
\includegraphics[width=0.95\textwidth]{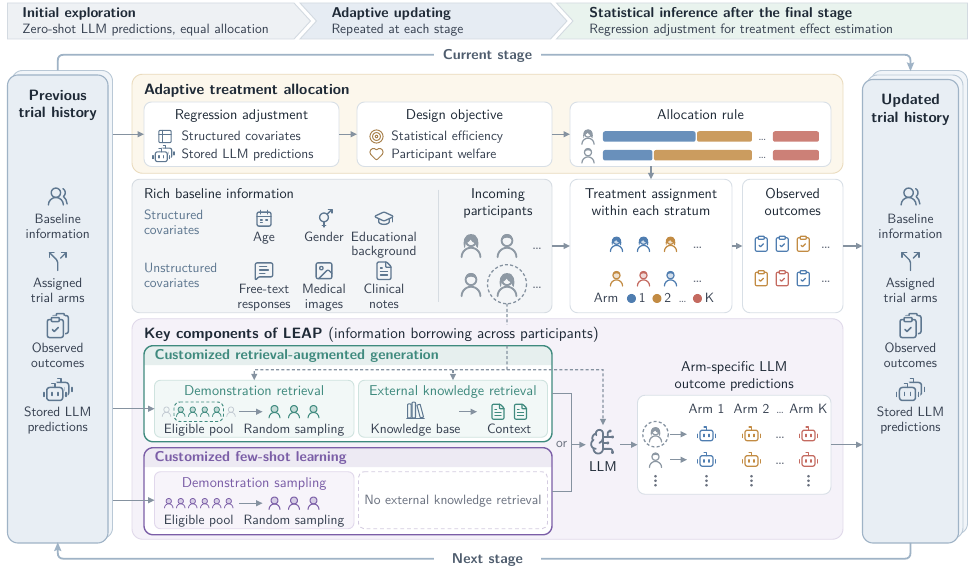}
\caption{Overview of the LEAP workflow.}
\label{fig:LEAP-overview}
\end{figure}

Figure~\ref{fig:LEAP-overview} summarizes the workflow. Section~\ref{Section:CARA with Few-Shot Learning Informed Regression Adjustment} gives the stagewise implementation.

\section{Stagewise Implementation of LEAP}
\label{Section:CARA with Few-Shot Learning Informed Regression Adjustment}

Having introduced the main components of LEAP, we now describe its stagewise implementation under two-arm CARA randomization. LEAP with either few-shot learning or RAG begins with an initial exploration period, then uses accumulated trial data to construct predictions for incoming participants and update treatment allocation rules.

\par\medskip\noindent\textbf{Initial exploration at stages $t=1,\ldots,T^{\mathtt{init}}$.}
Because few outcomes are available early in the trial, some stratum--arm cells may contain too few observed participants to form the required demonstration sets. We therefore begin with a short exploration period with pre-specified length $T^{\mathtt{init}}$, and in the current two-arm design, use the prespecified allocation probabilities $\hat e_{t,j}=1/2$ during this period. During exploration, we obtain arm-specific zero-shot LLM predictions $\widetilde Y_{it}(d)$ with $B=1$ and $\mathcal S_{it,1}(d)=\emptyset$, including retrieved external context only for RAG.
These predictions are generated before randomization, stored, and used as adjustment variables in subsequent analysis.

\par\medskip\noindent\textbf{Adaptive updating at stages $t=T^{\mathtt{init}}+1,\ldots,T$.}
At the beginning of stage $t$, we construct the eligible demonstration pool $\mathcal A_{it}(d)$ from $\mathcal H_{t-1}$. For participant $(i,t)$ in stratum $j=Z_{it}$ and target arm $d\in\{0,1\}$, the eligible pool for few-shot learning includes all earlier participants in the same stratum and arm whose outcomes have been observed.
Let $\operatorname{sim}(V,V_{it})$ denote the cosine similarity between fixed embeddings of an earlier participant's profile $V$ and the incoming profile $V_{it}$. RAG further restricts this pool to participants satisfying $\operatorname{sim}(V,V_{it})\geq\lambda$, where $-1\leq\lambda<1$ is prespecified. It also retrieves external context from $\mathcal K$ based on embedding similarity to $V_{it}$ using a prespecified rule. Thus, few-shot learning may be viewed as a special case of this construction with $\lambda=-1$ and no external knowledge retrieval.

Both few-shot learning and RAG use $M$ demonstrations per prompt, where $M$ is prespecified. When $|\mathcal A_{it}(d)|\ge M$, we construct $\widetilde Y_{it}(d)$ using $B$ independently sampled demonstration sets according to Eqs.~\eqref{eq:few-shot-single-prediction}--\eqref{eq:retrieval-single-prediction}. Each set contains $M$ participants sampled uniformly without replacement from $\mathcal A_{it}(d)$, and its demonstrations are ordered according to an independent uniform random permutation.
If fewer than $M$ participants in the stratum--arm cell have observed outcomes, both few-shot learning and RAG use their exploration zero-shot rules. Otherwise, if fewer than $M$ meet the similarity threshold, RAG uses the $M$ most similar participants with observed outcomes in that cell for a single prediction.

Before treatment assignment, we form and store the LEAP adjustment vector
\begin{align}
W_{it}
=
\left(
X_{it}^{\top},
\widetilde Y_{it}(0),
\widetilde Y_{it}(1)
\right)^{\top}.
\label{eq:stagewise-adjustment-vector}
\end{align}
Each $W_{it}$ remains fixed in all subsequent updates and in the final analysis. We fit a fully interacted linear regression within each stratum using data through stage $t-1$ and the previously stored adjustment vectors,
\begin{align}
Y_{is}
\sim
\alpha_j
+
\tau_j D_{is}
+
\beta_j^{\top}W_{is}
+
\gamma_j^{\top}D_{is}(W_{is}-\bar W_{t-1,j}),
\quad
Z_{is}=j,\ s=1,\ldots,t-1.
\label{eq:leap_working_model}
\end{align}
Here, $\bar W_{t-1,j}$ is the sample mean of the stored adjustment vectors in stratum $j$ through stage $t-1$. Let $(\hat\alpha_{t-1,j},\hat\tau_{t-1,j},\hat\beta_{t-1,j},\hat\gamma_{t-1,j})$ denote the estimated coefficients, and let $\hat\varepsilon_{is}$ denote the corresponding residual. For arm $d$, define the estimated within-arm residual variance as
\begin{align}
\hat S_{t-1,j,d}^{2}
=
\frac{
\sum_{s=1}^{t-1}
\sum_{i=1}^{n_s}
\Indicator(Z_{is}=j,D_{is}=d)
\hat\varepsilon_{is}^{2}
}{
\sum_{s=1}^{t-1}
\sum_{i=1}^{n_s}
\Indicator(Z_{is}=j,D_{is}=d)
},
\quad
d\in\{0,1\},\ j\in\{1,\ldots,J\}.
\label{eq:leap_residual_variance}
\end{align}
These estimates are used to determine the stage-$t$ allocation under either statistical efficiency or participant welfare.

To describe the corresponding oracle rules and their implementation, we first introduce the population counterparts of the estimated adjustment quantities. Let $W_{it}^{*}$ denote the population-level adjustment vector and let $\Sigma_{W,j}$ denote its covariance matrix within stratum $j$. Let $S_{j,d}^{2}$ and $\gamma_j^*$ denote the population residual variance and treatment--covariate interaction coefficient corresponding to the probability limits of $\hat S_{t-1,j,d}^{2}$ and $\hat\gamma_{t-1,j}$, respectively. These population quantities are defined formally in Section~\ref{Section:Theoretical Investigations}.

\textit{\textbf{Objective I. Statistical efficiency.}}
Under the statistical efficiency objective, the allocation minimizes the asymptotic variance of the final ATE estimator. The oracle allocation rule is defined as
\begin{align}
\bm e^{\mathrm I}
=
\argmin_{\bm e\in\mathcal E_\delta}
\mathcal V(\bm e).
\label{eq:objective-efficiency}
\end{align}
Here, $\mathcal V(\bm e)$ denotes the asymptotic variance of $\sqrt{N}(\hat\tau-\tau)$ under allocation $\bm e$, where $\hat\tau$ is the final regression-adjusted ATE estimator. Under the stated regularity conditions, this variance takes the form
\begin{align}
\mathcal V(\bm e)
=
\sum_{j=1}^{J}
p_j
\left[
\frac{S_{j,1}^{2}}{e_j}
+
\frac{S_{j,0}^{2}}{1-e_j}
+
(\gamma_j^*)^{\top}
\Sigma_{W,j}
\gamma_j^{*}
+
(\tau_j-\tau)^2
\right].
\label{eq:variance-functional}
\end{align}
To implement Eq.~\eqref{eq:objective-efficiency}, we construct the plug-in variance estimator $\widehat{\mathcal V}_{t-1}(\bm e)$ using data through stage $t-1$. Specifically,
we replace $p_j$, $S_{j,d}^2$, $\gamma_j^*$, $\Sigma_{W,j}$, $\tau_j$, and $\tau$
with $\hat p_{t-1,j}$, $\hat S_{t-1,j,d}^2$, $\hat\gamma_{t-1,j}$, $\hat\Sigma_{t-1,W,j}$, $\hat\tau_{t-1,j}$, and $\hat\tau_{t-1}=\sum_j\hat p_{t-1,j}\hat\tau_{t-1,j}$, respectively. Here, $\hat p_{t-1,j}=N_{t-1}^{-1}\sum_{s=1}^{t-1}\sum_{i=1}^{n_s}\Indicator(Z_{is}=j)$ is the empirical stratum proportion, and $\hat\Sigma_{t-1,W,j}$ is the within-stratum sample covariance matrix of the stored adjustment vectors.

The stage-$t$ allocation minimizes $\widehat{\mathcal V}_{t-1}(\bm e)$ over $\mathcal E_\delta$. Because the allocation-dependent part of Eq.~\eqref{eq:variance-functional} is separable across strata, the solution is the stratum-specific Neyman allocation truncated to the admissible interval,
\begin{align}
\hat e_{t,j}^{\mathrm I}
=
\Pi_{[\delta,1-\delta]}
\left(
\frac{
\hat S_{t-1,j,1}
}{
\hat S_{t-1,j,1}
+
\hat S_{t-1,j,0}
}
\right),
\quad
j=1,\ldots,J,
\quad T^{\mathtt{init}} < t\leq T,
\label{eq:allocation}
\end{align}
where $\hat S_{t-1,j,d}=\sqrt{\hat S_{t-1,j,d}^{2}}$ and $\Pi_{[\delta,1-\delta]}(\cdot)$ denotes truncation to $[\delta,1-\delta]$.

\textit{\textbf{Objective II. Participant welfare.}}
Under the participant welfare objective, the allocation favors trial arms with lower risk of unfavorable outcomes while maintaining a prespecified level of estimation precision. Let $\mathcal F$ denote the set of unfavorable outcomes and define $\mu_{j,d}^{\mathsf F}=\Prob\left(Y_{it}(d)\in\mathcal F\mid Z_{it}=j\right)$ for $d\in\{0,1\}$. The welfare-oriented oracle allocation rule solves
\begin{align}
\bm e^{\mathrm{II}}
\in
\argmin_{\bm e\in\mathcal E_\delta}
\sum_{j=1}^J
p_j
\left[
e_j\mu_{j,1}^{\mathsf F}
+
(1-e_j)\mu_{j,0}^{\mathsf F}
\right]
\quad
\text{subject to}
\quad
\mathcal V(\bm e)\le C.
\label{eq:objective-welfare}
\end{align}
Here, $C$ is a prespecified upper bound on the asymptotic variance.
To implement Eq.~\eqref{eq:objective-welfare}, we also estimate the unfavorable-outcome risk in each stratum and arm,
\begin{align}
\widehat\mu_{t-1,j,d}^{\mathsf F}
=
\frac{
\sum_{s=1}^{t-1}
\sum_{i=1}^{n_s}
\Indicator(Z_{is}=j,D_{is}=d,Y_{is}\in\mathcal F)
}{
\sum_{s=1}^{t-1}
\sum_{i=1}^{n_s}
\Indicator(Z_{is}=j,D_{is}=d)
}.
\label{eq:stagewise-unfavorable-risk}
\end{align}
Replacing the population quantities in Eq.~\eqref{eq:objective-welfare} with their estimates based on data through stage $t-1$ gives the stage-$t$ allocation,
\begin{align}
\widehat{\bm e}_{t}^{\mathrm{II}}
\in
\argmin_{\bm e\in\mathcal E_\delta}
\sum_{j=1}^J
\hat p_{t-1,j}
\left[
e_j\hat\mu_{t-1,j,1}^{\mathsf F}
+
(1-e_j)\hat\mu_{t-1,j,0}^{\mathsf F}
\right]
\quad
\text{subject to}
\quad
\widehat{\mathcal V}_{t-1}(\bm e)
\le
C_{t-1},
\label{eq:welfare-allocation-update}
\end{align}
where $C_{t-1}$ is the precision budget. If multiple minimizers exist, the procedure selects the welfare-optimal allocation with the smallest estimated asymptotic variance, with any remaining ties resolved by a prespecified deterministic rule. Finite-sample safeguards for unavailable plug-in quantities and, under Objective II, an empty estimated feasible set are specified in the Supporting Materials.

\begin{remark}\label{rem:procedure-comparison}
Different choices of the adjustment vector $W_{it}$ yield different covariate adjustment procedures. The same allocation construction above applies to all these procedures, and we use the superscript $\mathsf P\in\{\mathtt{DM},\mathtt{REG},\mathtt{ZS},\mathtt{LEAP}\}$ to distinguish them.
Specifically, the $\mathtt{DM}$ and $\mathtt{REG}$ procedures use $W_{it}=\emptyset$ and $W_{it}=X_{it}$, respectively. The $\mathtt{ZS}$ procedure augments $X_{it}$ with two arm-specific predictions from a fixed deterministic zero-shot rule without external knowledge.

For procedure $\mathsf P$, we fit the counterpart of Eq.~\eqref{eq:leap_working_model},
\begin{align*}
Y_{is}
\sim
\alpha_j
+
\tau_j D_{is}
+
\beta_j^{\top}W_{is}^{\mathsf P}
+
\gamma_j^{\top}D_{is}(W_{is}^{\mathsf P}-\bar W_{t-1,j}^{\mathsf P}),
\end{align*}
within stratum $j$ using data through stage $t-1$. Let $\hat\gamma_{t-1,j}^{\mathsf P}$ and $\hat S_{t-1,j,d}^{2,\mathsf P}$ denote the fitted interaction coefficient and within-arm residual variance, respectively. Let $W_{it}^{\mathsf P,*}$ denote the corresponding population-level adjustment vector. We denote the probability limits of $\hat\gamma_{t-1,j}^{\mathsf P}$ and $\hat S_{t-1,j,d}^{2,\mathsf P}$ as $t\to\infty$ by $\gamma_j^{\mathsf P,*}$ and $S_{j,d}^{2,\mathsf P}$, respectively, and let $\Sigma_{W,j}^{\mathsf P}$ denote the covariance matrix of $W_{it}^{\mathsf P,*}$ within stratum $j$. The asymptotic variance under procedure $\mathsf P$ and allocation $\bm e$ is
\begin{align}
\mathcal V^{\mathsf P}(\bm e)
=
\sum_{j=1}^{J}
p_j
\left[
\frac{S_{j,1}^{2,\mathsf P}}{e_j}
+
\frac{S_{j,0}^{2,\mathsf P}}{1-e_j}
+
(\gamma_j^{\mathsf P,*})^{\top}
\Sigma_{W,j}^{\mathsf P}
\gamma_j^{\mathsf P,*}
+
(\tau_j-\tau)^2
\right].\label{eq:procedure-variance}
\end{align}
The corresponding oracle allocation rules are denoted by $\bm e^{\mathsf P,\mathrm I}$ and $\bm e^{\mathsf P,\mathrm{II}}$, obtained by using $\mathcal V^{\mathsf P}(\bm e)$ in Eqs.~\eqref{eq:objective-efficiency} and~\eqref{eq:objective-welfare}, respectively.

Replacing the unknown quantities with estimates from that procedure's data through stage $t-1$ gives $\widehat{\mathcal V}_{t-1}^{\mathsf P}(\bm e)$. This criterion is then used to determine the allocation under the chosen objective.
\end{remark}

\begin{remark}
The precision budget $C_{t-1}$ in Eq.~\eqref{eq:welfare-allocation-update} may be prespecified or chosen relative to a benchmark estimator. For example, with \texttt{REG} as the benchmark, we may choose $C=(1+\kappa)\min_{\bm e\in\mathcal E_\delta}\mathcal V^{\mathtt{REG}}(\bm e)$ for a prespecified tolerance $\kappa>0$, where $\mathcal V^{\mathtt{REG}}(\bm e)$ is the asymptotic variance criterion for regression adjustment using only structured covariates. At stage $t$, we use $C_{t-1}=(1+\kappa)\min_{\bm e\in\mathcal E_\delta}\widehat{\mathcal V}_{t-1}^{\mathtt{REG}}(\bm e)$.
\end{remark}

\par\medskip\noindent\textbf{Statistical inference after stage $T$.}
After stage $T$, we refit the fully interacted regression within each stratum using all accrued data and the stored adjustment vectors,
\begin{align}
Y_{it}
\sim
\alpha_j
+
\tau_j D_{it}
+
\beta_j^{\top}W_{it}
+
\gamma_j^{\top}D_{it}(W_{it}-\bar W_{T,j}),
\quad Z_{it}=j,
\label{eq:tau_j estimation}
\end{align}
where $\bar W_{T,j}$ is the full-sample mean of $W_{it}$ within stratum $j$. Let $\hat\tau_j=\hat\tau_{T,j}$ denote the ordinary least squares (OLS) coefficient on $D_{it}$ in Eq.~\eqref{eq:tau_j estimation}. We estimate the overall treatment effect by weighting these coefficients by the observed stratum proportions,
\begin{align}
\hat\tau^{\mathtt{LEAP}}
=
\sum_{j=1}^J \hat p_j\hat\tau_j,
\quad
\hat p_j
=
\frac{1}{N}
\sum_{t=1}^T
\sum_{i=1}^{n_t}
\Indicator(Z_{it}=j).
\label{eq:tau-estimation}
\end{align}
A corresponding variance estimator is
\begin{align}
\hat\var\!\left(\hat\tau^{\mathtt{LEAP}}\right)
=
\frac{1}{N}
\sum_{j=1}^J
\hat p_j
\left[
\frac{\hat S_{T,j,1}^2}{\hat\pi_{T,j}}
+
\frac{\hat S_{T,j,0}^2}{1-\hat\pi_{T,j}}
+
\hat\gamma_{T,j}^{\top}
\hat\Sigma_{T,W,j}
\hat\gamma_{T,j}
+
(\hat\tau_{T,j}-\hat\tau^{\mathtt{LEAP}})^2
\right],
\label{eq:leap_cara_var}
\end{align}
where $\hat S_{T,j,d}^2$, $\hat\gamma_{T,j}$, and $\hat\tau_{T,j}$ are obtained from the full-sample regression, $\hat\Sigma_{T,W,j}$ is the within-stratum sample covariance matrix of the stored adjustment vectors, and $\hat\pi_{T,j}=\sum_{t=1}^T\sum_{i=1}^{n_t}\Indicator(Z_{it}=j)D_{it}/\sum_{t=1}^T\sum_{i=1}^{n_t}\Indicator(Z_{it}=j)$
is the realized treatment proportion in stratum $j$.

We summarize the full workflow in Algorithm~\ref{alg:leap}.

\begin{algorithm}[ht]
\caption{LEAP for Two-Arm CARA Designs}
\label{alg:leap}
\begin{algorithmic}[1]

\Require Stage sizes $\{n_t\}_{t=1}^T$, exploration length $T^{\mathtt{init}}$, number of demonstrations per prompt $M$, number of demonstration sets $B$, choice of few-shot learning or RAG, design objective, and, for RAG, similarity threshold $\lambda$ and external knowledge base $\mathcal K$

\Statex
\State \textbf{Initial exploration.}
\For{$t=1,\ldots,T^{\mathtt{init}}$}
    \State For each participant and arm, construct a zero-shot prediction without trial demonstrations, using baseline information and, for RAG, retrieved external context.
    \State Form and store the adjustment vector in Eq.~\eqref{eq:stagewise-adjustment-vector}.
    \State Randomize participants with $\hat e_{t,j}=e_{t,j}=1/2$ and observe the stage-$t$ outcomes.
\EndFor

\Statex
\State \textbf{Adaptive stages.}
\For{$t=T^{\mathtt{init}}+1,\ldots,T$}
    \State For each participant and arm, use $V_{it}$ and $\mathcal H_{t-1}$ to construct $\widetilde Y_{it}(d)$ using the chosen few-shot learning or RAG construction and the sampling and fallback rules described above. External knowledge is used only by RAG, including when it falls back to zero-shot prediction.
    \State Form and store the adjustment vector in Eq.~\eqref{eq:stagewise-adjustment-vector}.
    \State Determine the stage-$t$ allocation from $\mathcal H_{t-1}$ under the chosen design objective.
    \State Randomize participants using the stage-$t$ allocation and observe the stage-$t$ outcomes.
\EndFor

\Statex
\State \textbf{Statistical inference after stage $T$.}
\State Compute $\hat\tau^{\mathtt{LEAP}}$ using Eqs.~\eqref{eq:tau_j estimation}--\eqref{eq:tau-estimation} with the stored adjustment vectors, and estimate its variance using Eq.~\eqref{eq:leap_cara_var}.

\end{algorithmic}
\end{algorithm}

\section{Extension to Multiple Treatment Arms}
\label{Section:Extension to Multiple Treatment Arms}

We now extend the proposed LEAP framework to trials with multiple treatment arms. For a fixed $K\ge2$, let $D_{it}\in\{1,\ldots,K\}$ and $Y_{it}=Y_{it}(D_{it})$. Define the stratum-specific counterfactual mean outcomes $\mu_{j,d}=\Expectation[Y_{it}(d)\mid Z_{it}=j]$ and the overall counterfactual mean outcomes $\mu_d=\sum_{j=1}^Jp_j\mu_{j,d}$. Write $\bm\mu=(\mu_1,\ldots,\mu_K)^\top$. We consider a target estimand taking the form $\tau=\psi(\bm\mu)$ for a continuously differentiable scalar function $\psi$, which includes pairwise ATEs $\mu_d-\mu_{d'}$. We define the following set of admissible allocation probabilities
\begin{align*}
\mathcal E_{\delta,K}
=\left\{\bm e=(e_{j,d})_{j,d}:e_{j,d}\ge\delta,\
\sum_{d=1}^Ke_{j,d}=1,\ j=1,\ldots,J\right\},
\quad 0<\delta<1/K.
\end{align*}
The stagewise procedure in Section~\ref{Section:CARA with Few-Shot Learning Informed Regression Adjustment} applies to LEAP, with equal allocation $1/K$ during exploration. For both few-shot learning and RAG, LEAP constructs predictions separately for all $K$ arms and includes them alongside $X_{it}$ in $W_{it}$.

After the initial $T^{\mathtt{init}}$ stages of exploration, in stage $t$ with $t>T^{\mathtt{init}}$, we use data accrued during stages 1 to $t-1$ to update the treatment allocation probabilities. Specifically, within each stratum $j$, we fit the arm-specific regression
\begin{align}
Y_{is}
\sim
\alpha_{j,d}
+
\beta_{j,d}^{\top}(W_{is}-\bar W_{t-1,j}),
\quad
Z_{is}=j,\ D_{is}=d,\ s=1,\ldots,t-1,
\label{eq:multiarm-working-model}
\end{align}
where $\bar W_{t-1,j}$ is the sample mean of the adjustment vectors in stratum $j$ through stage $t-1$, pooling participants across treatment arms. For $K=2$, after relabeling the arms as $0$ and $1$, these fits reparameterize Eq.~\eqref{eq:leap_working_model}: $\hat\beta_{t-1,j,0}=\hat\beta_{t-1,j}$ and $\hat\beta_{t-1,j,1}=\hat\beta_{t-1,j}+\hat\gamma_{t-1,j}$, with $\hat\alpha_{t-1,j,1}-\hat\alpha_{t-1,j,0}=\hat\tau_{t-1,j}$. The fitted intercept $\hat\alpha_{t-1,j,d}$ provides the regression-adjusted estimate of $\mu_{j,d}$, and the corresponding within-arm residual variance $\hat S_{t-1,j,d}^2$ is defined analogously to Eq.~\eqref{eq:leap_residual_variance}. With the accrued stratum proportions $\hat p_{t-1,j}$, we further define $\hat\mu_{t-1,d}=\sum_{j=1}^J\hat p_{t-1,j}\hat\alpha_{t-1,j,d}$ and $\hat{\bm\mu}_{t-1}=(\hat\mu_{t-1,1},\ldots,\hat\mu_{t-1,K})^\top$.

We first consider the allocation under the statistical efficiency objective. Let $\bm V(\bm e)$ denote the limiting covariance matrix of $\sqrt N(\hat{\bm\mu}-\bm\mu)$ under allocation $\bm e$, given by
\begin{align}
\bm V(\bm e)
=
\sum_{j=1}^Jp_j\Bigg[
&\operatorname{diag}\left(
\frac{S_{j,1}^{2}}{e_{j,1}},
\ldots,
\frac{S_{j,K}^{2}}{e_{j,K}}
\right)
+(\bm\beta_j^{*})^\top
\Sigma_{W,j}
\bm\beta_j^{*}
+
(\bm\mu_j-\bm\mu)
(\bm\mu_j-\bm\mu)^\top
\Bigg].
\label{eq:leap-limit-covariance}
\end{align}
Here, $\bm\mu_j=(\mu_{j,1},\ldots,\mu_{j,K})^\top$, and $\bm\beta_j^*$ collects the arm-specific population regression slopes as columns. For $\bm\xi=\nabla \psi(\bm\mu)$, the limiting variance of $\sqrt N\{\psi(\hat{\bm\mu})-\psi(\bm\mu)\}$ under allocation $\bm e$ is $\mathcal V(\bm e)=\bm\xi^\top\bm V(\bm e)\bm\xi$. As in the two-arm setting, we estimate $\mathcal{V}(\bm e)$ by replacing all unknown population quantities with their estimates based on data accrued prior to stage $t$ and choose the stage-$t$ allocation to minimize the resulting plug-in variance estimator. This yields the following allocation rule
\begin{align}
\widehat{\bm e}_{t}^{\mathrm I}
\in
\argmin_{\bm e\in\mathcal E_{\delta,K}}
\sum_{j=1}^J
\hat p_{t-1,j}
\sum_{d=1}^K
\frac{
\hat\xi_{t-1,d}^{\,2}
\hat S_{t-1,j,d}^{2}
}{
e_{j,d}
},
\quad
\hat{\bm\xi}_{t-1}
=
\nabla \psi(\hat{\bm\mu}_{t-1}),
\label{eq:multiarm-allocation-update}
\end{align}
for $t=T^{\mathtt{init}}+1,\ldots,T$. In the absence of the lower-bound constraints $e_{j,d}\ge\delta$ and provided that the denominator is positive, the optimization in Eq.~\eqref{eq:multiarm-allocation-update} admits a closed-form solution
\begin{align}
\hat e_{t,j,d}^{\mathrm I}
=
\frac{
|\hat\xi_{t-1,d}|\hat S_{t-1,j,d}
}{
\sum_{d'=1}^K
|\hat\xi_{t-1,d'}|\hat S_{t-1,j,d'}
},
\quad
d=1,\ldots,K.
\label{eq:multiarm-neyman-allocation}
\end{align}
Therefore,
if the candidate allocation in Eq.~\eqref{eq:multiarm-neyman-allocation} falls inside the admissible set, it is also the solution to the optimization problem in Eq.~\eqref{eq:multiarm-allocation-update}. Otherwise, we need to solve the constrained optimization that minimizes the estimated variance over the admissible set $\mathcal E_{\delta,K}$.

Treatment allocation under the participant welfare objective also extends similarly. %
Specifically, the population welfare loss under allocation $\bm e$ is
\begin{align}
\mathcal L^{\mathsf F}(\bm e)
=
\sum_{j=1}^J
p_j
\sum_{d=1}^K
e_{j,d}\mu_{j,d}^{\mathsf F},
\label{eq:multiarm-welfare-loss}
\end{align}
where we recall that $\mu_{j,d}^{\mathsf F} =
\Prob
\left(
Y_{it}(d)\in\mathcal F
\mid Z_{it}=j
\right)$ is the arm-specific unfavorable outcome rate in stratum $j$ and can be estimated by the natural $K$-arm extension of Eq.~\eqref{eq:stagewise-unfavorable-risk}. Using the corresponding plug-in welfare and variance criteria based on the accrued data during stages 1 to $t-1$, the stage-$t$ allocation is obtained from
\begin{align}
\widehat{\bm e}_{t}^{\mathrm{II}}
\in
\argmin_{\bm e\in\mathcal E_{\delta,K}}
\widehat{\mathcal L}^{\mathsf F}_{t-1}(\bm e)
\quad
\text{subject to}
\quad
\widehat{\mathcal V}_{t-1}(\bm e)
\le
C_{t-1}.
\label{eq:multiarm-welfare-update}
\end{align}
As in the two-arm setting, the precision budget $C_{t-1}$ may be prespecified or chosen relative to the $\mathtt{REG}$ benchmark with, for example, $C_{t-1}=(1+\kappa)\min_{\bm e\in\mathcal E_{\delta,K}}\widehat{\mathcal V}_{t-1}^{\mathtt{REG}}(\bm e)$ and $\kappa>0$.

\par\medskip\noindent\textbf{Statistical inference after stage $T$.}
After the trial ends, we refit the arm-specific regressions using all accrued data. The final arm means are $\hat\mu_{d}^\mathtt{LEAP}=\hat\mu_{T,d}=\sum_{j=1}^J\hat p_j\hat\alpha_{T,j,d}$,
collected in $\hat{\bm\mu}^{\mathtt{LEAP}}$, and the final estimator is $\hat\tau^{\mathtt{LEAP}}=\psi(\hat{\bm\mu}^{\mathtt{LEAP}})$.
We collect the fitted coefficients from Eq.~\eqref{eq:multiarm-working-model} across all treatment arms within stratum $j$ by defining $\hat{\bm\alpha}_{T,j}=(\hat\alpha_{T,j,1},\ldots,\hat\alpha_{T,j,K})^\top$ and letting $\hat{\bm\beta}_{T,j}$ denote the matrix whose $d$th column is $\hat\beta_{T,j,d}$. With realized within-stratum arm proportions $\hat\pi_{T,j,d}$ and sample covariance $\hat\Sigma_{T,W,j}$ of the adjustment vectors, the covariance estimator is
\begin{align}
\widehat{\var}\left(\hat{\bm\mu}^{\mathtt{LEAP}}\right)
=
\frac{1}{N}
\sum_{j=1}^J
\hat p_j
\Bigg[
&\operatorname{diag}\left(
\frac{\hat S_{T,j,1}^2}{\hat\pi_{T,j,1}},
\ldots,
\frac{\hat S_{T,j,K}^2}{\hat\pi_{T,j,K}}
\right)
+
\hat{\bm\beta}_{T,j}^{\top}
\hat\Sigma_{T,W,j}
\hat{\bm\beta}_{T,j}
\nonumber\\
&+
(\hat{\bm\alpha}_{T,j}-\hat{\bm\mu}^{\mathtt{LEAP}})
(\hat{\bm\alpha}_{T,j}-\hat{\bm\mu}^{\mathtt{LEAP}})^\top
\Bigg].
\label{eq:multiarm-var}
\end{align}
Consequently, the delta-method variance estimator for $\hat\tau^{\mathtt{LEAP}}$ is
\begin{align}
\widehat{\var}(\hat\tau^{\mathtt{LEAP}})
=
\hat{\bm\xi}_T^\top
\widehat{\var}(\hat{\bm\mu}^{\mathtt{LEAP}})
\hat{\bm\xi}_T,
\quad
\hat{\bm\xi}_T
=
\nabla \psi(\hat{\bm\mu}^{\mathtt{LEAP}}).
\label{eq:multiarm-contrast-var}
\end{align}
Note that, when $K=2$ and $\psi(\bm\mu)=\mu_2-\mu_1$, this variance estimator reduces to Eq.~\eqref{eq:leap_cara_var} after relabeling the treatment arms.

\section{Theoretical Investigations}
\label{Section:Theoretical Investigations}

We study the multi-arm LEAP design under a fully adaptive asymptotic regime, where $T\to\infty$ while the stage sizes $n_t$ remain uniformly bounded. The two-arm design is included as a special case. We first state the assumptions used throughout the theoretical analysis. All proofs are provided in the Supporting Materials.

\begin{assumption}[Regularity conditions]
\label{ass:regularity}
The number of strata $J$, number of trial arms $K$, dimension of the structured covariates $p$, and number of demonstrations per prompt $M$
are fixed, and the prespecified stage sizes satisfy $1\le n_t\le\bar n<\infty$. Conditional on $\mathcal H_{t-1}$, $\{(V_{it},Y_{it}(1),\ldots,Y_{it}(K))\}_{i=1}^{n_t}$ are i.i.d. from a common population law, with $\Expectation\|X_{it}\|^4<\infty$ and $\max_{1\le d\le K}\Expectation|Y_{it}(d)|^4<\infty$. For every stratum $j$, $\Prob(Z_{it}=j)>0$ and $\Sigma_{W,j}^{\mathsf P}\succ0$ for $\mathsf P\in\{\mathtt{REG},\mathtt{ZS},\mathtt{LEAP}\}$, with the condition imposed on each LEAP implementation under consideration. Under Objective I, allocation consistency for procedure $\mathsf P$ requires $\sum_{d=1}^K\xi_d^2S_{j,d}^{2,\mathsf P}>0$ for every $j$, where $\xi_d$ is the $d$th component of $\bm\xi$.
Under Objective II with the $\mathtt{REG}$-relative budget, allocation consistency requires $\min_{\bm e\in\mathcal E_{\delta,K}}\mathcal V^{\mathtt{REG}}(\bm e)>0$.
\end{assumption}
\noindent Assumption~\ref{ass:regularity} ensures well-defined population regression adjustments and nondegenerate allocation objectives.

\begin{assumption}[Stagewise randomization]
\label{ass:predictability}
For every $t,j,d$, $\widehat e_{t,j,d}$ is $\mathcal H_{t-1}$-measurable, $\widehat e_{t,j,d}\ge\delta>0$, and $\sum_{d=1}^K\widehat e_{t,j,d}=1$. Conditional on $\mathcal H_{t-1}$, $\{V_{it}\}_{i=1}^{n_t}$, and $\{\widetilde Y_{it}(d)\}_{i,d}$,
the assignments $\{D_{it}\}_{i=1}^{n_t}$ are mutually independent and independent of $\{(Y_{it}(1),\ldots,Y_{it}(K))\}_{i=1}^{n_t}$, with conditional assignment probabilities $\widehat e_{t,Z_{it},d}$ for $d=1,\ldots,K$.
\end{assumption}
\noindent Assumption~\ref{ass:predictability} requires allocation probabilities to be determined by the preceding trial history and bounded away from zero, with independent randomization according to those probabilities.

For the next assumption, let $V$ be a generic random variable with the distribution $P_V$. For each arm $d$, let $O_1,\ldots,O_M$ be an i.i.d. sample drawn from the joint distribution $P_d$ of $(V,Y(d))$, with $(O_1,\ldots,O_M)$ independent of $V$. Write $\zeta_d(v;o_1,\ldots,o_M)$ for the numerical output obtained by applying the fixed LLM prediction rule directly to $\mathtt{Prompt}(v,d,\{o_1,\ldots,o_M\},\mathcal K(d;v))$, including external retrieval when used, prompt-order randomness, and numerical randomness.

\begin{assumption}[Demonstration selection and prediction regularity]
\label{ass:fs}
\leavevmode
\begin{enumerate}
\item[(a)] For RAG with the fixed similarity rule $\operatorname{sim}(\cdot,\cdot)$, the threshold $\lambda$ satisfies $\Prob\!\left\{\operatorname{sim}(V,v)\ge\lambda\mid Z=j\right\}\ge p_{\min}>0$ for every stratum $j$ and almost every $v\sim V\mid Z=j$.

\item[(b)] Given $\mathcal H_{t-1}$ and $\mathcal K$, the vectors $(V_{it},\{Y_{it}(d)\}_d,\{(\mathcal S_{it,b}(d),\widetilde Y_{it,b}(d))\}_{b,d})$ are i.i.d. across $i$. Moreover, $\{(\mathcal S_{it,b}(d),\widetilde Y_{it,b}(d))\}_{b,d}\indep\{Y_{it}(d)\}_d\mid V_{it},\mathcal H_{t-1},\mathcal K$. For each $(i,t,d)$, the replicate pairs $(\mathcal S_{it,b}(d),\widetilde Y_{it,b}(d))$ are i.i.d. across $b$ given $V_{it},\mathcal H_{t-1},\mathcal K$. Finally, $\widetilde Y_{it,b}(d)\indep\mathcal H_{t-1}\mid V_{it},\mathcal K_{it}(d),\mathcal S_{it,b}(d)$.

\item[(c)] For every arm $d$, $\sup_{i,t}\Expectation|\widetilde Y_{it}(d)|^4<\infty$ and $\Expectation|\zeta_{d}(V;O_1,\ldots,O_M)|^4<\infty$, where $V\sim P_V$ and $O_j \overset{\mathrm{i.i.d.}}{\sim} P_d$ independent of $V$, and the expectation also includes the additional randomness in LLM prediction. 
\item[(d)] $B\to\infty$ as $N\to\infty$, with no relative-rate restriction.
\end{enumerate}
\end{assumption}

\noindent Assumption~\ref{ass:fs}(a) ensures that, for each participant, a demonstration drawn from the same stratum has a uniformly positive probability of satisfying the similarity criterion. Part~(b) is readily satisfied under independent enrollment by independently sampling demonstrations and generating predictions using a fixed LLM rule based only on baseline information and the supplied prompt context. Part~(c) controls the fourth moments of stored predictions and single-prompt outputs. Part~(d) reduces variability from demonstration sampling and prediction randomness by increasing the number of replications.

\subsection{Large-sample properties of LEAP}

We first establish stability of the adjustment vector, then convergence of the allocation rules and valid treatment effect estimation under LEAP with either few-shot learning or RAG. For each arm $d$, let $f_d^*(V_{it})$ denote the population mean prediction, defined by
\begin{align*}
f_d^*(v)
=
\Expectation\left[
\zeta_d(v;O_1,\ldots,O_M)
\mid
Z_{O_m}=z,\ 
\operatorname{sim}(V_{O_m},v)\ge\lambda,\ 
m=1,\ldots,M
\right],
\end{align*}
where $v=(x,\ell,z)$ and $O_m=(V_{O_m},Y_{O_m}(d))$, with $V_{O_m}=(X_{O_m},L_{O_m},Z_{O_m})$. For few-shot learning, the similarity restriction is omitted and no external context is used. Intuitively, $f_d^*(V_{it})$ is the average LLM prediction for a participant profile $V_{it}$ over repeated samples of $M$ demonstrations from an infinite pool of eligible participants in the corresponding stratum and arm.
Given $f_d^*(V_{it})$, we define the corresponding population-level adjustment vector by
\begin{align}
W_{it}^{*}
=
\left(
X_{it}^{\top},
f_{1}^*(V_{it}),
\ldots,
f_{K}^*(V_{it})
\right)^{\top}.
\label{eq:stable-leap-adjustment}
\end{align}

\begin{lemma}[Stability of the LEAP adjustment]
\label{lem:fs-stability}
Under Assumptions~\ref{ass:regularity}--\ref{ass:fs}, as $N_t\to\infty$,
\begin{align}
\frac{1}{N_t}
\sum_{s=1}^t\sum_{i=1}^{n_s}
\left\|W_{is}-W_{is}^{*}\right\|^2
\to_p0.
\label{eq:prefix-average-l2}
\end{align}
\end{lemma}
\noindent Lemma~\ref{lem:fs-stability} shows that the average squared difference between the stored LEAP adjustment vectors in Eq.~\eqref{eq:stagewise-adjustment-vector} and their population counterparts converges to zero in probability. This stability supports consistent estimation of the regression quantities used for adaptive allocation.

Under Objective I, the positive-sum condition in Assumption~\ref{ass:regularity} guarantees a unique population variance-minimizing allocation, denoted by $\bm e^{\mathrm I}$. Under Objective II with the $\mathtt{REG}$-relative precision budget $C$, the population welfare problem may admit multiple minimizers. We denote the corresponding optimizer set by $\mathcal M_C$ and use $\bm e^{\mathrm{II}}\in\mathcal M_C$ to denote a generic population-optimal allocation.

\begin{theorem}[Consistency of the allocation rules]
\label{thm:design-consistency}
Under Assumptions~\ref{ass:regularity}--\ref{ass:fs}, as $t\to\infty$,
\begin{align*}
\|\widehat{\bm e}_{t+1}^{\mathrm I}-\bm e^{\mathrm I}\|
&\to_p0,\quad\text{and}\quad
\inf_{\bm e^{\mathrm{II}}\in\mathcal M_C}
\|\widehat{\bm e}_{t+1}^{\mathrm{II}}-\bm e^{\mathrm{II}}\|
\to_p0.
\end{align*}
\end{theorem}
\noindent Theorem~\ref{thm:design-consistency} establishes convergence of the estimated allocation rule to the unique population-optimal allocation under Objective I for statistical efficiency, and convergence in distance to the population optimizer set under Objective II for participant welfare.

Given the stability of the adjustment vector and convergence of the allocation rules, we now study treatment effect estimation, whose limiting covariance depends on both the allocation probabilities and the population regression of each arm's outcome on the stable adjustment. Within stratum $j$, let $\Sigma_{W,j}=\var(W_{it}^{*}\mid Z_{it}=j)$ denote the covariance matrix of the stable LEAP adjustment. For each arm $d$, define the population projection slope $\beta_{j,d}^{*}$ and residual variance $S_{j,d}^{2}$
\begin{align}
\beta_{j,d}^{*}
&=
\Sigma_{W,j}^{-1}
\cov\left(
W_{it}^{*},
Y_{it}(d)
\mid Z_{it}=j
\right),\quad
S_{j,d}^{2}
=
\var\left(
Y_{it}(d)
-
(\beta_{j,d}^{*})^\top
W_{it}^{*}
\mid Z_{it}=j
\right).
\label{eq:leap-population-projection}
\end{align}
Under the two-arm coding $d\in\{0,1\}$, these arm-specific slopes correspond to $\beta_{j,0}^{*}=\beta_j^*$
and $\beta_{j,1}^{*}=\beta_{j,0}^{*}+\gamma_j^*$, where $\beta_j^*$ and $\gamma_j^*$ are the probability limits of the baseline and interaction coefficient estimates, respectively, in Eq.~\eqref{eq:leap_working_model}. For the multi-arm setting, let $\bm\beta_j^{*}$ denote the matrix whose $d$th column is $\beta_{j,d}^{*}$, and let $\bm\mu_j=(\mu_{j,1},\ldots,\mu_{j,K})^\top$.
For a deterministic allocation $\bm e\in\mathcal E_{\delta,K}$, the covariance matrix defined in Eq.~\eqref{eq:leap-limit-covariance} is
\begin{align*}
\bm V(\bm e)
=
\sum_{j=1}^Jp_j\Bigg[
&\operatorname{diag}\left(
\frac{S_{j,1}^{2}}{e_{j,1}},
\ldots,
\frac{S_{j,K}^{2}}{e_{j,K}}
\right)
+(\bm\beta_j^{*})^\top
\Sigma_{W,j}
\bm\beta_j^{*}
+
(\bm\mu_j-\bm\mu)
(\bm\mu_j-\bm\mu)^\top
\Bigg].
\end{align*}

\begin{theorem}[LEAP estimation and inference]
\label{thm:asymp-leap}
Under Assumptions~\ref{ass:regularity}--\ref{ass:fs}, suppose that for some deterministic $\bm e^*\in\mathcal E_{\delta,K}$, the predictable allocation sequence $\{\widehat{\bm e}_t\}_{t=1}^T$ satisfies
\begin{align}
\frac1N\sum_{t=1}^{T}n_t
\|\widehat{\bm e}_t-\bm e^*\|
\to_p0.
\label{eq:average-allocation-stabilization}
\end{align}
Then
\begin{align*}
\sqrt N
\left(
\hat{\bm\mu}
-
\bm\mu
\right)
&\xrightarrow{d}
\mathcal N
\left(
0,
\bm V(\bm e^*)
\right),
\quad
N\widehat{\var}
\left(
\hat{\bm\mu}
\right)
\to_p
\bm V(\bm e^*).
\end{align*}
For $\tau=\psi(\bm\mu)$ with $\psi$ continuously differentiable near $\bm\mu$,
\begin{align*}
\sqrt N
\left(
\hat\tau-\tau
\right)
&\xrightarrow{d}
\mathcal N
\left(
0,
\mathcal V(\bm e^*)
\right),
\quad
N\widehat{\var}
\left(
\hat\tau
\right)
\to_p
\mathcal V(\bm e^*),
\end{align*}
where $\mathcal V(\bm e^*)=\nabla \psi(\bm\mu)^\top\bm V(\bm e^*)\nabla \psi(\bm\mu).$
\end{theorem}
\noindent Theorem~\ref{thm:asymp-leap} establishes asymptotic normality and consistent variance estimation despite dependence on accumulated trial data, provided that allocation probabilities stabilize on average to a deterministic allocation. Under Objective I, Theorem~\ref{thm:design-consistency} implies Eq.~\eqref{eq:average-allocation-stabilization} with $\bm e^*=\bm e^{\mathrm I}$, so the estimator achieves the minimum asymptotic variance over admissible allocations for the LEAP implementation under consideration. Under Objective II, the result applies whenever the selected allocations stabilize to a deterministic $\bm e^*\in\mathcal M_C$, including when $\mathcal M_C$ is a singleton. More broadly, the theorem also applies to any predictable allocation sequence satisfying Eq.~\eqref{eq:average-allocation-stabilization}. As a special case, it establishes asymptotic normality and consistent variance estimation for LEAP under fixed randomization.

\subsection{Efficiency and welfare gains}
We now characterize the contributions of the different components of LEAP to statistical efficiency and participant welfare. In particular, to quantify the additional gains from retrieval, we distinguish LEAP with few-shot learning and LEAP with RAG, denoted by $\mathtt{LEAP}_f$ and $\mathtt{LEAP}_r$, respectively.
For each procedure $\mathsf P\in\{\mathtt{REG},\mathtt{ZS},\mathtt{LEAP}_f,\mathtt{LEAP}_r\}$, the population quantities are defined using its corresponding adjustment vector as in Eq.~\eqref{eq:leap-population-projection}. For procedure $\mathsf P$, let $\bm V^{\mathsf P}(\bm e)$ denote the covariance matrix in Eq.~\eqref{eq:leap-limit-covariance}, evaluated using that procedure's population regression quantities, and define $\mathcal V^{\mathsf P}(\bm e)=\bm\xi^\top\bm V^{\mathsf P}(\bm e)\bm\xi$, where $\bm\xi=\nabla\psi(\bm\mu)$.

\begin{theorem}[Efficiency gains under Objective I]
\label{thm:efficiency}
Under Assumptions~\ref{ass:regularity}--\ref{ass:fs}, for every admissible allocation $\bm e$,
\begin{align*}
\mathcal V^{\mathsf P}(\bm e)
\le
\mathcal V^{\mathtt{REG}}(\bm e)
\le
\mathcal V^{\mathtt{DM}}(\bm e),
\quad
\mathsf P\in\{\mathtt{ZS},\mathtt{LEAP}_f,\mathtt{LEAP}_r\}.
\end{align*}
If, in addition, the explained-covariance dominance condition
\begin{align}
(\bm\beta_j^{\mathtt{LEAP}_r,*})^{\top}
\Sigma_{W,j}^{\mathtt{LEAP}_r}
\bm\beta_j^{\mathtt{LEAP}_r,*}
&\succeq
(\bm\beta_j^{\mathtt{LEAP}_f,*})^{\top}
\Sigma_{W,j}^{\mathtt{LEAP}_f}
\bm\beta_j^{\mathtt{LEAP}_f,*}
\succeq
(\bm\beta_j^{\mathtt{ZS},*})^{\top}
\Sigma_{W,j}^{\mathtt{ZS}}
\bm\beta_j^{\mathtt{ZS},*},
\quad j=1,\ldots,J,
\label{eq:fs-explained-covariance-dominance}
\end{align}
holds, then
\begin{align*}
\mathcal V^{\mathtt{LEAP}_r}(\bm e^{\mathtt{LEAP}_r,\mathrm I})
&\le
\mathcal V^{\mathtt{LEAP}_f}(\bm e^{\mathtt{LEAP}_f,\mathrm I})
\le
\mathcal V^{\mathtt{ZS}}(\bm e^{\mathtt{ZS},\mathrm I})
\le
\mathcal V^{\mathtt{ZS}}(\bm e^{\mathtt{REG},\mathrm I})
\le
\mathcal V^{\mathtt{REG}}(\bm e^{\mathtt{REG},\mathrm I}).
\end{align*}
\end{theorem}
\noindent Theorem~\ref{thm:efficiency} shows that LLM-based adjustment is at least as efficient as regression adjustment using only structured covariates under the same allocation. Under the explained-covariance dominance condition in Eq.~\eqref{eq:fs-explained-covariance-dominance}, it further identifies four layers of efficiency gain under Objective I, termed LLM-enhanced, design-enhanced, few-shot-enhanced, and RAG-enhanced efficiency gains. The total variance reduction from $\mathtt{REG}$ to $\mathtt{LEAP}_r$ then decomposes into four nonnegative terms,
\begin{align}
&\mathcal V^{\mathtt{REG}}
\bigl(\bm e^{\mathtt{REG},\mathrm I}\bigr)
-
\mathcal V^{\mathtt{LEAP}_r}
\bigl(\bm e^{\mathtt{LEAP}_r,\mathrm I}\bigr)
\nonumber\\
=&
\underbrace{
\big[
\mathcal V^{\mathtt{REG}}
\bigl(\bm e^{\mathtt{REG},\mathrm I}\bigr)
-
\mathcal V^{\mathtt{ZS}}
\bigl(\bm e^{\mathtt{REG},\mathrm I}\bigr)
\big]
}_{\text{LLM-enhanced efficiency gain}}
+
\underbrace{
\big[
\mathcal V^{\mathtt{ZS}}
\bigl(\bm e^{\mathtt{REG},\mathrm I}\bigr)
-
\mathcal V^{\mathtt{ZS}}
\bigl(\bm e^{\mathtt{ZS},\mathrm I}\bigr)
\big]
}_{\text{design-enhanced efficiency gain}}
\nonumber\\
&+
\underbrace{
\big[
\mathcal V^{\mathtt{ZS}}
\bigl(\bm e^{\mathtt{ZS},\mathrm I}\bigr)
-
\mathcal V^{\mathtt{LEAP}_f}
\bigl(\bm e^{\mathtt{LEAP}_f,\mathrm I}\bigr)
\big]
}_{\text{few-shot-enhanced efficiency gain}}
+
\underbrace{
\big[
\mathcal V^{\mathtt{LEAP}_f}
\bigl(\bm e^{\mathtt{LEAP}_f,\mathrm I}\bigr)
-
\mathcal V^{\mathtt{LEAP}_r}
\bigl(\bm e^{\mathtt{LEAP}_r,\mathrm I}\bigr)
\big]
}_{\text{RAG-enhanced efficiency gain}}.
\label{eq:gain-decomp-4layers}
\end{align}
The first term measures the gain from adding zero-shot LLM predictions while retaining the allocation optimized for $\mathtt{REG}$. The second measures the additional gain from reoptimizing allocation under the same $\mathtt{ZS}$ adjustment. The last two
quantify the additional gains from few-shot in-context learning and retrieval-augmented generation, respectively, with allocation optimized for each method.

Under the welfare objective, improved precision can permit allocations with lower unfavorable-outcome risk, as formalized in the following Theorem~\ref{thm:welfare}. Recall that $\mathcal L^{\mathsf F}(\bm e)$ denotes the population welfare loss under allocation $\bm e$.

\begin{theorem}[Welfare gains under Objective II]
\label{thm:welfare}
Under Assumptions~\ref{ass:regularity}--\ref{ass:fs}, at the common budget $C$, define $\mathcal E^{\mathsf P,\mathrm{II}}(C)=\left\{\bm e\in\mathcal E_{\delta,K}:\mathcal V^{\mathsf P}(\bm e)\le C\right\}$. Suppose $\mathcal E^{\mathtt{REG},\mathrm{II}}(C)$ is nonempty. Then
\begin{align*}
\min_{\bm e\in\mathcal E^{\mathsf P,\mathrm{II}}(C)}
\mathcal L^{\mathsf F}(\bm e)
&\le
\min_{\bm e\in\mathcal E^{\mathtt{REG},\mathrm{II}}(C)}
\mathcal L^{\mathsf F}(\bm e),
\quad
\mathsf P\in\{\mathtt{ZS},\mathtt{LEAP}_f,\mathtt{LEAP}_r\}.
\end{align*}
If, in addition, Eq.~\eqref{eq:fs-explained-covariance-dominance} holds, then
\begin{align*}
\min_{\bm e\in\mathcal E^{\mathtt{LEAP}_r,\mathrm{II}}(C)}
\mathcal L^{\mathsf F}(\bm e)
&\le
\min_{\bm e\in\mathcal E^{\mathtt{LEAP}_f,\mathrm{II}}(C)}
\mathcal L^{\mathsf F}(\bm e)
\le
\min_{\bm e\in\mathcal E^{\mathtt{ZS},\mathrm{II}}(C)}
\mathcal L^{\mathsf F}(\bm e)
\le
\min_{\bm e\in\mathcal E^{\mathtt{REG},\mathrm{II}}(C)}
\mathcal L^{\mathsf F}(\bm e).
\end{align*}
\end{theorem}
\noindent Theorems~\ref{thm:efficiency} and~\ref{thm:welfare} show how the LLM-enhanced precision gain can translate into participant welfare gains under a common precision budget. LLM-based adjustment can enlarge the feasible allocation set, allowing allocation changes that yield a design-enhanced welfare gain. Under Eq.~\eqref{eq:fs-explained-covariance-dominance}, few-shot in-context learning and RAG can further enlarge that set, yielding few-shot-enhanced and RAG-enhanced welfare gains. The resulting welfare improvement decomposes as
\begin{align}
&
\min_{\bm e\in\mathcal E^{\mathtt{REG},\mathrm{II}}(C)}
\mathcal L^{\mathsf F}(\bm e)
-
\min_{\bm e\in\mathcal E^{\mathtt{LEAP}_r,\mathrm{II}}(C)}
\mathcal L^{\mathsf F}(\bm e)
\nonumber\\
=&
\underbrace{
\bigg[
\min_{\bm e\in\mathcal E^{\mathtt{REG},\mathrm{II}}(C)}
\mathcal L^{\mathsf F}(\bm e)
-
\min_{\bm e\in\mathcal E^{\mathtt{ZS},\mathrm{II}}(C)}
\mathcal L^{\mathsf F}(\bm e)
\bigg]
}_{\text{design-enhanced welfare gain}}
+
\underbrace{
\bigg[
\min_{\bm e\in\mathcal E^{\mathtt{ZS},\mathrm{II}}(C)}
\mathcal L^{\mathsf F}(\bm e)
-
\min_{\bm e\in\mathcal E^{\mathtt{LEAP}_f,\mathrm{II}}(C)}
\mathcal L^{\mathsf F}(\bm e)
\bigg]
}_{\text{few-shot-enhanced welfare gain}}
\nonumber\\
&+
\underbrace{
\bigg[
\min_{\bm e\in\mathcal E^{\mathtt{LEAP}_f,\mathrm{II}}(C)}
\mathcal L^{\mathsf F}(\bm e)
-
\min_{\bm e\in\mathcal E^{\mathtt{LEAP}_r,\mathrm{II}}(C)}
\mathcal L^{\mathsf F}(\bm e)
\bigg]
}_{\text{RAG-enhanced welfare gain}}.
\label{eq:welfare-decomposition}
\end{align}

\section{Numerical Evidence}
\label{Section:Numerical Evidence}

We evaluate LEAP under the statistical efficiency and participant welfare objectives using a simulation study calibrated to the BRIGHTEN trial, a two-arm remote trial for depression
\citep{pratap2022real}. The treatment group received internet-based Problem-Solving Therapy (iPST), and the control group received alternative interventions. We compare $\mathtt{LEAP}_f$ and $\mathtt{LEAP}_r$ with regression adjustment ($\mathtt{REG}$) and regression adjustment with zero-shot LLM predictions ($\mathtt{ZS}$), with difference-in-means ($\mathtt{DM}$) included as an unadjusted benchmark under Objective I.

\subsection{Simulation setup}

We generated a synthetic population from BRIGHTEN's structured baseline information and free-text responses using a conditional tabular generative adversarial network (CTGAN). The model was fitted jointly to structured covariates and text embeddings compressed by principal component analysis (PCA). Of $20{,}000$ generated records, $18{,}106$ had observed age and gender in the prespecified Female/Male strata and were retained. These records contain demographic information, baseline PHQ-9 scores, and responses about initial impressions of the mobile app and reasons for enrollment. These free-text responses
were constructed by matching generated embeddings to their nearest phrases in a BRIGHTEN-based paraphrase bank.

The outcome is the end-of-study PHQ-9 score, with larger values indicating worse outcomes. Conditional on each synthetic baseline profile, potential outcomes under both trial arms were generated from arm-specific models calibrated to the BRIGHTEN outcomes, then rounded and truncated to $0$--$27$. The population mean scores are $9.03$ under control and $10.31$ under treatment, giving an ATE of $1.28$.

The methods differ in their adjustment variables and prompt construction. $\mathtt{DM}$ uses no adjustment, while $\mathtt{REG}$ adjusts for age. $\mathtt{ZS}$ and both LEAP implementations additionally use arm-specific Qwen3-8B predictions \citep{qwen3}. $\mathtt{ZS}$ uses greedy decoding without trial examples or external knowledge. With both few-shot learning and RAG, LEAP uses $M=3$, $B=5$, and sampling temperature $0.2$, with the sampling and fallback rules defined in Section~\ref{Section:CARA with Few-Shot Learning Informed Regression Adjustment}. $\mathtt{LEAP}_f$ samples from the full stratum--arm pool without external knowledge. $\mathtt{LEAP}_r$ uses demonstration retrieval with $\lambda=0.99$ and a fixed external knowledge base containing 11 one-sentence evidence passages derived from a literature review of studies outside BRIGHTEN. For each participant and target arm, eligible passages are ranked by embedding similarity to the participant's pretreatment information. The prompt includes up to two of the highest-ranked passages whose similarity exceeds a fixed threshold.

Each of the $R=200$ Monte Carlo replications samples $N=1000$ participants without replacement and enrolls them in $T=100$ stages of size $n_t=10$. The choice $B=5$ at this sample size is compatible with a sequence satisfying $B_N\to\infty$ and $B_N=O(\log N)$. The first $T^{\mathtt{init}}=5$ stages are for initial exploration using equal allocation, after which probabilities are stratified by gender and bounded between $\delta=0.1$ and $1-\delta$. Methods share the same participants and arrival order,
but each method updates allocation and estimates the final ATE using its own accumulated trial data.

We consider the statistical efficiency and participant welfare design objectives defined in Section~\ref{Section:CARA with Few-Shot Learning Informed Regression Adjustment}. Under Objective I, each method updates allocation using its variance criterion, with $\mathtt{DM}$ using unadjusted outcome variances for Neyman allocation and stratified difference-in-means for estimation. Under Objective II, we compare $\mathtt{REG}$, $\mathtt{ZS}$, $\mathtt{LEAP}_f$, and $\mathtt{LEAP}_r$, defining unfavorable outcomes as PHQ-9 scores of at least $15$ and setting the $\mathtt{REG}$-relative precision tolerance to $\kappa=0.10$.

\subsection{Simulation results}

Under Objective I, LEAP improves estimation precision. Table~\ref{tab:terminal-operating-characteristics} shows that empirical standard deviations decrease from $\mathtt{REG}$ through $\mathtt{ZS}$ and $\mathtt{LEAP}_f$ to $\mathtt{LEAP}_r$. Under Objective II, empirical standard deviations remain similar across methods. Under both objectives, absolute biases are below $0.05$, average estimated standard errors are close to empirical standard deviations, and confidence interval coverage is generally close to the nominal $95\%$ level.
\begin{table}[!htbp]
\centering
\caption{Finite-sample performance of treatment effect estimators at $N=1000$ over $R=200$ replications. SD denotes empirical standard deviation, SE denotes estimated standard error, and RMSE denotes root mean squared error. Coverage is for nominal $95\%$ confidence intervals.}
\label{tab:terminal-operating-characteristics}
\begin{tabular}{lcccccc}
\toprule
Method & $|\mathrm{Bias}|$ & Empirical SD & Average SE & SD/SE & RMSE & Coverage \\
\midrule
\multicolumn{7}{l}{\textit{Objective I: statistical efficiency}} \\
$\mathtt{DM}$     & 0.0273 & 0.2613 & 0.2505 & 1.0431 & 0.2621 & 0.9400 \\
$\mathtt{REG}$    & 0.0296 & 0.2605 & 0.2469 & 1.0554 & 0.2616 & 0.9250 \\
$\mathtt{ZS}$     & 0.0308 & 0.2284 & 0.2173 & 1.0512 & 0.2299 & 0.9150 \\
$\mathtt{LEAP}_f$ & 0.0272 & 0.2187 & 0.2117 & 1.0327 & 0.2198 & 0.9450 \\
$\mathtt{LEAP}_r$ & 0.0256 & 0.2051 & 0.2017 & 1.0165 & 0.2061 & 0.9450 \\
\midrule
\multicolumn{7}{l}{\textit{Objective II: participant welfare}} \\
$\mathtt{REG}$    & 0.0344 & 0.2774 & 0.2587 & 1.0725 & 0.2788 & 0.9300 \\
$\mathtt{ZS}$     & 0.0454 & 0.2813 & 0.2594 & 1.0845 & 0.2842 & 0.9500 \\
$\mathtt{LEAP}_f$ & 0.0488 & 0.2776 & 0.2581 & 1.0755 & 0.2812 & 0.9450 \\
$\mathtt{LEAP}_r$ & 0.0484 & 0.2760 & 0.2562 & 1.0773 & 0.2796 & 0.9300 \\
\bottomrule
\end{tabular}
\end{table}

\begin{figure}[!htbp]
\centering
\begin{minipage}[t]{0.48\textwidth}
\centering
\includegraphics[width=0.9\linewidth]{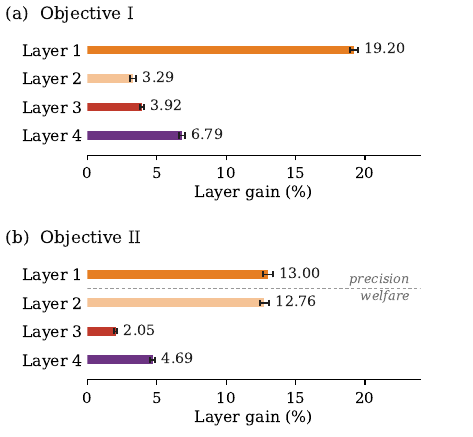}
\caption{Four-layer gains at $N=1000$. (a) Efficiency gains under Objective I. (b) Layer~1 precision gain and Layers~2--4 welfare gains under Objective II. Gains are percentages of the corresponding $\mathtt{REG}$ variance or unfavorable-outcome risk. Bars show means $\pm1.96$ Monte Carlo standard errors across $200$ replications.}
\label{fig:layer-gains}
\end{minipage}\hfill
\begin{minipage}[t]{0.48\textwidth}
\centering
\includegraphics[width=0.9\linewidth]{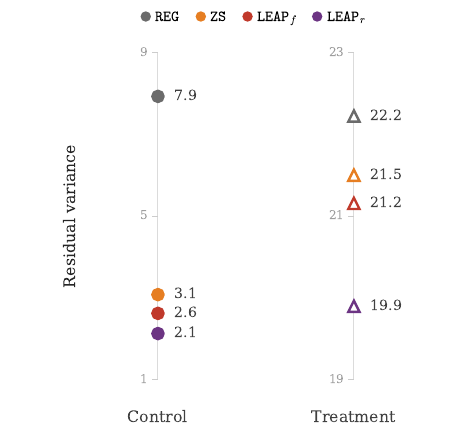}
\caption{Arm-specific residual variances after regression adjustment under Objective I at $N=1000$. Values are weighted by empirical stratum proportions and calculated from each method's final full-sample regression. Points show means over $R=200$ replications. The two arms use different vertical scales.}
\label{fig:prediction-adjustment}
\end{minipage}
\end{figure}

To examine the gains in estimation precision and participant welfare, Figure~\ref{fig:layer-gains} separates the observed gains into four layers, termed LLM-enhanced, design-enhanced, few-shot-enhanced, and RAG-enhanced gains. The RAG-enhanced gain reflects both demonstration and external knowledge retrieval. All four layers contribute positive mean gains, with retrieval adding to the gains from few-shot learning.
Within each replication, we estimate the variance and unfavorable-outcome risk using the final trial data. Under Objective I, each gain is a variance reduction expressed as a percentage of the corresponding variance for $\mathtt{REG}$, and these percentages are averaged across replications. Under Objective II, we replace variance with unfavorable-outcome risk at the optimized allocation for Layers~2--4. For these welfare gains, the $\mathtt{REG}$ benchmark is estimated and optimized using the same final trial data as the LEAP method being evaluated, as detailed in Section~S8.1 of the Supporting Materials. Layer~1 still measures variance reduction because it adds LLM-based adjustment while holding treatment allocation fixed, improving precision without changing unfavorable-outcome risk.
Under Objective I, all four layers reduce the variance, with a total reduction of $33.20\%$ for $\mathtt{LEAP}_r$. Under Objective II, Layer~1 provides a $13.00\%$ precision gain, while Layers~2--4 together reduce optimized unfavorable-outcome risk by $19.50\%$. 

Empirical results also show that $\mathtt{LEAP}_r$ reaches $\mathtt{REG}$'s final estimation precision with fewer participants under Objective I and yields fewer unfavorable outcomes under Objective II. Under Objective I, linear interpolation of the empirical variance trajectory indicates that $\mathtt{LEAP}_r$ reaches this precision at approximately $635$ participants, a $36.5\%$ sample-size reduction. Under Objective II, mean observed unfavorable-outcome rates are approximately $0.113$ for $\mathtt{REG}$ and $0.093$ for $\mathtt{LEAP}_r$, corresponding to $20.05$ fewer unfavorable outcomes per $1000$ participants, including exploration. Section~S8.2 of the Supporting Materials provides the detailed precision trajectories.

Paired comparisons between $\mathtt{LEAP}_r$ and $\mathtt{LEAP}_f$ help assess the tradeoff between additional gains from retrieval and computational demands. Under Objective I, $\mathtt{LEAP}_r$ reduces the variance, on the $N\widehat{\var}(\widehat\tau)$ scale, by $4.14$ relative to $\mathtt{LEAP}_f$. Under Objective II, $\mathtt{LEAP}_r$ reduces the estimated optimized unfavorable-outcome risk by $5.42$ per $1000$ participants.
However, adding external knowledge to demonstration retrieval requires an average of approximately $205{,}000$ additional input tokens per trial at $N=1000$. Retrieval also requires computation to evaluate similarities and select relevant participant examples and external knowledge. These results illustrate the tradeoff between gains in estimation precision or participant welfare and additional computational demands.

The residual variances in Figure~\ref{fig:prediction-adjustment} help explain the precision gains by showing how much outcome variation remains after regression adjustment. Lower residual variances contribute to a smaller asymptotic variance of the treatment effect estimator.
The figure reports the stratum-weighted residual variance $\sum_j\hat p_j\hat S_{T,j,d}^{2,\mathsf P}$ under Objective I, calculated using Eq.~\eqref{eq:leap_residual_variance} from each method's final full-sample regression and averaged across replications. Residual variances decrease from $\mathtt{REG}$ through $\mathtt{ZS}$ and $\mathtt{LEAP}_f$ to $\mathtt{LEAP}_r$ in both arms.

The Supporting Materials provide additional diagnostics at $N=500$ and a sensitivity analysis using fewer, larger stages with $n_t=20$ and $T=25$.

\section{Conclusion}
\label{Section:Conclusion}

LEAP integrates LLM-based regression adjustment with CARA randomization to improve statistical efficiency or participant welfare. Its use of few-shot learning or RAG offers a tradeoff between the potential additional gains from retrieval and its computational cost. Alternative LLMs, prompting strategies, adjustment methods, and design objectives may be accommodated under appropriate conditions. For two-arm and multi-arm trials, we establish adjustment stability, allocation convergence, asymptotic normality of the treatment effect estimators, and consistent variance estimation under regularity conditions, while accounting for dependence on accumulated trial data.
We also characterize LLM-enhanced, design-enhanced, few-shot-enhanced, and RAG-enhanced gains.

A natural next step is to develop resource-aware extensions of LEAP along two directions. One direction is to adaptively allocate LLM calls when computation is limited. Calls could be directed where predictions are expected to contribute most to statistical efficiency or participant welfare, with the querying strategy updated as trial data accumulate. A second direction is to selectively acquire gold-standard outcomes when measurement is costly. Inexpensive LLM-based predictions could guide which outcomes to verify without replacing the clinical endpoint. Such selective verification would change the available demonstration pool and affect subsequent predictions and treatment allocation. The final analysis would also need to account for gold-standard outcomes being observed only for a selected subset of participants.
Both directions introduce additional adaptive decisions whose implications for valid inference require further study.

\bibliographystyle{abbrvnat-nourl}
\bibliography{reference}

\end{document}


\title{Supplementary Materials for ``Language Model Enhanced Adaptive Designs for Power and Participant Welfare''}
\author{}
\date{}
\maketitle

\setcounter{tocdepth}{2}
\begingroup
\singlespacing
\small
\tableofcontents
\endgroup
\clearpage

Sections~\ref{ssec:technical-setup}--\ref{ssec:integrated-mse} develop the technical tools and prove adjustment stability in Lemma~1. Section~\ref{ssec:regression-consistency} establishes consistency of the regression quantities used in the later proofs. Section~\ref{ssec:design-consistency} proves allocation consistency in Theorem~1, and Section~\ref{ssec:asymptotic-linearity} establishes asymptotic normality and covariance consistency in Theorem~2. Sections~\ref{ssec:efficiency-proof} and~\ref{ssec:welfare-proof} prove the population efficiency and welfare gains in Theorems~3 and~4, respectively. Section~\ref{ssec:numerical-evidence} provides implementation details and additional numerical evidence for the simulations.

\section{Technical setup}
\label{ssec:technical-setup}

This section defines the sampling law and population quantities used in the proofs. The sampling law allows us to analyze adaptively collected demonstration records, while the population predictions and regressions provide fixed targets for the stability and consistency arguments.

\subsection{Notation guide}
\label{ssec:notation-guide}

The following guide collects the notation used across the paper and these proofs. It uses the $K$-arm indexing $d=1,\ldots,K$. In the two-arm formulation, the arms are labeled $0,1$. Quantities used only within one proof are defined there.

\paragraph{\normalfont\bfseries\itshape Sample size.}
The trial has $T$ stages, with $n_t$ participants at stage $t$. Its cumulative sample size is $N_t=\sum_{s=1}^t n_s$, and its total sample size is $N=N_T$. The initial exploration period contains $T^{\mathtt{init}}$ stages. The constant $\bar n$ bounds the stage sizes, with $n_t\le\bar n$.

\paragraph{\normalfont\bfseries\itshape Baseline profiles and potential outcomes.}
For participant $i$ at stage $t$, $X_{it}\in\mathbb R^p$ contains the low-dimensional covariates. The additional observed baseline information $L_{it}$ may include further structured measurements and unstructured records. The prespecified stratum is $Z_{it}\in\{1,\ldots,J\}$, and the full baseline profile is $V_{it}=(X_{it},L_{it},Z_{it})$. The assigned arm is $D_{it}$, the potential outcome under arm $d$ is $Y_{it}(d)$, and the observed outcome is $Y_{it}=Y_{it}(D_{it})$.

\paragraph{\normalfont\bfseries\itshape Stratum proportions and arm proportions.}
The counts $N_{t,j}$ and $N_{t,j,d}$ record the numbers of participants in stratum $j$ and stratum--arm cell $(j,d)$ through stage $t$. The population stratum probability is $p_j=\Prob(Z_{it}=j)$, and its empirical counterpart is $\widehat p_{t,j}=N_{t,j}/N_t$, with $\widehat p_j=\widehat p_{T,j}$. Within stratum $j$, the realized arm proportion is $\widehat\pi_{t,j,d}=N_{t,j,d}/N_{t,j}$ when $N_{t,j}>0$.

\paragraph{\normalfont\bfseries\itshape Trial history and allocation probabilities.}
The sigma-field $\mathcal H_t$ is generated by observed records, stored predictions, and algorithmic quantities through stage $t$. The stage-$t$ assignment probability $\widehat e_{t,j,d}$ is determined by $\mathcal H_{t-1}$ for each stratum $j$ and arm $d$. A candidate allocation is denoted by $\bm e=(e_{j,d})_{j,d}$. The admissible set $\mathcal E_{\delta,K}$ requires $e_{j,d}\ge\delta$ and $\sum_de_{j,d}=1$ for every stratum.

\paragraph{\normalfont\bfseries\itshape Demonstration selection and external knowledge.}
The set $\mathcal A_{it}(d)$ is the eligible historical demonstration pool for participant $(i,t)$ and arm $d$, and $\mathcal S_{it,b}(d)$ is the set of $M$ demonstrations sampled for replicate $b$ when aggregation is used. For RAG, $\operatorname{sim}(V,V_{it})$ measures similarity between a historical profile $V$ and the incoming profile $V_{it}$, and $\lambda$ is the demonstration-retrieval threshold. The fixed external knowledge base is $\mathcal K$, and $\mathcal K_{it}(d)$ is the retrieved context.

\paragraph{\normalfont\bfseries\itshape LLM predictions.}
The single-prompt output $\zeta_d(v;o_1,\ldots,o_M)$ uses profile $v$ and $M$ demonstration records $o_1,\ldots,o_M$, each containing a baseline profile and its corresponding outcome under treatment $d$. It includes prompt-order and numerical randomness and external retrieval when used. The replicate predictions are denoted by $\widetilde Y_{it,b}(d)$, and $\widetilde Y_{it}(d)$ is the stored arm-specific prediction. The stored prediction averages $B$ replicates when aggregation is used and is a single prediction during exploration and fallback. The population mean prediction $f_d^*(v)$ averages independent eligible demonstrations and prediction randomness with $v$ fixed, as in Eq.~\eqref{eq:population-fs}.

\paragraph{\normalfont\bfseries\itshape Regression adjustment.}
The LEAP adjustment vector $W_{it}$ contains $X_{it}$ and the $K$ stored predictions. Its population counterpart $W_{it}^*$ replaces each prediction by $f_d^*(V_{it})$. For the population regression, $\beta_{j,d}^*$ is the projection slope, $\Sigma_{W,j}$ is the within-stratum covariance of $W^*$, and $S_{j,d}^2$ is the residual variance, as defined in Eq.~\textup{(26)}. The fitted intercept and slope through stage $t$ are $\widehat\alpha_{t,j,d}$ and $\widehat\beta_{t,j,d}$. These fits use regressors $W-\bar W_{t,j}$, where $\bar W_{t,j}$ is the sample mean across all arms in stratum $j$. The cell means of $W$ and $Y$ through stage $t$ are $\bar W_{t,j,d}$ and $\bar Y_{t,j,d}$, respectively.

\paragraph{\normalfont\bfseries\itshape Mean outcomes and target estimand.}
The stratum--arm and marginal means are $\mu_{j,d}=\Expectation\{Y(d)\mid Z=j\}$ and $\mu_d=\sum_jp_j\mu_{j,d}$, respectively. We collect the marginal means in $\bm\mu=(\mu_1,\ldots,\mu_K)^\top$ and write the target estimand as $\tau=\psi(\bm\mu)$, with gradient $\bm\xi=\nabla \psi(\bm\mu)$. The two-arm ATE is $\mu_1-\mu_0$. The regression-adjusted estimate is $\widehat\mu_{t,d}=\sum_j\widehat p_{t,j}\widehat\alpha_{t,j,d}$, and $\widehat{\bm\mu}_t$ collects these estimates across arms. Terminal estimates omit $t=T$.

\paragraph{\normalfont\bfseries\itshape Asymptotic variance.}
Under allocation $\bm e$, $\bm V(\bm e)$ denotes the limiting covariance of $\sqrt N(\widehat{\bm\mu}-\bm\mu)$. The corresponding limiting variance of $\sqrt N\{\psi(\widehat{\bm\mu})-\psi(\bm\mu)\}$ is $\mathcal V(\bm e)=\bm\xi^\top\bm V(\bm e)\bm\xi$.

\begingroup\emergencystretch=1em
\paragraph{\normalfont\bfseries\itshape Unfavorable-outcome risk and precision budget.}
The set of unfavorable outcomes is $\mathcal F$, with stratum--arm risk $\mu_{j,d}^{\mathsf F}=\Prob\{Y(d)\in\mathcal F\mid Z=j\}$. The population welfare loss under allocation $\bm e$ is
\begin{align*}
\mathcal L^{\mathsf F}(\bm e)=&\sum_jp_j\sum_de_{j,d}\mu_{j,d}^{\mathsf F}.
\end{align*}
The precision constraint uses population budget $C$, while $C_t$ denotes the budget used for the next allocation after stage $t$. For a $\mathtt{REG}$-relative budget, $\kappa>0$ is the prespecified tolerance. The additional index in $C_{t,g}$ identifies the procedure's history.
\par\endgroup

\paragraph{\normalfont\bfseries\itshape Allocation rules.}
Allocation updates for stage $t+1$ use estimates computed from data collected through stage $t$. The allocation $\bm e^{\mathrm I}$ minimizes population variance under Objective I. Under Objective II, $\mathcal M_C$ denotes the population optimizer set at budget $C$, and $\bm e^{\mathrm{II}}$ denotes an element of this set. For the inference results, $\bm e^*$ denotes the deterministic allocation to which the predictable probabilities stabilize on average, as in Eq.~\textup{(27)}.

\subsection{Sampling and filtrations}
We work under Assumptions~1--3. Throughout the theory, $\mathtt{LEAP}$ denotes LEAP with either few-shot learning or RAG, as defined in Section~3. In the two-arm setting, $(e_{j,0},e_{j,1})=(1-e_j,e_j)$ identifies $\mathcal E_\delta$ with $\mathcal E_{\delta,2}$. Unindexed $\bm e$ denotes a candidate allocation in the set
\begin{align*}
\mathcal E_{\delta,K}
=&\left\{(e_{j,d})_{j,d}:e_{j,d}\ge\delta,\ \sum_{d=1}^Ke_{j,d}=1,\ j=1,\ldots,J\right\},
\quad 0<\delta<1/K.
\end{align*}

We suppress the trial-size index $N$, writing $T$ for $T_N$ and $n_t$ for $n_t^{(N)}$. All participant and algorithmic quantities refer to the corresponding trial, while the population law and fixed prompt-output kernels are the same across trials indexed by $N$. The asymptotic regime is $N\to\infty$ with $B=B_N\to\infty$ as in Assumption~3(d). A growing prefix is a deterministic sequence of stages $t=t_N\le T_N$ with $N_t\to\infty$, and the fixed exploration period contains at most $\bar nT^{\mathtt{init}}$ participants. All uniform moment bounds, including $\sup_{i,t}$ in Assumption~3(c), also hold uniformly over $N$. In particular, for every arm $d$,
\begin{align}
\sup_N
\max_{\substack{1\le t\le T_N\\1\le i\le n_t^{(N)}}}
\Expectation|\widetilde Y_{it}^{(N)}(d)|^4
&<\infty.
\label{eq:c1-stored-output-moment}
\end{align}
When enough demonstrations are available, Section~\ref{ssec:integrated-mse} derives moment bounds for replicate predictions from the population prompt-output condition in Assumption~3(c), then applies Jensen's inequality to their averages. Equation~\eqref{eq:c1-stored-output-moment} instead controls outputs during exploration and fallback.

We use the stagewise history for allocation updates and a chronological filtration for calculations involving historical demonstrations. For $a_i\in\{1,\ldots,K\}$, Assumption~2 implies
\begin{equation}
\Prob\!\left\{
D_{it}=a_i\text{ for all }i
\mid\mathcal H_{t-1},
\{(V_{it},Y_{it}(1),\ldots,Y_{it}(K))\}_i,
\{\widetilde Y_{it}(d)\}_{i,d}
\right\} = \prod_i\widehat e_{t,Z_{it},a_i}.
\label{eq:c1-assignment-law}
\end{equation}
The right side of Eq.~\eqref{eq:c1-assignment-law} does not depend on the stored predictions, so integrating over $\{\widetilde Y_{it}(d)\}_{i,d}$ leaves the assignment probabilities unchanged. Given $\mathcal H_{t-1}$, the current participants' baseline profiles and potential outcomes are independently drawn from the population under Assumption~1. The conditional joint distribution is therefore the product over participants of their population distribution and assignment probability,
\begin{align}
&\Prob\!\left\{
V_{it}\in dv_i,\,
Y_{it}(d)\in dy_{i,d},\,
D_{it}=a_i
\text{ for all }i,d
\mid\mathcal H_{t-1}
\right\}
\nonumber\\
=&\prod_{i=1}^{n_t}
\left\{
P_{V,Y(1),\ldots,Y(K)}
\bigl(dv_i,dy_{i,1},\ldots,dy_{i,K}\bigr)\,
\widehat e_{t,z_i,a_i}
\right\}.
\label{eq:c1-stage-law}
\end{align}
Here, $i=1,\ldots,n_t$, $d=1,\ldots,K$, and $z_i$ is the stratum component of the integration variable $v_i$. The measure $P_{V,Y(1),\ldots,Y(K)}$ is the joint population distribution in Assumption~1.

To apply this product law one historical participant at a time, order participants chronologically, with a fixed order within each stage. For $\ell=N_{t-1}+i$, define
\begin{align*}
\mathcal G_{\ell-1}
=&\sigma\!\left(
\mathcal H_{t-1},
\{(V_{kt},D_{kt},Y_{kt}):k<i\}
\right).
\end{align*}
At stage completion, set $\mathcal G_{N_t}=\mathcal H_t$, revealing the stored predictions and remaining algorithmic quantities. This order of revealing information is used only for the proof. Within a stage, the revealed records are functions of their own tuples and assignments, so the product law in Eq.~\eqref{eq:c1-stage-law} still applies to each unrevealed participant. In particular, $(V_{it},Y_{it}(1),\ldots,Y_{it}(K))$ has the population distribution conditional on $\mathcal G_{\ell-1}$, and its conditional assignment probability to arm $d$ is $\widehat e_{t,Z_{it},d}$. We write this predictable stratum-specific probability as $\widehat e_{\ell,j,d}$ when using chronological indices.

\subsection{Eligible demonstrations and population mean predictions}
For population calculations, $P_V$ denotes the distribution of $V=(X,L,Z)$, and $P_d$ denotes the joint distribution of $(V,Y(d))$. A demonstration record is written as $O=(V_O,Y_O(d))$. In these population calculations, the demonstration records $O_1,\ldots,O_M$ are drawn independently from $P_d$ and are independent of the incoming profile $V\sim P_V$. The corresponding stratum-specific distributions are
\begin{equation*}
P_{V,j}(dv)= \Prob(V\in dv\mid Z=j),\qquad P_{j,d}(dv,dy)= \Prob(V\in dv,Y(d)\in dy\mid Z=j).
\end{equation*}
To define the population mean prediction under retrieval, we first describe the distribution of records that satisfy the similarity threshold for the incoming participant. For a fixed incoming profile $v=(x,\ell,j)$ and a record $o=(v_o,y_o)$ in stratum $j$, let $a_\lambda(v,o)$ indicate whether the record is eligible and let $p_{\lambda,j}(v)$ denote the probability that a population record in this stratum is eligible,
\begin{align*}
a_\lambda(v,o)=&\Indicator\{\operatorname{sim}(v_o,v)\ge\lambda\},\qquad
p_{\lambda,j}(v)=\int a_\lambda(v,o)\,dP_{j,d}(o).
\end{align*}
Conditioning $P_{j,d}$ on eligibility retains records with $a_\lambda(v,o)=1$ and divides by their total probability $p_{\lambda,j}(v)$, giving
\begin{align*}
P_{j,d}^{\lambda}(do\mid v)=&
\frac{a_\lambda(v,o)}{p_{\lambda,j}(v)}P_{j,d}(do).
\end{align*}
The baseline marginal of $P_{j,d}$ is $P_{V,j}$ for every arm, so $p_{\lambda,j}(v)$ does not depend on $d$. For every stratum $j$ and $P_{V,j}$-almost every $v$, Assumption~3(a) gives
\begin{equation}
p_{\lambda,j}(v)\ge p_{\min}>0,\qquad \frac{dP_{j,d}^{\lambda}(\cdot\mid v)}{dP_{j,d}}(o)
= \frac{a_\lambda(v,o)}{p_{\lambda,j}(v)}\le p_{\min}^{-1}.
\label{eq:retrieval-positivity}
\end{equation}
The density bound follows because $a_\lambda$ is an indicator and its normalizing probability is at least $p_{\min}$. For $M$ independent records, these ratios multiply, giving an upper bound $p_{\min}^{-M}$ on the joint density ratio. We use this bound to transfer population moments to eligible records. The positivity bound, together with $p_j>0$ and $\widehat e_{t,j,d}\ge\delta$, also controls historical counts. For LEAP with few-shot learning, $a_\lambda\equiv1$, $p_{\lambda,j}(v)=1$, and $P_{j,d}^{\lambda}(\cdot\mid v)=P_{j,d}$, with no retrieved external context.

\begin{remark}[A sufficient-condition example for similarity positivity]
\label{rem:retrieval-scope}
The theory applies to any fixed measurable similarity rule satisfying Assumption~3. For the cosine construction in Section~3, let $u(v)$ denote the fixed unit embedding of $v$ in a fixed finite dimension. For $\lambda<1$, set $r=\sqrt{2(1-\lambda)}>0$. The support of $u(V)\mid Z=j$ is compact, so it has a finite cover $\mathcal N_j$ by open balls of radius $r/4$ centered in the support. If $u(v)$ and $u(v')$ belong to the same ball, then
\begin{equation*}
\|u(v')-u(v)\|<r/2
\quad\Longrightarrow\quad
\operatorname{sim}(v',v)
=1-\tfrac12\|u(v')-u(v)\|^2
>1-r^2/8>\lambda.
\end{equation*}
For $P_{V,j}$-almost every $v$, $u(v)$ belongs to a covering ball. Every record whose embedding lies in that ball is eligible. Each covering ball $G\in\mathcal N_j$ has positive probability because its center lies in the support, giving
\begin{equation*}
p_{\lambda,j}(v)\ge
\min_{G\in\mathcal N_j}\Prob\{u(V)\in G\mid Z=j\}
=:p_{\min,j}>0.
\end{equation*}
Taking $p_{\min}=\min_{1\le j\le J}p_{\min,j}>0$ proves Eq.~\eqref{eq:retrieval-positivity}.
\end{remark}

For $v=(x,\ell,j)$, take independent population records $O_1,\ldots,O_M$ with law $P_d$. Conditioning each record on stratum $j$ and similarity to $v$ gives the population mean prediction
\begin{align}
f_d^*(v)
=&\Expectation\left[
\zeta_d(v;O_1,\ldots,O_M)
\mid Z_{O_m}=j,\ 
\operatorname{sim}(V_{O_m},v)\ge\lambda,\ 
m=1,\ldots,M
\right]
\nonumber\\
=&\int \Expectation_\zeta[\zeta_d(v;o_1,\ldots,o_M)]\,
\prod_{m=1}^M P_{j,d}^{\lambda}(do_m\mid v).
\label{eq:population-fs}
\end{align}
With $v$ and the demonstration records fixed, $\Expectation_\zeta$ averages over prompt-order and numerical prediction randomness; the retrieved external context, when used, is fixed by $v$, $d$, and $\mathcal K$. The product measure follows because the independent population records are conditioned separately on eligibility, each with conditional law $P_{j,d}^{\lambda}(\cdot\mid v)$. The independent uniform permutation makes $\Expectation_\zeta[\zeta_d(v;o_1,\ldots,o_M)]$ symmetric in the demonstration records.

\subsection{Demonstration sampling and prediction}
For participant $(i,t)$ in stratum $j=Z_{it}$, the eligible demonstration pool is
\begin{align*}
\mathcal A_{it}(d)
=\bigl\{(k,s):\;&s<t,\ 1\le k\le n_s,\ Z_{ks}=j,\ D_{ks}=d,\
Y_{ks}\text{ is observed in }\mathcal H_{t-1},\\
&\operatorname{sim}(V_{ks},V_{it})\ge\lambda\bigr\}.
\end{align*}
Indices identify distinct participants whose records $(V_{ks},d,Y_{ks})$ are available at stage completion. For few-shot learning, the similarity condition is omitted.

After exploration, when $|\mathcal A_{it}(d)|\ge M$, we independently draw $B$ sets of $M$ records, uniformly without replacement within each set, and independently order each set uniformly at random. As in Eqs.~\textup{(1)}--\textup{(2)}, their predictions are averaged,
\begin{align*}
\widetilde Y_{it}(d)=&\frac1B\sum_{b=1}^B\widetilde Y_{it,b}(d).
\end{align*}
Prompt order remains random when $|\mathcal A_{it}(d)|=M$. During exploration or when the full stratum--arm cell has fewer than $M$ observed outcomes, predictions are zero-shot. If only the similarity-eligible pool is too small, RAG uses the $M$ most similar records for a single prediction. In these cases, $b=1$ denotes the single output. Fallback selection and ordering follow fixed measurable rules, specified for the simulations in Section~\ref{ssec:numerical-conventions}. RAG retains $\mathcal K_{it}(d)$, while few-shot learning uses no retrieved external context.

By Assumption~3(b), the conditional law of each single-prompt output depends on history only through its profile, context, and demonstration set. Conditional independence across replicates then gives the same property for the aggregate given its profile, context, and collection of sampled sets. The expectation $\Expectation_\zeta$ includes the uniform prompt permutation used for these predictions. Exploration and fallback bounds instead use Eq.~\eqref{eq:c1-stored-output-moment} and allow any fixed fallback order.

The conditional independence across participants and the independence of each participant's predictions from their potential outcomes in Assumption~3(b) give
\begin{equation*}
\{\widetilde Y_{it}(d)\}_{i,d}
\independent\{Y_{it}(d)\}_{i,d}
\mid\mathcal H_{t-1},\mathcal K,\{V_{it}\}_i.
\end{equation*}
The procedure stores these predictions in $W_{it}$ before treatment assignment.

\subsection{Population regressions}
The LEAP adjustment augments the low-dimensional covariates $X_{it}$ with $K$ arm-specific predictions. Its population counterpart replaces these predictions by their population means $f_d^*$,
\begin{equation*}
W_{it}= \bigl(X_{it}^\top,\widetilde Y_{it}(1),\ldots,\widetilde Y_{it}(K)\bigr)^\top,\qquad W_{it}^*= \bigl(X_{it}^\top,f_1^*(V_{it}),\ldots,f_K^*(V_{it})\bigr)^\top.
\end{equation*}
Both vectors have fixed dimension $p+K$ under Assumption~1, while the predictions use the full baseline profile $V_{it}$.
With $\omega_j=\Expectation(W_{it}^*\mid Z_{it}=j)$, the population regression quantities in Eq.~\textup{(26)} are
\begin{equation*}
\Sigma_{W,j}= \var(W_{it}^*\mid Z_{it}=j),\qquad \beta_{j,d}^*= \Sigma_{W,j}^{-1}\cov\{W_{it}^*,Y_{it}(d)\mid Z_{it}=j\}.
\end{equation*}
We omit procedure superscripts except in comparisons.
For $Z_{it}=j$, the population projection residual and its defining orthogonality relations are
\begin{align}
r_{it,d}^*=&Y_{it}(d)-\mu_{j,d}-\beta_{j,d}^{*\top}(W_{it}^*-\omega_j),
\quad S_{j,d}^2=\Expectation\{(r_{it,d}^*)^2\mid Z_{it}=j\},
\label{eq:population-residual}\\
\Expectation(r_{it,d}^*\mid Z_{it}=j)=&0,
\quad\Expectation\{(W_{it}^*-\omega_j)r_{it,d}^*\mid Z_{it}=j\}=0.
\label{eq:projection-identities}
\end{align}
The zero conditional mean makes $S_{j,d}^2$ the residual variance in Eq.~\textup{(26)}. The $\mathtt{REG}$ and $\mathtt{ZS}$ projections are defined in the same way, with $W_{it}^*$ replaced by $X_{it}$ and by $W_{it}^{\mathtt{ZS}}$, respectively. Here $W_{it}^{\mathtt{ZS}}$ augments $X_{it}$ with the $K$ predictions from the fixed deterministic zero-shot rule in Remark~1.

\section{Martingale bounds and empirical moments}
\label{ssec:filtration}

The following lemmas establish convergence of cell counts and empirical moments without requiring an allocation limit. These moment bounds support adjustment stability and the regression consistency arguments in Section~\ref{ssec:regression-consistency}.

In the proofs below, $C_0$ denotes a finite constant that may change between bounds. It may depend on fixed parameters and the assumed moment bounds, but not on $N$, participant, stage, or replicate indices, or the realized allocation rule.

\begin{lemma}[Martingale sums]
\label{lem:martingale-tools}
Let $M_{N,t}$ be vector-valued, $\mathcal H_t$-measurable stage increments with $\Expectation(M_{N,t}\mid\mathcal H_{t-1})=0$. If $\Expectation\|M_{N,t}\|^2\le C_0n_t$, then
\begin{align*}
\Expectation\left\|\sum_{t=1}^T M_{N,t}\right\|^2
=&\sum_{t=1}^T\Expectation\|M_{N,t}\|^2\le C_0N,
\quad\frac1N\sum_{t=1}^T M_{N,t}=O_p(N^{-1/2}).
\end{align*}
\end{lemma}

\begin{proof}[Proof of Lemma~\ref{lem:martingale-tools}]
For $s<t$, the increment $M_{N,s}$ is $\mathcal H_{t-1}$-measurable, so
\begin{align*}
\Expectation(M_{N,s}^\top M_{N,t})
=&\Expectation\{M_{N,s}^\top\Expectation(M_{N,t}\mid\mathcal H_{t-1})\}=0.
\end{align*}
Expanding the squared norm therefore removes all cross terms and gives
\begin{align*}
\Expectation\left\|\sum_{t=1}^T M_{N,t}\right\|^2
=&\sum_{t=1}^T\Expectation\|M_{N,t}\|^2
\le C_0\sum_{t=1}^T n_t=C_0N.
\end{align*}
For any $a>0$, Markov's inequality applied to the squared norm yields
\begin{align*}
\Prob\!\left\{\left\|\frac1N\sum_{t=1}^T M_{N,t}\right\|>aN^{-1/2}\right\}
\le&\frac{C_0}{a^2}.
\end{align*}
Taking $a$ sufficiently large proves the stated $O_p(N^{-1/2})$ bound.
\end{proof}

\begin{lemma}[Adaptive empirical moments]
\label{lem:adaptive-lln}
Every growing prefix satisfies
\begin{equation}
\frac{N_{t,j}}{N_t} \to_p p_j,\qquad \frac{N_{t,j,d}}{N_t}
-\frac{p_j}{N_t}\sum_{s\le t}n_s\widehat e_{s,j,d} =O_p(N_t^{-1/2}),
\label{eq:prefix-count-laws}
\end{equation}
and $\Prob\{N_{t,j,d}/N_t\ge p_j\delta/2\}\to1$.
For any square-integrable function $g(X,L,Y(d))$,
\begin{align}
\frac1{N_t}\sum_{s\le t}\sum_i\Indicator(Z_{is}=j,D_{is}=d)
\left[g(X_{is},L_{is},Y_{is})-
\Expectation\{g(X,L,Y(d))\mid Z=j\}\right]
=&O_p(N_t^{-1/2}).
\label{eq:prefix-centered-law}
\end{align}
Equation~\eqref{eq:prefix-centered-law} also holds with $g(X,L,Y(d))$ replaced by a square-integrable baseline function $g(X,L)$. For sums over all participants in stratum $j$, the same result holds after replacing $\Indicator(Z_{is}=j,D_{is}=d)$ by $\Indicator(Z_{is}=j)$ and centering at $\Expectation\{g(X,L)\mid Z=j\}$. Under conditional integrability alone, both versions give $o_p(1)$ instead of $O_p(N_t^{-1/2})$. No limit of the allocation probabilities $\widehat e_{s,j,d}$ is required.
\end{lemma}

\begin{proof}[Proof of Lemma~\ref{lem:adaptive-lln}]
We verify conditional centering and the second-moment bound required by Lemma~\ref{lem:martingale-tools}, first for counts and then for empirical moments. Truncation extends the result to integrable functions.

\textit{Cell counts.}
Fresh enrollment and stagewise randomization under Assumptions~1 and~2 make the centered count increments have conditional mean zero,
\begin{equation*}
\Expectation\left[\sum_i\Indicator(Z_{is}=j)-n_sp_j
\mid\mathcal H_{s-1}\right]= 0,\qquad \Expectation\left[\sum_i\Indicator(Z_{is}=j,D_{is}=d)
-n_sp_j\widehat e_{s,j,d}\mid\mathcal H_{s-1}\right]= 0.
\end{equation*}
Here $\widehat e_{s,j,d}$ is fixed given $\mathcal H_{s-1}$. Both centered increments are $\mathcal H_s$-measurable and bounded in absolute value by $n_s$, so their second moments are at most $n_s^2\le\bar n n_s$. Summing these increments over stages and applying Lemma~\ref{lem:martingale-tools} yields
\begin{equation*}
\frac{N_{t,j}}{N_t}-p_j= O_p(N_t^{-1/2}),\qquad \frac{N_{t,j,d}}{N_t}
-\frac{p_j}{N_t}\sum_{s\le t}n_s\widehat e_{s,j,d}
= O_p(N_t^{-1/2}),
\end{equation*}
which proves Eq.~\eqref{eq:prefix-count-laws}.

To obtain the lower bound on the stratum--arm count, use $\widehat e_{s,j,d}\ge\delta$ and $\sum_{s\le t}n_s=N_t$ to get
\begin{align*}
\frac{p_j}{N_t}\sum_{s\le t}n_s\widehat e_{s,j,d}
\ge&\frac{p_j\delta}{N_t}\sum_{s\le t}n_s
=p_j\delta.
\end{align*}
Thus, if $N_{t,j,d}/N_t<p_j\delta/2$, its deviation from this weighted allocation average must exceed $p_j\delta/2$. Consequently,
\begin{align*}
\Prob\!\left\{\frac{N_{t,j,d}}{N_t}<\frac{p_j\delta}{2}\right\}
\le&\Prob\!\left\{
\left|\frac{N_{t,j,d}}{N_t}
-\frac{p_j}{N_t}\sum_{s\le t}n_s\widehat e_{s,j,d}\right|
>\frac{p_j\delta}{2}
\right\}
\to0.
\end{align*}
The convergence follows from Eq.~\eqref{eq:prefix-count-laws}, since $O_p(N_t^{-1/2})=o_p(1)$ along a growing prefix and $p_j\delta/2>0$. Taking complements gives $\Prob\{N_{t,j,d}/N_t\ge p_j\delta/2\}\to1$.

\textit{Square-integrable functions.}
We verify the same martingale conditions for the centered empirical moment in Eq.~\eqref{eq:prefix-centered-law}. Define
\begin{equation*}
m_{j,d}= \Expectation\{g(X,L,Y(d))\mid Z=j\},\qquad M_s= \sum_i\Indicator(Z_{is}=j,D_{is}=d)
\{g(X_{is},L_{is},Y_{is})-m_{j,d}\}.
\end{equation*}
The stage sum $M_s$ is $\mathcal H_s$-measurable. On $D_{is}=d$, the observed outcome equals $Y_{is}(d)$. Integrating the treatment assignments first gives
\begin{align*}
\Expectation(M_s\mid\mathcal H_{s-1})
=&\widehat e_{s,j,d}\sum_i
\Expectation\left[\Indicator(Z_{is}=j)
\{g(X_{is},L_{is},Y_{is}(d))-m_{j,d}\}
\mid\mathcal H_{s-1}\right]\\
=&n_sp_j\widehat e_{s,j,d}(m_{j,d}-m_{j,d})=0.
\end{align*}
The second equality uses fresh enrollment, so the conditional distribution of each current participant's profile and potential outcomes is the population distribution. Thus $\{M_s\}$ is a martingale difference sequence even though $\widehat e_{s,j,d}$ depends on earlier observations.

To bound its second moment, apply $\|\sum_i u_i\|^2\le n_s\sum_i\|u_i\|^2$ and drop the treatment indicator. This gives
\begin{align*}
\Expectation\|M_s\|^2
\le& n_s\sum_i\Expectation\left\|\Indicator(Z_{is}=j,D_{is}=d)
\{g(X_{is},L_{is},Y_{is})-m_{j,d}\}\right\|^2
\\
\le& n_s^2p_j\Expectation\{\|g(X,L,Y(d))-m_{j,d}\|^2\mid Z=j\}
\le C_0n_s.
\end{align*}
The last inequality uses square integrability and $n_s\le\bar n$. Both conditions of Lemma~\ref{lem:martingale-tools} now hold, so
\begin{align*}
\frac1{N_t}\sum_{s\le t}M_s=O_p(N_t^{-1/2}),
\end{align*}
which is Eq.~\eqref{eq:prefix-centered-law}. For a baseline function $g(X,L)$, use
\begin{align*}
M_s=&\sum_i\Indicator(Z_{is}=j)
\left[g(X_{is},L_{is})-\Expectation\{g(X,L)\mid Z=j\}\right].
\end{align*}
Fresh enrollment again gives conditional mean zero, and the same bound $\Expectation\|M_s\|^2\le C_0n_s$ applies.

\textit{Truncation and cell averages.}
When $g$ is only integrable, the preceding second-moment bound need not hold. We apply the square-integrable result to a bounded truncation and then control the omitted tail. Work coordinatewise and define
\begin{align*}
g_R=&g\Indicator\{|g|\le R\}.
\end{align*}
Write $A_t(g)$ for the centered average in Eq.~\eqref{eq:prefix-centered-law}. For each fixed $R$, the truncated function is square-integrable, so $A_t(g_R)=O_p(N_t^{-1/2})$. Since $0\le\widehat e_{s,j,d}\le1$ and enrollment has the fixed population law,
\begin{align*}
\Expectation|A_t(g)-A_t(g_R)|
\le&\frac1{N_t}\sum_{s\le t}\sum_i
\Expectation\left[\Indicator(Z_{is}=j,D_{is}=d)
\left\{|g-g_R|+
\left|\Expectation(g-g_R\mid Z=j)\right|\right\}\right]\\
\le&2p_j\Expectation\{|g|\Indicator(|g|>R)\mid Z=j\}.
\end{align*}
For $\epsilon>0$, split the error as
\begin{align*}
\Prob\{|A_t(g)|>\epsilon\}
\le&\Prob\{|A_t(g_R)|>\epsilon/2\}
+\Prob\{|A_t(g)-A_t(g_R)|>\epsilon/2\}.
\end{align*}
For fixed $R$, the first term tends to zero by the square-integrable result. Markov's inequality and the tail bound control the second term, giving
\begin{align*}
\limsup_{N_t\to\infty}\Prob\{|A_t(g)|>\epsilon\}
\le&\frac{4p_j}{\epsilon}
\Expectation\{|g|\Indicator(|g|>R)\mid Z=j\}.
\end{align*}
The right side tends to zero as $R\to\infty$ by dominated convergence with integrable envelope $|g|$. Thus $A_t(g)=o_p(1)$ for integrable $g$. Omitting the treatment indicator gives the same conclusion for baseline averages.

Finally, on $N_{t,j,d}>0$, the centered cell average is
\begin{align*}
\frac{\sum_{s\le t}\sum_i\Indicator(Z_{is}=j,D_{is}=d)
g(X_{is},L_{is},Y_{is})}{N_{t,j,d}}-m_{j,d}
=&\frac{A_t(g)}{N_{t,j,d}/N_t}
=o_p(1).
\end{align*}
Here the numerator tends to zero, and the denominator is at least $p_j\delta/2$ with probability tending to one. When $g$ is square-integrable, $A_t(g)=O_p(N_t^{-1/2})$, so the same division gives an $O_p(N_t^{-1/2})$ rate for the centered cell average. Division by $N_{t,j}/N_t\to_p p_j>0$ gives the corresponding stratum conclusions.
\end{proof}

The next lemma verifies the population moment conditions needed to apply Lemma~\ref{lem:adaptive-lln} to regression adjustments and their products.

\begin{lemma}[Population moments and empirical averages]
\label{lem:oracle-moments}
Under Assumptions~1--3, the LEAP population predictions, adjustment vector, and residuals satisfy, for every arm $d$,
\begin{align*}
\Expectation|f_d^*(V)|^4+\Expectation\|W^*\|^4+\Expectation|r_d^*|^4<\infty.
\end{align*}
Along every growing prefix, the (stratum-treatment) cell averages of
\begin{align}
W^*,\quad W^*W^{*\top},\quad Y(d),\quad Y(d)^2,\quad
W^*Y(d),\quad\Indicator\{Y(d)\in\mathcal F\},\quad(r_d^*)^2
\label{eq:c1-oracle-moment-list}
\end{align}
converge in probability to their conditional population moments given $Z=j$. Stratum averages have the same property for quantities depending only on the baseline profile. Writing $\bar W_{t,j,d}^*$ and $\bar W_{t,j}^*$ for the cell and stratum means of $W^*$, respectively, we also have
\begin{equation}
\bar W_{t,j,d}^*-\omega_j= O_p(N_t^{-1/2}), \quad\bar W_{t,j}^*-\omega_j=O_p(N_t^{-1/2}),\quad \frac1{N_t}\sum_{s\le t}\sum_i \bigl(\|W_{is}^*\|^2+Y_{is}^2\bigr)= O_p(1).
\label{eq:oracle-moment-bounds}
\end{equation}
The same empirical conclusions hold for $\mathtt{REG}$ and deterministic $\mathtt{ZS}$ with their corresponding population adjustments and residuals. For $\mathtt{ZS}$, finite second moments suffice.
\end{lemma}

\begin{proof}[Proof of Lemma~\ref{lem:oracle-moments}]
We first prove that the population prediction has a finite fourth moment. For each stratum $j$, Eq.~\eqref{eq:population-fs} gives
\begin{align*}
\Expectation\{|f_d^*(V)|^4\mid Z=j\}
=&\int\left|\int\Expectation_\zeta[\zeta_d(v;o_1,\ldots,o_M)]
\prod_{m=1}^M P_{j,d}^{\lambda}(do_m\mid v)\right|^4\,dP_{V,j}(v)\\
\le&\int\!\int\Expectation_\zeta|\zeta_d(v;o_1,\ldots,o_M)|^4
\prod_{m=1}^M P_{j,d}^{\lambda}(do_m\mid v)\,dP_{V,j}(v).
\end{align*}
The inequality applies Jensen's inequality to the prediction randomness and the eligible demonstration records. Thus it suffices to bound the last integral, which averages the single-prompt output's fourth moment over eligible records and incoming profiles in stratum $j$. We first bound the corresponding integral for unscreened records, then use the retrieval density bound to handle eligibility.

Under the population sampling law, $V,O_1,\ldots,O_M$ are independent. Conditioning each on its own stratum therefore gives
\begin{align*}
&\Prob\!\left\{V\in dv,\ O_1\in do_1,\ldots,O_M\in do_M
\mid Z=j,\ Z_{O_m}=j,\ m=1,\ldots,M\right\}\\
=&\Prob(V\in dv\mid Z=j)
\prod_{m=1}^M\Prob(O_m\in do_m\mid Z_{O_m}=j)\\
=&P_{V,j}(dv)\prod_{m=1}^M P_{j,d}(do_m).
\end{align*}
Given the profile and demonstration records, $\Expectation_\zeta$ averages the remaining prediction randomness. Iterated expectation under the product law above gives the first equality below. Dividing by the conditioning probability $p_j^{M+1}>0$ gives the second.
\begin{align}
&\int\!\int \Expectation_\zeta|\zeta_d(v;o_1,\ldots,o_M)|^4
\prod_{m=1}^M P_{j,d}(do_m)\,dP_{V,j}(v)\nonumber\\
=&\Expectation\!\left[
|\zeta_d(V;O_1,\ldots,O_M)|^4
\mid Z=j,\ Z_{O_m}=j,\ m=1,\ldots,M
\right]\nonumber\\
=&\frac{\Expectation\!\left[
|\zeta_d(V;O_1,\ldots,O_M)|^4
\Indicator(Z=j)\prod_{m=1}^M\Indicator(Z_{O_m}=j)
\right]}{p_j^{M+1}}\nonumber\\
\le& p_j^{-(M+1)}\Expectation|\zeta_d(V;O_1,\ldots,O_M)|^4<\infty.
\label{eq:c1-stratum-output-moment}
\end{align}
The inequality drops the indicators from the nonnegative integrand, and finiteness follows from Assumption~3(c). For the stratum-specific calculations below, $\Expectation_{O_{1:M},\zeta}$ averages over $M$ independent unscreened records with law $P_{j,d}$ and the prediction randomness, leaving $v$ fixed.

Retrieval replaces the unscreened demonstration law by $P_{j,d}^{\lambda}(\cdot\mid v)$. Substituting the density ratios from Eq.~\eqref{eq:retrieval-positivity} into the nonnegative fourth-moment integral gives
\begin{align}
&\int\!\int \Expectation_\zeta|\zeta_d(v;o_1,\ldots,o_M)|^4
\prod_{m=1}^M P_{j,d}^{\lambda}(do_m\mid v)\,dP_{V,j}(v)\nonumber\\
=&\int\!\int \Expectation_\zeta|\zeta_d(v;o_1,\ldots,o_M)|^4
\left\{\prod_{m=1}^M\frac{a_\lambda(v,o_m)}{p_{\lambda,j}(v)}\right\}
\prod_{m=1}^M P_{j,d}(do_m)\,dP_{V,j}(v)\nonumber\\
\le& p_{\min}^{-M}
\int \Expectation_{O_{1:M},\zeta}|\zeta_d(v;O_1,\ldots,O_M)|^4\,dP_{V,j}(v)
<\infty.
\label{eq:c1-eligible-g4-bound}
\end{align}
Equation~\eqref{eq:c1-eligible-g4-bound} bounds the integral in the opening display, proving $\Expectation\{|f_d^*(V)|^4\mid Z=j\}<\infty$. Since the number of strata is finite,
\begin{align*}
\Expectation|f_d^*(V)|^4
=&\sum_jp_j\Expectation\{|f_d^*(V)|^4\mid Z=j\}<\infty.
\end{align*}

The definitions of $W^*$ and $r_d^*$ now transfer these prediction moments to the regression quantities. Squaring $\|W^*\|^2=\|X\|^2+\sum_d|f_d^*(V)|^2$ and applying Cauchy--Schwarz gives the first bound below. Applying $|\sum_{u=1}^3x_u|^4\le27\sum_{u=1}^3|x_u|^4$ to Eq.~\eqref{eq:population-residual} gives the second, with fixed means and slopes absorbed into $C_0$,
\begin{equation*}
\|W^*\|^4\le C_0\left(\|X\|^4+\sum_d|f_d^*(V)|^4\right),\qquad |r_d^*|^4\le C_0\left(1+|Y(d)|^4+\|W^*\|^4\right).
\end{equation*}
Assumption~1 supplies the fourth moments of $X$ and $Y(d)$. Together with the bound for $f_d^*$, these inequalities imply $\Expectation\|W^*\|^4<\infty$ and $\Expectation|r_d^*|^4<\infty$.

The fourth-moment bounds make the quantities in Eq.~\eqref{eq:c1-oracle-moment-list} square-integrable. For the adjustment products, Cauchy--Schwarz gives
\begin{equation*}
\|W^*W^{*\top}\|^2\le \|W^*\|^4,\qquad \Expectation\|W^*Y(d)\|^2\le
\left(\Expectation\|W^*\|^4\,\Expectation|Y(d)|^4\right)^{1/2}<\infty.
\end{equation*}
Lemma~\ref{lem:adaptive-lln} therefore gives their cell-average limits. Its baseline version gives the stratum limits for functions of $W^*$. Applied to $W^*$ itself, these two versions also give the $O_p(N_t^{-1/2})$ mean bounds in Eq.~\eqref{eq:oracle-moment-bounds}.

For the remaining empirical second-moment bound, decompose the full-sample average over the stratum--arm cells. On the event that all cell counts are positive,
\begin{align*}
\frac1{N_t}\sum_{s\le t}\sum_i(\|W_{is}^*\|^2+Y_{is}^2)
=&\sum_{j,d}\frac{N_{t,j,d}}{N_t}
\left\{\frac1{N_{t,j,d}}\sum_{s\le t}\sum_i
\Indicator(Z_{is}=j,D_{is}=d)(\|W_{is}^*\|^2+Y_{is}^2)\right\}.
\end{align*}
Each term in braces is $O_p(1)$ by the cell-average limits. The weights are nonnegative and sum to one, so the full average is $O_p(1)$. Lemma~\ref{lem:adaptive-lln} makes the positive-count event have probability tending to one.

For $\mathtt{REG}$, $W^*=W=X$, and Assumption~1 supplies the fourth moments used in the preceding argument.

For deterministic $\mathtt{ZS}$, the stored vector is already a fixed function of the profile, so $W^{\mathtt{ZS},*}=W^{\mathtt{ZS}}$. With $\omega_j^{\mathtt{ZS}}=\Expectation(W^{\mathtt{ZS}}\mid Z=j)$, the finite covariance matrix $\Sigma_{W,j}^{\mathtt{ZS}}$ in Assumption~1 gives
\begin{align*}
\Expectation(\|W^{\mathtt{ZS}}\|^2\mid Z=j)
=&\operatorname{tr}(\Sigma_{W,j}^{\mathtt{ZS}})+\|\omega_j^{\mathtt{ZS}}\|^2<\infty.
\end{align*}
Since there are finitely many strata, $\Expectation\|W^{\mathtt{ZS}}\|^2<\infty$. No fourth-moment condition on the zero-shot predictions is needed. The $\mathtt{ZS}$ residual defined by Eq.~\eqref{eq:population-residual} satisfies
\begin{align*}
\Expectation\{(r_d^{\mathtt{ZS},*})^2\mid Z=j\}
\le& C_0\left[1+\Expectation\{|Y(d)|^2+\|W^{\mathtt{ZS}}\|^2\mid Z=j\}\right]<\infty,\\
\Expectation\{\|W^{\mathtt{ZS}}Y(d)\|\mid Z=j\}
\le&\left[\Expectation(\|W^{\mathtt{ZS}}\|^2\mid Z=j)
\Expectation\{|Y(d)|^2\mid Z=j\}\right]^{1/2}<\infty.
\end{align*}
These second moments make $W^{\mathtt{ZS}}W^{\mathtt{ZS}\top}$, $W^{\mathtt{ZS}}Y(d)$, and $(r_d^{\mathtt{ZS},*})^2$ integrable. The integrable assertion of Lemma~\ref{lem:adaptive-lln} therefore gives their cell-average limits. The same finite-cell argument used for LEAP gives the empirical second-moment bound in Eq.~\eqref{eq:oracle-moment-bounds}. The outcome and risk limits follow directly from the lemma applied to $Y(d)$, $Y(d)^2$, and $\Indicator\{Y(d)\in\mathcal F\}$.

The adjustment and residual are square-integrable by the preceding bounds. Applying Lemma~\ref{lem:adaptive-lln} to $W^{\mathtt{ZS}}$ and $r_d^{\mathtt{ZS},*}$ therefore gives the stated mean rates and the centered residual-sum bound in Eq.~\eqref{eq:prefix-centered-law}. Its baseline version gives the corresponding stratum mean rate.
\end{proof}

\section{Stability of the LEAP adjustment}
\label{ssec:integrated-mse}

We prove adjustment stability by separating the prediction error into replication variability and error from the finite historical pool. Exploration and fallback predictions are handled separately because they need not converge individually. Throughout this section, Assumptions~1--3 hold.

To isolate replication variability, average over demonstration sampling, prompt ordering, and numerical randomness while holding the history and profile fixed. For a post-exploration participant with $|\mathcal A_{it}(d)|\ge M$, set
\begin{align*}
m_{it,d}
=&\Expectation\{\widetilde Y_{it}(d)
\mid\mathcal H_{t-1},V_{it},\mathcal K_{it}(d)\}.
\end{align*}
Then
\begin{align}
\widetilde Y_{it}(d)
-f_d^*(V_{it})
=&\underbrace{\widetilde Y_{it}(d)-m_{it,d}}_{\varepsilon_{it,d}}
+\underbrace{m_{it,d}-f_d^*(V_{it})}_{h_{it,d}}.
\label{eq:prediction-two-errors}
\end{align}
The replication error $\varepsilon_{it,d}$ arises from using $B$ random predictions from the fixed historical pool. The historical-pool error $h_{it,d}$ compares the mean prediction from that pool with $f_d^*$, which averages independent demonstrations from the eligible population in Eq.~\eqref{eq:population-fs}.

Set $\varepsilon_{it,d}=h_{it,d}=0$ when $t\le T^{\mathtt{init}}$ or $|\mathcal A_{it}(d)|<M$. We will prove the two bounds
\begin{align*}
\Expectation|\varepsilon_{it,d}|^2\le\frac{C_0}{B},\qquad
\Expectation|h_{it,d}|^2\le\frac{C_0}{1+N_{t-1}}.
\end{align*}
The first bound will follow from averaging $B$ conditionally independent predictions once we control the single-prediction variance. The second requires comparing the mean prediction from the adaptive historical pool with the population mean. Thus the two bounds depend on different sample sizes, $B$ and $N_{t-1}$.

To account separately for exploration and fallback, let
\begin{align*}
E_{it}=&\Indicator\{t\le T^{\mathtt{init}}
\text{ or fewer than $M$ records are similarity-eligible for at least one arm}\}.
\end{align*}
We will show that the total squared error on $E_{it}=1$ has bounded expectation. Combining this contribution with the two error bounds gives the following result, which implies Lemma~1.

\begin{lemma}[Prefix mean-square stability]
\label{lem:average-l2}
Under Assumptions~1--3, every growing prefix satisfies
\begin{align}
\Expectation\left\{\frac1{N_t}\sum_{s\le t}\sum_i
\|W_{is}-W_{is}^*\|^2\right\}
\le&\frac{C_0}{B}
+\frac{C_0(1+\log N_t)}{N_t}
=o(1).
\label{eq:average-l2-bound}
\end{align}
\end{lemma}

We first control eligible-pool counts and prediction moments, then establish the two error bounds. Section~\ref{ssec:mean-square-stability} combines them over a growing trial prefix to prove Lemma~\ref{lem:average-l2}.

Section~\ref{ssec:prediction-balance} later combines these separate bounds with average allocation stabilization to justify replacing $W$ by $W^*$ at the $N^{-1/2}$ scale required for inference.

\subsection{Eligible demonstration counts}
\label{ssec:eligible-counts}
Both error bounds require control of the eligible-pool size. Each historical participant has a conditional probability bounded away from zero of contributing an eligible record. We use this bound to show that the probability of an eligible count below a fixed fraction of the historical sample size decreases exponentially, even under adaptive allocation. Fix a stratum $j$, arm $d$, and incoming profile $v$ in stratum $j$. Index participants chronologically and use the demonstration-record notation $O_\ell=(V_\ell,Y_\ell(d))$ for participant $\ell$. Define the eligibility indicator and accumulated count by
\begin{equation*}
A_\ell^\lambda(v)=\Indicator(Z_\ell=j,D_\ell=d)a_\lambda(v,O_\ell),\qquad
c_s(v)=\sum_{\ell\le s}A_\ell^\lambda(v).
\end{equation*}
Thus $A_\ell^\lambda(v)=1$ requires membership in stratum $j$, assignment to arm $d$, and similarity to $v$ of at least $\lambda$. The count $c_s(v)$ is the number of such records among the first $s$ participants. Whenever $A_\ell^\lambda(v)=1$, the potential outcome in $O_\ell$ is observed. Products multiplied by this indicator are defined as zero when it vanishes.

The next lemma controls both the number of eligible records and functions of their contents. Taking $g\equiv1$ gives the inclusion probability. Centered choices of $g$ and their squares will later give martingale differences and second-moment bounds for prediction errors.

\begin{lemma}[Eligible records and counts]
\label{lem:eligible-counts}
Under Assumptions~1--3, fix $j,d$. For $P_{V,j}$-almost every $v$ and any nonnegative measurable function $g$ fixed given $\mathcal G_{\ell-1}$,
\begin{align}
\Expectation\{A_\ell^\lambda(v)g(O_\ell)\mid\mathcal G_{\ell-1}\}
=&p_j\widehat e_{\ell,j,d}p_{\lambda,j}(v)
\int g(o)\,P_{j,d}^{\lambda}(do\mid v).
\label{eq:direct-donor-identity}
\end{align}
The identity also holds for signed $g$ with $\Expectation\{A_\ell^\lambda(v)|g(O_\ell)|\}<\infty$. There exist constants $0<a<p_j\delta p_{\min}/4$, $c>0$, and $C_0<\infty$ such that, uniformly over $s\ge0$ and $P_{V,j}$-almost every $v$,
\begin{align}
\Prob\{c_s(v)<as\}\le& e^{-cs},\qquad
\Prob\{c_s(v)<M\}\le C_0e^{-cs}.
\label{eq:donor-count-tail}
\end{align}
\end{lemma}

\begin{proof}[Proof of Lemma~\ref{lem:eligible-counts}]
Given $\mathcal G_{\ell-1}$, the function $g$ and allocation probability $\widehat e_{\ell,j,d}$ are fixed. The stage product law~\eqref{eq:c1-stage-law} makes assignment within stratum $j$ independent of the current profile and potential outcomes. Fresh enrollment gives stratum probability $p_j$ and conditional record law $P_{j,d}$. Integrating first over assignment and then over the record therefore gives
\begin{align*}
\Expectation\{A_\ell^\lambda(v)g(O_\ell)\mid\mathcal G_{\ell-1}\}
=&\widehat e_{\ell,j,d}\Expectation\{\Indicator(Z_\ell=j)a_\lambda(v,O_\ell)g(O_\ell)\mid\mathcal G_{\ell-1}\}\\*
=&p_j\widehat e_{\ell,j,d}\int a_\lambda(v,o)g(o)\,dP_{j,d}(o)\\*
=&p_j\widehat e_{\ell,j,d}p_{\lambda,j}(v)\int g(o)\,P_{j,d}^{\lambda}(do\mid v).
\end{align*}
The last equality uses $a_\lambda(v,o)P_{j,d}(do)=p_{\lambda,j}(v)P_{j,d}^{\lambda}(do\mid v)$ from Eq.~\eqref{eq:retrieval-positivity}. It expresses the integral over eligible records as their probability multiplied by the conditional mean of $g$.

For counts, take $g\equiv1$. Since $\int 1\,P_{j,d}^{\lambda}(do\mid v)=1$, Eq.~\eqref{eq:direct-donor-identity} gives the probability that participant $\ell$ contributes an eligible record,
\begin{equation*}
\Prob\{A_\ell^\lambda(v)=1\mid\mathcal G_{\ell-1}\}
=p_j\widehat e_{\ell,j,d}p_{\lambda,j}(v)
\ge p_j\delta p_{\min}>0.
\end{equation*}
The lower bound uses $\widehat e_{\ell,j,d}\ge\delta$ from Assumption~2 and $p_{\lambda,j}(v)\ge p_{\min}$ from Eq.~\eqref{eq:retrieval-positivity}. We convert this bound into a bound on the probability of a small pool using $e^{-\theta c_s(v)}$, which is large when the count is small. For $\theta>0$, the binary-valued indicator satisfies
\begin{equation*}
\Expectation\{e^{-\theta A_\ell^\lambda(v)}\mid\mathcal G_{\ell-1}\}
= 1-(1-e^{-\theta})\Prob\{A_\ell^\lambda(v)=1\mid\mathcal G_{\ell-1}\} \le 1-p_j\delta p_{\min}(1-e^{-\theta}).
\end{equation*}
Since $c_\ell(v)=c_{\ell-1}(v)+A_\ell^\lambda(v)$ and $c_{\ell-1}(v)$ is $\mathcal G_{\ell-1}$-measurable, iterated conditional expectation gives the recursion
\begin{equation*}
\Expectation e^{-\theta c_\ell(v)}
= \Expectation\left[e^{-\theta c_{\ell-1}(v)}
\Expectation\{e^{-\theta A_\ell^\lambda(v)}\mid\mathcal G_{\ell-1}\}\right] \le \{1-p_j\delta p_{\min}(1-e^{-\theta})\}
\Expectation e^{-\theta c_{\ell-1}(v)}.
\end{equation*}
Iterating from $c_0(v)=0$ yields
\begin{align*}
\Expectation e^{-\theta c_s(v)}
\le&\{1-p_j\delta p_{\min}(1-e^{-\theta})\}^{s}.
\end{align*}

We now use this moment bound to show that $c_s(v)$ is unlikely to fall below a fixed fraction of $s$. Take $\theta=1$ and choose
\begin{equation*}
0<a<\frac{p_j\delta p_{\min}}4,\qquad
c=p_j\delta p_{\min}(1-e^{-1}-1/2)>0.
\end{equation*}
The exponent $c$ is positive because $1-e^{-1}>1/2$. This choice also applies to the prediction-moment bounds below.

Because $x\mapsto e^{-x}$ is decreasing, a small count corresponds to a large value of $e^{-c_s(v)}$. Applying Markov's inequality to this nonnegative random variable with threshold $e^{-as}$ gives
\begin{equation*}
\Prob\{c_s(v)<as\} = \Prob\{e^{-c_s(v)}>e^{-as}\} \le \frac{\Expectation e^{-c_s(v)}}{e^{-as}} =e^{as}\Expectation e^{-c_s(v)}.
\end{equation*}

We next substitute the preceding moment bound with $\theta=1$. Using $1-x\le e^{-x}$ with $x=p_j\delta p_{\min}(1-e^{-1})$ then gives
\begin{align*}
e^{as}\Expectation e^{-c_s(v)}
\le& e^{as}\{1-p_j\delta p_{\min}(1-e^{-1})\}^s\\*
\le&\exp\{as-p_j\delta p_{\min}(1-e^{-1})s\}\\*
=&\exp\!\left[-\{p_j\delta p_{\min}(1-e^{-1})-a\}s\right].
\end{align*}

Finally, the choice $a<p_j\delta p_{\min}/4<p_j\delta p_{\min}/2$ makes the coefficient in the last exponent satisfy
\begin{equation*}
p_j\delta p_{\min}(1-e^{-1})-a
\ge p_j\delta p_{\min}(1-e^{-1}-1/2)=c.
\end{equation*}
Thus the last exponential is at most $e^{-cs}$, proving the first bound in Eq.~\eqref{eq:donor-count-tail}.

To bound the probability of having fewer than $M$ records, observe that $M\le as$ whenever $s\ge M/a$. Hence
\begin{equation*}
\Prob\{c_s(v)<M\}\le\Prob\{c_s(v)<as\}\le e^{-cs},
\qquad s\ge M/a.
\end{equation*}
For $s<M/a$, choosing $C_0\ge e^{cM/a}$ gives $C_0e^{-cs}\ge1$, which bounds any probability. Thus the second bound in Eq.~\eqref{eq:donor-count-tail} holds for every $s\ge0$.

The argument uses only the conditional inclusion probabilities and therefore allows dependence among the inclusion indicators. In particular, the bounds hold at the completed-stage prefixes $s=N_{t-1}$.
\end{proof}

\subsection{Prediction moments and replication error}
\label{ssec:prediction-moments}
Lemma~\ref{lem:eligible-counts} makes small pools rare. To control their contribution to prediction error, we also need a moment bound uniform in trial size after averaging over histories and profiles. The same bound controls the variance of the $B$-replicate average.

\begin{lemma}[Prediction moments and replication error]
\label{lem:prediction-moments}
Under Assumptions~1--3, for every arm $d$, post-exploration stage $t$, and replicate $1\le b\le B$,
\begin{equation*}
\Expectation\left[\Indicator\{|\mathcal A_{it}(d)|\ge M\}
|\widetilde Y_{it,b}(d)|^4\right]\le C_0,
\end{equation*}
with $C_0$ uniform over $N,t,i,b$. The stored adjustment vectors satisfy
\begin{align}
\sup_{N,t,i}\Expectation\|W_{it}\|^4&<\infty.
\label{eq:c2-stored-fourth}
\end{align}
For the replication error defined in Eq.~\eqref{eq:prediction-two-errors}, including its zero extension during exploration and shortages,
\begin{align}
\Expectation(\varepsilon_{it,d}\mid\mathcal H_{t-1},V_{it},\mathcal K_{it}(d))
=&0,
\quad \Expectation|\varepsilon_{it,d}|^2\le C_0/B.
\label{eq:aggregation-bound}
\end{align}
\end{lemma}

\begin{proof}[Proof of Lemma~\ref{lem:prediction-moments}]
We first bound the fourth moment of one prediction, then use conditional independence to obtain the $1/B$ replication bound. At a post-exploration stage, write $s=N_{t-1}$. For a fixed history and profile $v$ with $c_s(v)\ge M$, uniform subset sampling gives
\begin{align*}
&\Expectation\{|\widetilde Y_{it,b}(d)|^4\mid\mathcal H_{t-1},V_{it}=v\}\\
=&\binom{c_s(v)}M^{-1}
\sum_{\substack{I\subseteq\{1,\ldots,s\}\\|I|=M}}
\left(\prod_{\ell\in I}A_\ell^\lambda(v)\right)
\Expectation_\zeta|\zeta_d(v;(O_\ell)_{\ell\in I})|^4,
\end{align*}
where $I$ is a set of $M$ historical participant indices and $\Expectation_\zeta$ averages prompt ordering and LLM randomness. The product of indicators removes every ineligible subset, so the denominator remains $\binom{c_s(v)}M$, the number of eligible subsets. Writing the sum over all $s$ historical participants does not change the sampling rule.

Take the fixed positive constant $a$ from Lemma~\ref{lem:eligible-counts}. We separate the ranges $as\ge2M$ and $as<2M$ according to the total historical sample size $s$.

\medskip\noindent\textbf{\textit{Larger historical samples with $as\ge2M$.}}
Within this range, we distinguish two cases according to the eligible count $c_s(v)$.

\medskip\noindent\textbf{Case 1}. $c_s(v)\ge as$ (a sufficiently large eligible pool).
We bound the sampling denominator below. For $1\le r\le M$,
\begin{equation*}
\binom{c_s(v)}r
=\frac1{r!}\prod_{u=0}^{r-1}\{c_s(v)-u\}
\ge\frac{(as/2)^r}{r!}.
\end{equation*}
Each factor is at least $as-M+1\ge as/2$. In particular, the number of size-$M$ historical subsets divided by the sampling denominator satisfies
\begin{equation*}
\frac{\binom{s}{M}}{\binom{c_s(v)}M}
\le\frac{s^M/M!}{(as/2)^M/M!}
=\left(\frac2a\right)^M.
\end{equation*}
Because $a$ and $M$ are fixed, this ratio is bounded uniformly in $s$. 

Setting $r=M$ and taking reciprocals gives
\begin{equation*}
\binom{c_s(v)}M^{-1}\le\frac{M!}{(as/2)^M}.
\end{equation*}
In the numerator, drop the assignment and similarity indicators but retain the stratum indicators. The contribution of this case to the fourth moment is therefore bounded by the expectation of
\begin{align}
\frac{M!}{(as/2)^M}
\sum_{\substack{I\subseteq\{1,\ldots,s\}\\|I|=M}}
\left(\prod_{\ell\in I}\Indicator\{Z_\ell=j\}\right)
 \Expectation_\zeta|\zeta_d(v;(O_\ell)_{\ell\in I})|^4.
\label{eq:c2-high-forced-count-sum}
\end{align}

For any fixed subset $I$, independent population tuples give
\begin{equation*}
\Expectation\left[\left(\prod_{\ell\in I}\Indicator\{Z_\ell=j\}\right) \Expectation_\zeta|\zeta_d(v;(O_\ell)_{\ell\in I})|^4\right] = p_j^M\Expectation_{O_{1:M},\zeta}|\zeta_d(v;O_1,\ldots,O_M)|^4,
\end{equation*}
where the records on the right are i.i.d. from $P_{j,d}$. The factor $p_j^M$ is the probability that all $M$ records belong to stratum $j$. Conditional on this event, their joint law is $P_{j,d}^{\otimes M}$. There are $\binom{s}{M}$ subsets in the sum, and
\begin{equation*}
\frac{M!}{(as/2)^M}\binom{s}{M}p_j^M
\le \left(\frac{2p_j}{a}\right)^M.
\end{equation*}
Thus the large-count contribution is at most $C_0\Expectation_{O_{1:M},\zeta}|\zeta_d(v;O_1,\ldots,O_M)|^4$. Here and below, $C_0$ is independent of $v$. The prediction moment may depend on $v$ and is integrable over $P_{V,j}$ by Eq.~\eqref{eq:c1-stratum-output-moment}.

\medskip\noindent\textbf{Case 2}. $M\le c_s(v)<as$ (a smaller eligible pool).
There is at least one eligible subset, so $\binom{c_s(v)}M^{-1}\le1$. The resulting sum contains expectations of the form
\begin{equation*}
\Expectation\left[\Indicator\{M\le c_s(v)<as\}
\left(\prod_{\ell\in I}A_\ell^\lambda(v)\right)
\Expectation_\zeta|\zeta_d(v;(O_\ell)_{\ell\in I})|^4\right].
\end{equation*}
The event $\{c_s(v)<as\}$ and the output both depend on the historical records, so their expectations cannot be factored using the count bound alone. We construct a lower count and delete the indices in $I$ to obtain an event independent of $(O_\ell)_{\ell\in I}$.

We represent the randomization equivalently by generating, for each participant, a fresh seed $\upsilon_\ell\sim\operatorname{Uniform}(0,1)$ independently of the past, current population tuples, and stored predictions. Assign arm $d$ whenever $\upsilon_\ell\in[(d-1)\delta,d\delta)$, and partition $[K\delta,1)$ into pieces of lengths $\widehat e_{\ell,Z_\ell,d}-\delta$. These lengths are nonnegative and sum to $1-K\delta$. Independence of the seeds gives
\begin{align*}
&\Prob\!\left\{D_{it}=a_i\text{ for all }i\mid\mathcal H_{t-1},
\{(V_{it},Y_{it}(1),\ldots,Y_{it}(K))\}_i,
\{\widetilde Y_{it}(d)\}_{i,d}\right\}\\*
=&\prod_i\{\delta+(\widehat e_{t,Z_{it},a_i}-\delta)\}
=\prod_i\widehat e_{t,Z_{it},a_i}.
\end{align*}
This is the assignment law~\eqref{eq:c1-assignment-law}. To preserve the full history law, first draw the population tuples and stored predictions from their original conditional law, then generate assignments with these seeds. Draw the remaining recorded quantities, including replicate sets and outputs, from their original conditional law given the history, current tuples, stored predictions, and assignments. Each stage then has its original joint law, and induction preserves the law through every stage.

The fixed intervals give the required lower count,
\begin{equation*}
F_s(v)=\sum_{\ell\le s}\Indicator\{Z_\ell=j,\ \upsilon_\ell\in[(d-1)\delta,d\delta)\}a_\lambda(v,O_\ell)
\le c_s(v),\qquad
F_s(v)\sim\operatorname{Binomial}\{s,p_j\delta p_{\lambda,j}(v)\}.
\end{equation*}
Falling in this fixed interval guarantees assignment to arm $d$, although the remaining interval can also produce that assignment. Thus $F_s(v)$ counts only a subset of the records counted by $c_s(v)$. For fixed $v$, each auxiliary indicator depends only on its participant's tuple and seed. Independent enrollment and fresh seeds make these indicators independent, with common success probability $p_j\delta p_{\lambda,j}(v)$, giving the binomial law.

To separate the count event from a particular prediction moment, exclude the $M$ participants in its index set $I$ and define
\begin{equation*}
F_{s,-I}(v)=\sum_{\substack{\ell\le s\\\ell\notin I}}
\Indicator\{Z_\ell=j,\ \upsilon_\ell\in[(d-1)\delta,d\delta)\}a_\lambda(v,O_\ell).
\end{equation*}
The count uses only tuples and seeds outside the participant index set $I$. For fixed $v$,
\begin{equation*}
F_{s,-I}(v)\independent(O_\ell)_{\ell\in I},\qquad
\{c_s(v)<as\}\subseteq\{F_s(v)<as\}\subseteq\{F_{s,-I}(v)<as\}.
\end{equation*}
Deleting participants reduces the count and enlarges the below-threshold event. Unlike the original event, the last event is independent of the records in $I$, so it can be used to separate the event probability from the prediction moment.

The deleted count satisfies
\begin{equation*}
F_{s,-I}(v)\sim\operatorname{Binomial}\{s-M,p_j\delta p_{\lambda,j}(v)\},\qquad
p_j\delta p_{\lambda,j}(v)\ge p_j\delta p_{\min}.
\end{equation*}
For $s\ge2M$, the choice $a<p_j\delta p_{\min}/4$ gives $as\le p_j\delta p_{\min}(s-M)/2$. Markov's inequality applied to $e^{-F_{s,-I}(v)}$ then yields
\begin{align*}
\Prob\{F_{s,-I}(v)<as\}
\le& e^{as}\{1-p_j\delta p_{\min}(1-e^{-1})\}^{s-M}\\
\le&\exp\{-p_j\delta p_{\min}(1-e^{-1}-1/2)(s-M)\}\le C_0e^{-cs},
\end{align*}
where $0<c\le p_j\delta p_{\min}(1-e^{-1}-1/2)$ by the choice in the proof of Lemma~\ref{lem:eligible-counts}. The constant $C_0$ absorbs the fixed factor in the exponent and the finitely many $s<2M$. To bound the original small-pool contribution, drop the assignment and similarity indicators and enlarge $\{c_s(v)<as\}$ to $\{F_s(v)<as\}$. Enlarging it further to $\{F_{s,-I}(v)<as\}$ allows the probability and output moment to factor,
\begin{align*}
&\Expectation\left[\left(\prod_{\ell\in I}\Indicator\{Z_\ell=j\}\right)
\Expectation_\zeta|\zeta_d(v;(O_\ell)_{\ell\in I})|^4\Indicator\{F_s(v)<as\}\right]\\
\le&\Prob\{F_{s,-I}(v)<as\}\,p_j^M
\Expectation_{O_{1:M},\zeta}|\zeta_d(v;O_1,\ldots,O_M)|^4.
\end{align*}
Summing over the $\binom{s}{M}$ subsets and applying the exponential bound gives
\begin{align*}
&\Expectation\left[
\sum_{|I|=M}\left(\prod_{\ell\in I}\Indicator\{Z_\ell=j\}\right)
 \Expectation_\zeta|\zeta_d(v;(O_\ell)_{\ell\in I})|^4\Indicator\{F_s(v)<as\}\right]\\*
\le& C_0(1+s)^M e^{-cs}\Expectation_{O_{1:M},\zeta}|\zeta_d(v;O_1,\ldots,O_M)|^4.
\end{align*}

Since $\sup_{s\ge0}(1+s)^Me^{-cs}<\infty$, the small-pool contribution is bounded by a constant times the same population fourth moment as in Case 1.

\medskip\noindent\textbf{\textit{Smaller historical samples with $as<2M$.}}
Here $s<2M/a$, so we control the number of subsets rather than the probability of a small eligible pool. If $s<M$, then $c_s(v)\le s<M$ and the contribution is zero. For $M\le s<2M/a$, on $c_s(v)\ge M$,
\begin{equation*}
\binom{c_s(v)}M^{-1}\le1,\qquad
\binom{s}{M}\le\frac{s^M}{M!}\le\frac{(2M/a)^M}{M!}.
\end{equation*}
Apply the first bound to the conditional fourth-moment formula at the start of the proof. Dropping the assignment and similarity indicators, and then the event $\{c_s(v)\ge M\}$, bounds its expected contribution by
\begin{align*}
&\Expectation\left[
\sum_{\substack{I\subseteq\{1,\ldots,s\}\\|I|=M}}
\left(\prod_{\ell\in I}\Indicator\{Z_\ell=j\}\right)
\Expectation_\zeta|\zeta_d(v;(O_\ell)_{\ell\in I})|^4
\right]\\
=&\binom{s}{M}p_j^M
\Expectation_{O_{1:M},\zeta}|\zeta_d(v;O_1,\ldots,O_M)|^4\\
\le&\frac{(2Mp_j/a)^M}{M!}
\Expectation_{O_{1:M},\zeta}|\zeta_d(v;O_1,\ldots,O_M)|^4\\
\le&C_0\Expectation_{O_{1:M},\zeta}|\zeta_d(v;O_1,\ldots,O_M)|^4.
\end{align*}
The equality uses the same stratum-conditioning argument as Case 1. The coefficient is bounded because $a$ and $M$ are fixed, and the remaining moment is integrable over $P_{V,j}$ by Eq.~\eqref{eq:c1-stratum-output-moment}.

\medskip\noindent\textit{Combining the bounds.}
The two historical-sample ranges cover every $s$. Combining their bounds and integrating over $P_{V,j}$ controls the single-prediction fourth moment. In particular, with $s=N_{t-1}$ and uniformly over $N$, post-exploration stages, participants, and $1\le b\le B_N$,
\begin{equation}
\Expectation\left[\Indicator\{Z_{it}=j,c_s(V_{it})\ge M\}
|\widetilde Y_{it,b}(d)|^4\right] \le  C_0\int\Expectation_{O_{1:M},\zeta}|\zeta_d(v;O_1,\ldots,O_M)|^4\,dP_{V,j}(v)<\infty.
\label{eq:c2-replicate-fourth}
\end{equation}

The replicate bound also controls the stored aggregate. Jensen's inequality gives
\begin{align*}
\left|\frac1B\sum_{b=1}^B\widetilde Y_{it,b}(d)\right|^4
\le&\frac1B\sum_{b=1}^B|\widetilde Y_{it,b}(d)|^4.
\end{align*}
Thus Eq.~\eqref{eq:c2-replicate-fourth} bounds the aggregate's fourth moment uniformly for every $B_N$ after exploration when $|\mathcal A_{it}(d)|\ge M$. During exploration or a shortage, Eq.~\eqref{eq:c1-stored-output-moment} directly bounds the single stored output, with retrieved context when used. Together with $\Expectation\|X\|^4<\infty$ and fixed $K$, these bounds prove Eq.~\eqref{eq:c2-stored-fourth}.

\textit{Replication error.}
Assumption~3(b) makes the $B$ replicate pairs conditionally i.i.d. given the history and current profile. Their centered outputs have zero cross-covariances, so the variance of their average is the single-output variance divided by $B$. For $t>T^{\mathtt{init}}$, integrating this conditional variance gives
\begin{align*}
\Expectation|\varepsilon_{it,d}|^2
=&\frac1B\Expectation\left[\Indicator\{|\mathcal A_{it}(d)|\ge M\}
\var\{\widetilde Y_{it,1}(d)\mid\mathcal H_{t-1},V_{it},\mathcal K_{it}(d)\}\right]\\
\le&\frac1B\Expectation\left[\Indicator\{|\mathcal A_{it}(d)|\ge M\}|\widetilde Y_{it,1}(d)|^2\right]\\
\le&\frac1B\left\{\Expectation\left[\Indicator\{|\mathcal A_{it}(d)|\ge M\}|\widetilde Y_{it,1}(d)|^4\right]\right\}^{1/2}
\le\frac{C_0}{B}.
\end{align*}
The first inequality bounds variance by the second moment, the second uses Cauchy--Schwarz, and the last follows from Eq.~\eqref{eq:c2-replicate-fourth} summed over strata. The indicator $\Indicator\{t>T^{\mathtt{init}},\ |\mathcal A_{it}(d)|\ge M\}$ is measurable given $\mathcal H_{t-1},V_{it},\mathcal K_{it}(d)$, so setting $\varepsilon_{it,d}=0$ when this indicator is zero also preserves conditional centering.

\end{proof}

\subsection{Historical-pool error}
\label{ssec:adaptive-pool-proof}

With replication error controlled, we turn to $h_{it,d}$, the difference between the mean prediction from the historical pool and the population mean. The following lemma bounds this difference after averaging over an independent profile.

\begin{lemma}[Sampling bound for an adaptive demonstration pool]
\label{lem:adaptive-pool-bound}
Under Assumptions~1--3, fix $j,d$ and a post-exploration stage, with $s=N_{t-1}$ completed historical participants. For a profile $v$ in stratum $j$, let $c_s(v)$ count their similarity-eligible records assigned to arm $d$ in stratum $j$, and write these records as $o_1,\ldots,o_{c_s(v)}$. For $c_s(v)\ge M$, define
\begin{align*}
U_s(v)
=&\binom{c_s(v)}{M}^{-1}
\sum_{1\le r_1<\cdots<r_M\le c_s(v)}
\Expectation_\zeta[\zeta_d(v;o_{r_1},\ldots,o_{r_M})].
\end{align*}
Thus $U_s(v)$ averages over all size-$M$ subsets of the realized eligible pool, prompt ordering, and LLM randomness, holding the pool and $v$ fixed. Set $U_s(v)=f_d^*(v)$ when $c_s(v)<M$. Then
\begin{align*}
\Expectation\int|U_s(v)-f_d^*(v)|^2
\Indicator\{c_s(v)\ge M\}\,dP_{V,j}(v)
\le& \frac{C_0}{1+s}.
\end{align*}
The profile is independent of the historical pool, and the outer expectation averages over that pool. Consequently, the historical-pool error in Eq.~\eqref{eq:prediction-two-errors} satisfies
\begin{align}
\Expectation|h_{it,d}|^2
\le&\frac{C_0}{1+N_{t-1}}.
\label{eq:historical-mse}
\end{align}
The zero extension of $h_{it,d}$ makes this bound valid during exploration and shortages as well.
\end{lemma}

\begin{proof}[Proof of Lemma~\ref{lem:adaptive-pool-bound}]
We express $U_s(v)-f_d^*(v)$ as centered sums and bound their second moments by martingale orthogonality. The count bound in Lemma~\ref{lem:eligible-counts} then controls the random denominator, yielding the $1/(1+s)$ rate. Fix $v$ and use the historical records, eligibility indicators, and counts from Section~\ref{ssec:eligible-counts}. On $c_s(v)\ge M$, the formula for $U_s(v)$ in Lemma~\ref{lem:adaptive-pool-bound} can be written over all historical indices by inserting the eligibility indicators,
\begin{align*}
U_s(v)
=&\binom{c_s(v)}{M}^{-1}
\sum_{1\le\ell_1<\cdots<\ell_M\le s}
\left(\prod_{u=1}^M A_{\ell_u}^\lambda(v)\right)
\Expectation_\zeta[\zeta_d(v;O_{\ell_1},\ldots,O_{\ell_M})].
\end{align*}

\textit{Centered components.}
We decompose the prediction kernel into components whose conditional means vanish when the latest historical record is integrated out. This centering will remove cross terms between increments at different historical indices when we bound the squared sums. Equation~\eqref{eq:direct-donor-identity} gives this property for an integrable $g$ fixed given $\mathcal G_{\ell-1}$,
\begin{equation*}
\int g(o)\,P_{j,d}^{\lambda}(do\mid v)=0\ \text{almost surely}
\quad\Longrightarrow\quad
\Expectation\{A_\ell^\lambda(v)g(O_\ell)\mid\mathcal G_{\ell-1}\}=0.
\end{equation*}
We construct the centered components by subtracting population averages. Write $k_r$ for the order-$r$ component, keeping $h_{it,d}$ for the historical-pool error in Eq.~\eqref{eq:prediction-two-errors}. For almost every $v$ and $r=1,\ldots,M$, define
\begin{align}
k_r(v;o_1,\ldots,o_r)
=&\sum_{I\subseteq\{1,\ldots,r\}}(-1)^{r-|I|}
\int \Expectation_\zeta[\zeta_d(v;o_I,\bm o')]
\,\prod_{m=1}^{M-|I|}P_{j,d}^{\lambda}(do_m'\mid v).
\label{eq:c2-canonical-alternating}
\end{align}
Here $o_I$ collects the records indexed by $I$ in increasing order, and $\bm o'=(o'_1,\ldots,o'_{M-|I|})$ denotes the remaining demonstration records. Each term holds $o_I$ fixed and averages $\bm o'$ after averaging prediction randomness. An integral over zero records leaves its integrand unchanged. For $I=\emptyset$, the integral is $f_d^*(v)$, so its signed contribution is $(-1)^r f_d^*(v)$.

For $r=1$, both $v$ and $o_1$ are fixed, while the other $M-1$ records are averaged over the eligible population. Subtracting the full population mean gives
\begin{equation*}
k_1(v;o_1)=\int\Expectation_\zeta[\zeta_d(v;o_1,o_2,\ldots,o_M)]
\prod_{m=2}^M P_{j,d}^{\lambda}(do_m\mid v)-f_d^*(v).
\end{equation*}
Averaging over $o_1$ gives $\int k_1(v;o_1)\,P_{j,d}^{\lambda}(do_1\mid v)=f_d^*(v)-f_d^*(v)=0$ by Eq.~\eqref{eq:population-fs}. For larger $r$, the alternating sum removes the effects of lower-order subsets. Inclusion--exclusion gives
\begin{align}
\Expectation_\zeta[\zeta_d(v;o_1,\ldots,o_M)]-f_d^*(v)
=&\sum_{r=1}^M\ \sum_{\substack{I\subseteq\{1,\ldots,M\}\\|I|=r}}
k_r(v;o_I).
\label{eq:direct-kernel-decomposition}
\end{align}
The outer sum adds all subsets at every order. For example, when $M=3$, its order-two terms are $k_2(v;o_1,o_2)$, $k_2(v;o_1,o_3)$, and $k_2(v;o_2,o_3)$. The alternating signs are already included in the definition of each component.

For an argument $o_m$, pair each subset $I$ not containing $m$ with $I\cup\{m\}$. Integrating over $o_m$ turns the latter term into the former. Their signs are opposite, so
\begin{align}
\int k_r(v;o_1,\ldots,o_r)\,P_{j,d}^{\lambda}(do_m\mid v)=&0,
\quad m=1,\ldots,r.
\label{eq:c2-canonical-centering}
\end{align}
To use martingale orthogonality, these centered components must also be square-integrable. Equation~\eqref{eq:c2-canonical-alternating} has one term for each of the $2^r$ subsets of $\{1,\ldots,r\}$, and $|\sum_{k=1}^{2^r}x_k|^2\le2^r\sum_{k=1}^{2^r}|x_k|^2$. Conditional Jensen bounds each integrated square by the full prediction second moment, so
\begin{align*}
\int|k_r(v;o_1,\ldots,o_r)|^2\,\prod_{m=1}^r P_{j,d}^{\lambda}(do_m\mid v)
\le&4^r\int\bigl|\Expectation_\zeta[\zeta_d(v;o_1,\ldots,o_M)]\bigr|^2
\prod_{m=1}^M P_{j,d}^{\lambda}(do_m\mid v)\\
\le&4^r\int\Expectation_\zeta|\zeta_d(v;o_1,\ldots,o_M)|^2
\prod_{m=1}^M P_{j,d}^{\lambda}(do_m\mid v).
\end{align*}
By Cauchy--Schwarz and Eq.~\eqref{eq:c1-eligible-g4-bound}, the right side is integrable over $P_{V,j}$. The centered components therefore have finite second moments after integration over the incoming profile. They are jointly measurable because they integrate the fixed measurable output rule against $P_{j,d}^{\lambda}(\cdot\mid v)$. Define them arbitrarily on the null sets where these integrals are undefined.

\textit{Connecting the components to the target error.}
To use the decomposition in $U_s(v)$, we first check that it holds for the eligible records in the trial history. The population decomposition and centering identities can fail only on record combinations with population probability zero. For a fixed historical tuple, apply Eq.~\eqref{eq:direct-donor-identity} from the latest record backwards, bounding each allocation probability by one. This bounds the probability that the tuple is eligible and an identity fails by a finite multiple of the corresponding population probability, which is zero. Tonelli's theorem then allows us to exchange expectation over the history and integration over $v$. Thus, almost surely, the identities hold for $P_{V,j}$-almost every $v$, simultaneously for all eligible historical tuples and prefixes because there are only countably many of them.

For each order $r$, collect the centered components over eligible historical subsets in
\begin{align*}
T_{r,s}(v)
=&\sum_{1\le\ell_1<\cdots<\ell_r\le s}
\left(\prod_{u=1}^r A_{\ell_u}^\lambda(v)\right)
k_r(v;O_{\ell_1},\ldots,O_{\ell_r}).
\end{align*}
Substitute Eq.~\eqref{eq:direct-kernel-decomposition} into the definition of $U_s(v)$. Each eligible size-$r$ subset can be completed to a size-$M$ subset by choosing $M-r$ records from the remaining $c_s(v)-r$. It therefore appears $\binom{c_s(v)-r}{M-r}$ times in the average, with weight
\begin{equation*}
\frac{\binom{c_s(v)-r}{M-r}}{\binom{c_s(v)}M}
=\frac{\binom Mr}{\binom{c_s(v)}r}.
\end{equation*}
Thus, on $c_s(v)\ge M$,
\begin{align}
U_s(v)-f_d^*(v)
=&\sum_{r=1}^M\frac{\binom Mr}{\binom{c_s(v)}r}T_{r,s}(v).
\label{eq:direct-adaptive-ustat}
\end{align}
Taking the square and using $|\sum_{r=1}^M x_r|^2\le M\sum_{r=1}^M|x_r|^2$ gives
\begin{equation*}
|U_s(v)-f_d^*(v)|^2
\le M\sum_{r=1}^M
\left\{\frac{\binom Mr}{\binom{c_s(v)}r}\right\}^{\!2}|T_{r,s}(v)|^2.
\end{equation*}
We therefore first bound the second moments of $T_{r,s}(v)$ and then control the random denominators by separating large and small eligible pools.

\textit{Second moments of the centered sums.}
We first transfer the population second-moment bound to actual historical records. For fixed indices $\ell_1<\cdots<\ell_r$, apply Eq.~\eqref{eq:direct-donor-identity} to the latest record, holding the earlier masked records fixed,
\begin{align*}
&\Expectation\left[\left(\prod_{u=1}^r A_{\ell_u}^\lambda(v)\right)
|k_r(v;O_{\ell_1},\ldots,O_{\ell_r})|^2\right]\\
=&p_jp_{\lambda,j}(v)\Expectation\left[\left(\prod_{u=1}^{r-1}A_{\ell_u}^\lambda(v)\right)
\widehat e_{\ell_r,j,d}\right.\left.\times\int|k_r(v;O_{\ell_1},\ldots,O_{\ell_{r-1}},o)|^2
\,P_{j,d}^{\lambda}(do\mid v)\right].
\end{align*}
The integrand is nonnegative, so replacing $\widehat e_{\ell_r,j,d}$ by one gives an upper bound and removes the allocation factor, which may depend on the earlier records. If $r>1$, we apply the same conditional-expectation identity to $O_{\ell_{r-1}}$ and continue backwards. Each step contributes a factor $p_jp_{\lambda,j}(v)$ and replaces one historical record by an integral under $P_{j,d}^{\lambda}(\cdot\mid v)$. After all $r$ steps,
\begin{align}
&\Expectation\left[\left(\prod_{u=1}^r A_{\ell_u}^\lambda(v)\right)
|k_r(v;O_{\ell_1},\ldots,O_{\ell_r})|^2\right]
\nonumber\\*
\le&\{p_jp_{\lambda,j}(v)\}^r
\int|k_r(v;o_1,\ldots,o_r)|^2\prod_{m=1}^rP_{j,d}^{\lambda}(do_m\mid v).
\label{eq:c2-masked-product-bound}
\end{align}
We will show that centering bounds the second moment of the entire sum by the same bound multiplied by the number of size-$r$ subsets,
\begin{align}
\Expectation|T_{r,s}(v)|^2
\le&\{p_jp_{\lambda,j}(v)\}^r\binom{s}{r}
\int|k_r(v;o_1,\ldots,o_r)|^2\prod_{m=1}^rP_{j,d}^{\lambda}(do_m\mid v).
\label{eq:direct-canonical-sum-bound}
\end{align}

We use the zero integral in Eq.~\eqref{eq:c2-canonical-centering} to obtain conditionally centered increments even though the pool is adaptive. Group the terms of $T_{r,s}(v)$ by their last index $\ell_r$, so that Eq.~\eqref{eq:direct-donor-identity} can integrate the newest record conditional on the earlier ones. The increment at participant $\ell$ is
\begin{align*}
T_{r,\ell}(v)-T_{r,\ell-1}(v)
=&A_\ell^\lambda(v)
\sum_{1\le\ell_1<\cdots<\ell_{r-1}<\ell}
\left(\prod_{u=1}^{r-1}A_{\ell_u}^\lambda(v)\right)
k_r(v;O_{\ell_1},\ldots,O_{\ell_{r-1}},O_\ell).
\end{align*}
For $r=1$ the right side is $A_\ell^\lambda(v) k_1(v;O_\ell)$. The earlier masked records are $\mathcal G_{\ell-1}$-measurable. The historical-record identity~\eqref{eq:direct-donor-identity} and the zero integral~\eqref{eq:c2-canonical-centering} in the last argument $m=r$ give
\begin{align*}
\Expectation\{T_{r,\ell}(v)-T_{r,\ell-1}(v)\mid\mathcal G_{\ell-1}\}=&0.
\end{align*}

The increments are $\mathcal G_\ell$-measurable because each nonzero summand contains only eligible arm-$d$ records with observed outcomes. Their square integrability follows from Eq.~\eqref{eq:c2-masked-product-bound} and the finite number of summands. Thus they are martingale differences and are orthogonal across $\ell$, by the argument in Lemma~\ref{lem:martingale-tools} applied to $\mathcal G_\ell$.

We prove Eq.~\eqref{eq:direct-canonical-sum-bound} by induction for any symmetric square-integrable kernel centered in each argument, and then apply the result to $k_r$. At order one, centering makes the increments orthogonal, while Eq.~\eqref{eq:direct-donor-identity} bounds each squared increment. Written for $k_1$, this bound is
\begin{align*}
\Expectation|A_\ell^\lambda(v) k_1(v;O_\ell)|^2
\le&p_jp_{\lambda,j}(v)\int|k_1(v;o)|^2P_{j,d}^{\lambda}(do\mid v).
\end{align*}
Summing the orthogonal increments gives the order-one bound,
\begin{equation*}
\Expectation|T_{1,s}(v)|^2
\le p_jp_{\lambda,j}(v)s\int|k_1(v;o)|^2P_{j,d}^{\lambda}(do\mid v).
\end{equation*}

Suppose the order-$(r-1)$ bound holds for every symmetric square-integrable function centered in each argument. For $P_{j,d}^{\lambda}(\cdot\mid v)$-almost every $o$, the function $k_r(v;\cdot,o)$ has these properties in its first $r-1$ arguments. Integrating the actual last record conditional on the earlier history, bounding its allocation probability by one, and applying the induction hypothesis gives
\begin{align*}
&\Expectation|T_{r,\ell}(v)-T_{r,\ell-1}(v)|^2\\*
\le&p_jp_{\lambda,j}(v)\int\Expectation\left|
\sum_{1\le\ell_1<\cdots<\ell_{r-1}<\ell}
\left(\prod_{u=1}^{r-1}A_{\ell_u}^\lambda(v)\right)
 k_r(v;O_{\ell_1},\ldots,O_{\ell_{r-1}},o)
\right|^2P_{j,d}^{\lambda}(do\mid v)\\*
\le&\{p_jp_{\lambda,j}(v)\}^r\binom{\ell-1}{r-1}
\int|k_r(v;o_1,\ldots,o_r)|^2\prod_{m=1}^rP_{j,d}^{\lambda}(do_m\mid v).
\end{align*}
Since $T_{r,0}=0$, summing the orthogonal increments and using
$\sum_{\ell=1}^s\binom{\ell-1}{r-1}=\binom sr$ yields
\begin{equation*}
\Expectation|T_{r,s}(v)|^2 = \sum_{\ell=1}^s\Expectation|T_{r,\ell}(v)-T_{r,\ell-1}(v)|^2 \le \{p_jp_{\lambda,j}(v)\}^r\binom sr \int|k_r(v;o_1,\ldots,o_r)|^2\prod_{m=1}^rP_{j,d}^{\lambda}(do_m\mid v).
\end{equation*}
This proves Eq.~\eqref{eq:direct-canonical-sum-bound}.

\textit{Bounding the historical-pool error.}
We now return to Eq.~\eqref{eq:direct-adaptive-ustat} and separate the historical-sample ranges as in Lemma~\ref{lem:prediction-moments}.

\medskip\noindent\textit{Larger historical samples with $as\ge2M$.}
Within this range, we distinguish two cases according to the eligible count $c_s(v)$.

\medskip\noindent\textbf{Case 1}. $c_s(v)\ge as$.
\begingroup\emergencystretch=2em
The binomial-coefficient bound used before Eq.~\eqref{eq:c2-high-forced-count-sum} gives $\binom{c_s(v)}{r}\ge(as/2)^r/r!$ for every $1\le r\le M$. Applying this bound to the squared-error inequality following Eq.~\eqref{eq:direct-adaptive-ustat}, then using Eq.~\eqref{eq:direct-canonical-sum-bound}, gives
\par\endgroup
\begin{align}
&\Expectation\int|U_s(v)-f_d^*(v)|^2
\Indicator\{c_s(v)\ge as\}\,dP_{V,j}(v)
\nonumber\\
\le& C_0\sum_{r=1}^M s^{-2r}\binom{s}{r}\int\!\int|k_r(v;o_1,\ldots,o_r)|^2\prod_{m=1}^rP_{j,d}^{\lambda}(do_m\mid v)\,dP_{V,j}(v)
\le\frac{C_0}{s}.
\label{eq:direct-high-count-bound}
\end{align}
Here the random denominator is bounded below before taking expectations. The final rate follows from
\begin{equation*}
s^{-2r}\binom sr\le\frac{s^{-r}}{r!}\le\frac1s,
\qquad s\ge1,\quad 1\le r\le M,
\end{equation*}
together with fixed $M$ and the integrated second-moment bound for $k_r$.

\medskip\noindent\textbf{Case 2}. $M\le c_s(v)<as$.
Here we use the fourth-moment bound already proved in Lemma~\ref{lem:prediction-moments} together with the small probability of this event. First average prediction randomness and then the uniformly sampled demonstration set. Jensen's inequality gives, on $c_s(v)\ge M$,
\begin{align*}
|U_s(v)|^4
\le&\binom{c_s(v)}M^{-1}
\sum_{1\le r_1<\cdots<r_M\le c_s(v)}
\Expectation_\zeta|\zeta_d(v;o_{r_1},\ldots,o_{r_M})|^4.
\end{align*}
The right side is the conditional fourth moment of a single prediction from the historical pool. Lemma~\ref{lem:prediction-moments}, specifically Eq.~\eqref{eq:c2-replicate-fourth}, bounds its integral over histories and profiles. Lemma~\ref{lem:oracle-moments} bounds $\int|f_d^*(v)|^4\,dP_{V,j}(v)$. The inequality $|U_s-f_d^*|^4\le8(|U_s|^4+|f_d^*|^4)$ therefore gives
\begin{align*}
\Expectation\int|U_s(v)-f_d^*(v)|^4
\Indicator\{c_s(v)\ge M\}\,dP_{V,j}(v)\le& C_0.
\end{align*}

To control the low-count contribution, combine this fourth-moment bound with the event probability in Eq.~\eqref{eq:donor-count-tail}. Cauchy--Schwarz on the joint law of the history and an independent profile with law $P_{V,j}$ gives
\begin{align}
&\Expectation\int|U_s(v)-f_d^*(v)|^2
\Indicator\{M\le c_s(v)<as\}\,dP_{V,j}(v)\nonumber\\
\le& C_0\left[\int\Prob\{c_s(v)<as\}\,dP_{V,j}(v)\right]^{1/2}
\le C_0e^{-cs/2}.
\label{eq:c2-low-count-bound}
\end{align}
\medskip\noindent\textit{Smaller historical samples with $as<2M$.}
Here the total historical sample size is bounded by $2M/a$. The fourth-moment bound above holds for all $s$, so Cauchy--Schwarz gives
\begin{align*}
&\Expectation\int|U_s(v)-f_d^*(v)|^2\Indicator\{c_s(v)\ge M\}\,dP_{V,j}(v)\\
\le&\left\{\Expectation\int|U_s(v)-f_d^*(v)|^4\Indicator\{c_s(v)\ge M\}\,dP_{V,j}(v)\right\}^{1/2}
\le C_0
\le\frac{C_0(1+2M/a)}{1+s}.
\end{align*}
Absorbing the fixed factor $1+2M/a$ into $C_0$ gives the required rate for this range, without a small-probability argument.

\medskip\noindent\textit{Combining the bounds.}
For $as\ge2M$, Case 1 contributes at most $C_0/s$ and Case 2 at most $C_0e^{-cs/2}$. Both are bounded by $C_0/(1+s)$ after increasing $C_0$. Combining them with the smaller-history bound proves
\begin{align}
\Expectation\int|U_s(v)-f_d^*(v)|^2
\Indicator\{c_s(v)\ge M\}\,dP_{V,j}(v)
\le&\frac{C_0}{1+s}.
\label{eq:direct-historical-mse}
\end{align}
It remains to apply the sampling bound to the historical-pool error in Eq.~\eqref{eq:prediction-two-errors}. For a post-exploration participant in stratum $j$, take $s=N_{t-1}$. For $v=V_{it}$, the count is $c_s(V_{it})=|\mathcal A_{it}(d)|$. Uniform subset sampling makes $U_s(V_{it})$ the conditional mean of each replicate and hence of their aggregate. Therefore, on $|\mathcal A_{it}(d)|\ge M$,
\begin{align}
m_{it,d}=&U_s(V_{it}),\qquad
h_{it,d}=U_s(V_{it})-f_d^*(V_{it}).
\label{eq:conditional-ustat}
\end{align}
To evaluate the integrated bound~\eqref{eq:direct-historical-mse} at $V_{it}$, Assumption~1 gives a fresh population profile conditional on $\mathcal H_{t-1}$. Consequently,
\begin{equation*}
\Expectation\left[\Indicator\{Z_{it}=j,c_s(V_{it})\ge M\} |U_s(V_{it})-f_d^*(V_{it})|^2\right] = p_j\Expectation\int|U_s(v)-f_d^*(v)|^2 \Indicator\{c_s(v)\ge M\}\,dP_{V,j}(v).
\end{equation*}

Equation~\eqref{eq:direct-historical-mse} bounds the right side by $p_jC_0/(1+s)$. Summing over the fixed strata proves Eq.~\eqref{eq:historical-mse}. The zero extension of $h_{it,d}$ covers exploration and shortages.
\end{proof}

\subsection{Mean-square stability}
\label{ssec:mean-square-stability}

The remaining contribution comes from exploration and fallback. The next lemma records its total bound, which Section~\ref{ssec:prediction-balance} also uses to control differences in mean prediction errors.

\begin{lemma}[Exploration and fallback contributions]
\label{lem:exceptional-contributions}
Under Assumptions~1--3, the indicator $E_{it}$ defined above satisfies
\begin{align}
\Expectation\sum_{t=1}^T\sum_i E_{it}\le C_0,\qquad
\Expectation\sum_{t=1}^T\sum_i E_{it}\|W_{it}-W_{it}^*\|^2\le C_0,
\label{eq:early-moment-bound}
\end{align}
uniformly over $N$. Both sums are therefore $O_p(1)$.
\end{lemma}

\begin{proof}[Proof of Lemma~\ref{lem:exceptional-contributions}]
Exploration and fallback contribute a bounded total error because exploration has fixed length and subsequent shortages become exponentially unlikely. The indicator $E_{it}$ is measurable given $\mathcal H_{t-1}$ and $V_{it}$ and includes both zero-shot fallback and the single-prediction fallback under RAG. After exploration, Eq.~\eqref{eq:donor-count-tail} and a union bound over the fixed cells give $\Prob(E_{it}=1)\le C_0e^{-cN_{t-1}}$. Since $n_t\le\bar n$ and $N_{t-1}\ge t-1$,
\begin{equation*}
\Expectation\sum_{t,i}E_{it}
\le \bar nT^{\mathtt{init}}+C_0\bar n\sum_{t>T^{\mathtt{init}}}e^{-c(t-1)}
\le C_0.
\end{equation*}

Equation~\eqref{eq:c2-stored-fourth} and Lemma~\ref{lem:oracle-moments} bound the fourth moments of $W_{it}$ and $W_{it}^*$. For $t>T^{\mathtt{init}}$, Cauchy--Schwarz therefore gives the per-observation bound
\begin{align*}
\Expectation\{E_{it}\|W_{it}-W_{it}^*\|^2\}
\le&\Prob(E_{it}=1)^{1/2}
\left\{\Expectation\|W_{it}-W_{it}^*\|^4\right\}^{1/2}\le C_0e^{-cN_{t-1}/2}.
\end{align*}
Summing this bound and adding the at most $\bar nT^{\mathtt{init}}$ exploration participants yields
\begin{align*}
\Expectation\sum_{t,i}E_{it}\|W_{it}-W_{it}^*\|^2
\le&C_0\bar nT^{\mathtt{init}}
+C_0\bar n\sum_{t>T^{\mathtt{init}}}e^{-c(t-1)/2}
\le C_0.
\end{align*}
Markov's inequality makes both totals $O_p(1)$. Their contribution to the average squared discrepancy therefore vanishes, even though individual fallback predictions need not approach $f_d^*$.

\end{proof}

\begin{proof}[Proof of Lemma~\ref{lem:average-l2}]
Lemmas~\ref{lem:prediction-moments}, \ref{lem:adaptive-pool-bound}, and~\ref{lem:exceptional-contributions} control the three parts of the prediction error. We combine these bounds over the trial prefix to prove Eq.~\eqref{eq:average-l2-bound}.
On $\{E_{is}=0\}$, use the prediction decomposition~\eqref{eq:prediction-two-errors} coordinatewise and $\|u+v\|^2\le2\|u\|^2+2\|v\|^2$. The $X_{is}$ coordinates of $W_{is}$ and $W_{is}^*$ cancel. Equations~\eqref{eq:aggregation-bound} and~\eqref{eq:historical-mse} bound the expected total contribution of the observations with $E_{is}=0$ by
\begin{align*}
\frac{C_0N_t}{B}
+C_0\sum_{s\le t}\frac{n_s}{1+N_{s-1}}.
\end{align*}

For $N_{s-1}<\ell\le N_s$, we have
$\ell\le\bar n(1+N_{s-1})$. Hence
\begin{align*}
\sum_{s\le t}\frac{n_s}{1+N_{s-1}}
\le&\bar n\sum_{\ell=1}^{N_t}\frac1\ell
\le C_0(1+\log N_t).
\end{align*}
Add the exceptional contribution, which is at most $C_0$ by Eq.~\eqref{eq:early-moment-bound}, and divide by $N_t$. This proves Eq.~\eqref{eq:average-l2-bound}. Its two terms vanish separately as $B\to\infty$ and $N_t\to\infty$, which is why no relative rate between them is needed. Markov's inequality then gives the prefix convergence in probability~\textup{(25)} stated in Lemma~1.
\end{proof}

\section{Consistency of regression quantities}
\label{ssec:regression-consistency}

Lemma~\ref{lem:coefficient-consistency} establishes consistency of the regression quantities used for allocation updates and treatment effect estimation in Theorems~1 and~2. The proof combines the population moment limits in Lemma~\ref{lem:oracle-moments} with the prefix stability bound~\eqref{eq:average-l2-bound} to show that stored vectors have the same empirical moment limits. The fit in Eq.~\textup{(16)} regresses $Y$ on $W-\bar W_{t,j}$ separately in each stratum--arm cell, using data through stage $t$. Residual variances are the cell averages of squared fitted residuals, as in Eq.~\textup{(5)}. For the Objective-II allocation update, the lemma also establishes consistency of the unfavorable-outcome probabilities estimated in Eq.~\textup{(10)}.

For $N_{t,j}>0$, define the empirical covariance of the stored adjustment vectors by
\begin{align*}
\widehat\Sigma_{t,W,j}
&:=\frac1{N_{t,j}}\sum_{\substack{s\le t,\,i\\Z_{is}=j}}
(W_{is}-\bar W_{t,j})(W_{is}-\bar W_{t,j})^\top.
\end{align*}
Set this matrix to zero when $N_{t,j}=0$. The divisor $N_{t,j}-1$ gives the same consistency limit because $N_{t,j}\to_p\infty$ along every growing prefix.

\begin{lemma}[Consistency of regression quantities]
\label{lem:coefficient-consistency}
Under Assumptions~1--3, every growing prefix satisfies
\begin{equation}
\widehat\beta_{t,j,d} \to_p\beta_{j,d}^*,\qquad \widehat\alpha_{t,j,d} \to_p\mu_{j,d},\qquad \widehat S_{t,j,d}^{2} \to_p S_{j,d}^2.
\label{eq:prefix-nuisance-consistency}
\end{equation}
The stratum proportions, adjustment covariances, unfavorable-outcome risks, marginal arm means, and gradient of $\psi$ also satisfy
\begin{equation*}
\widehat p_{t,j} \to_p p_j,\qquad \widehat\Sigma_{t,W,j} \to_p\Sigma_{W,j},\qquad \widehat\mu_{t,j,d}^{\mathsf F} \to_p\mu_{j,d}^{\mathsf F},\qquad \widehat\mu_{t,d} \to_p\mu_d,\qquad \nabla \psi(\widehat{\boldsymbol\mu}_t) \to_p\nabla \psi(\boldsymbol\mu).
\end{equation*}
The same conclusions hold for $\mathtt{REG}$ and deterministic $\mathtt{ZS}$, including a $\mathtt{REG}$ fit to each procedure's own history. No allocation limit is required.
\end{lemma}

\begin{proof}[Proof of Lemma~\ref{lem:coefficient-consistency}]
Lemma~\ref{lem:oracle-moments} gives all required first and second empirical moment limits for the population adjustment vectors. For $\mathtt{REG}$ and deterministic $\mathtt{ZS}$, these are already the stored vectors. For LEAP, we show that replacing $W_{is}^*$ by $W_{is}$ preserves the moment limits.

\textit{From full-sample stability to cell moments.}
Put $\Delta_{is}=W_{is}-W_{is}^*$. Within this proof, $\langle\cdot\rangle$ denotes an empirical average over the indicated stratum or stratum--arm cell. We first transfer the full-sample stability bound to each cell. On the event $N_{t,j,d}/N_t\ge p_j\delta/2$,
\begin{align*}
\langle\|\Delta\|^2\rangle_{j,d}
=&\frac1{N_{t,j,d}}\sum_{s\le t}\sum_i
\Indicator(Z_{is}=j,D_{is}=d)\|\Delta_{is}\|^2\\*
\le&\frac1{N_{t,j,d}}\sum_{s\le t}\sum_i\|\Delta_{is}\|^2\\*
=&\frac{N_t}{N_{t,j,d}}\frac1{N_t}\sum_{s\le t}\sum_i\|\Delta_{is}\|^2\\*
\le&\frac{2}{p_j\delta}\frac1{N_t}\sum_{s\le t}\sum_i\|\Delta_{is}\|^2.
\end{align*}
The first inequality enlarges the numerator from the cell to the full sample, and the last uses the lower bound on the cell proportion. By Lemma~\ref{lem:adaptive-lln}, this event has probability tending to one. Equation~\eqref{eq:average-l2-bound} and Markov's inequality make the final full-sample average $o_p(1)$. The same argument for stratum averages uses $N_{t,j}/N_t\ge p_j/2$ and the factor $2/p_j$. Together with Lemma~\ref{lem:oracle-moments}, these bounds give, for every stratum or cell average,
\begin{align*}
\langle\|\Delta\|^2\rangle=&o_p(1),
\quad\langle\|W^*\|^2\rangle+\langle Y^2\rangle=O_p(1).
\end{align*}

The regression fit depends on the adjustment means, second moments, and outcome cross moments. Cauchy--Schwarz controls the difference in means,
\begin{equation*}
\|\langle W-W^*\rangle\|
\le\langle\|\Delta\|^2\rangle^{1/2}=o_p(1).
\end{equation*}
For the second moments, expand $W=W^*+\Delta$ before bounding the average,
\begin{align*}
WW^\top-W^*W^{*\top}
=&W^*\Delta^\top+\Delta W^{*\top}+\Delta\Delta^\top,\\
\|\langle WW^\top-W^*W^{*\top}\rangle\|
\le&2\langle\|W^*\|^2\rangle^{1/2}
\langle\|\Delta\|^2\rangle^{1/2}
+\langle\|\Delta\|^2\rangle=o_p(1).
\end{align*}
Since $WY-W^*Y=\Delta Y$, Cauchy--Schwarz also controls the outcome cross moment,
\begin{align*}
\|\langle WY-W^*Y\rangle\|
\le&\langle\|\Delta\|^2\rangle^{1/2}
\langle Y^2\rangle^{1/2}=o_p(1).
\end{align*}
Thus the regression moments $\langle W\rangle$, $\langle WW^\top\rangle$, and $\langle WY\rangle$ have the same limits as the corresponding moments $\langle W^*\rangle$, $\langle W^*W^{*\top}\rangle$, and $\langle W^*Y\rangle$ computed with $W^*$. In particular,
\begin{equation*}
\bar W_{t,j,d},\ \bar W_{t,j} \to_p\omega_j,\qquad \widehat\Sigma_{t,W,j} \to_p\Sigma_{W,j}.
\end{equation*}

\textit{Slopes and intercepts.}
The moment limits imply slope consistency because the limiting adjustment covariance is positive definite. In the $(j,d)$ cell,
\begin{equation*}
\langle WW^\top\rangle-\langle W\rangle\langle W\rangle^\top \to_p\Sigma_{W,j},\quad \langle WY\rangle-\langle W\rangle\langle Y\rangle \to_p\cov\{W^*,Y(d)\mid Z=j\}.
\end{equation*}
The same moment limits give the normalized Gram matrix for the regression with an intercept,
\begin{align*}
\begin{pmatrix}
1 & (\bar W_{t,j,d}-\bar W_{t,j})^\top\\
\bar W_{t,j,d}-\bar W_{t,j}
&\langle(W-\bar W_{t,j})(W-\bar W_{t,j})^\top\rangle
\end{pmatrix}
\to_p&\begin{pmatrix}1&0\\0&\Sigma_{W,j}\end{pmatrix}\succ0.
\end{align*}
Its smallest eigenvalue converges to that of the positive definite limit, so the fitted regression is nonsingular with probability tending to one. Since there are finitely many cells, all cell fits are simultaneously well-defined with probability tending to one. Continuity of matrix inversion then gives
\begin{equation*}
\widehat\beta_{t,j,d} = \left[\langle WW^\top\rangle-\langle W\rangle\langle W\rangle^\top\right]^{-1} \left[\langle WY\rangle-\langle W\rangle\langle Y\rangle\right] \to_p \Sigma_{W,j}^{-1} \cov\{W^*,Y(d)\mid Z=j\}=\beta_{j,d}^*.
\end{equation*}
The intercept normal equation of the cell fit, with regressors centered at $\bar W_{t,j}$, gives
\begin{align}
\widehat\alpha_{t,j,d}
=&\bar Y_{t,j,d}
-\widehat\beta_{t,j,d}^\top(\bar W_{t,j,d}-\bar W_{t,j})
\to_p\mu_{j,d}.
\label{eq:sample-intercept}
\end{align}

\textit{Residual variances.}
To establish residual-variance consistency, we compare the fitted residuals with the population residuals. On the observed $(j,d)$ cell, let
$\widehat\varepsilon_{is}=Y_{is}-\widehat\alpha_{t,j,d}
-\widehat\beta_{t,j,d}^\top(W_{is}-\bar W_{t,j})$.
With the population residual $r_{is,d}^*$ of Eq.~\eqref{eq:population-residual}, the residual difference is
\begin{equation*}
\widehat\varepsilon_{is}-r_{is,d}^* = \mu_{j,d}-\widehat\alpha_{t,j,d} +\widehat\beta_{t,j,d}^\top(\bar W_{t,j}-\omega_j) -(\widehat\beta_{t,j,d}-\beta_{j,d}^*)^\top(W_{is}^*-\omega_j) -\widehat\beta_{t,j,d}^\top\Delta_{is}.
\end{equation*}
\Needspace{7\baselineskip}
\begin{samepage}
The preceding moment bounds give \mbox{$\langle\|W^*-\omega_j\|^2\rangle=O_p(1)$} and $\langle\|\Delta\|^2\rangle=o_p(1)$. Combining these bounds with consistency of the intercepts, slopes, and adjustment means, and using $|\sum_{v=1}^4a_v|^2\le4\sum_{v=1}^4|a_v|^2$, yields
\begin{align*}
\langle(\widehat\varepsilon-r_d^*)^2\rangle
\le4\Big[&|\mu_{j,d}-\widehat\alpha_{t,j,d}|^2
+\|\widehat\beta_{t,j,d}\|^2\|\bar W_{t,j}-\omega_j\|^2\\
&+\|\widehat\beta_{t,j,d}-\beta_{j,d}^*\|^2
\langle\|W^*-\omega_j\|^2\rangle
+\|\widehat\beta_{t,j,d}\|^2\langle\|\Delta\|^2\rangle\Big]=o_p(1).
\end{align*}
\end{samepage}

Cauchy--Schwarz then transfers this residual-discrepancy bound to the estimated residual variance,
\begin{align*}
\left|\langle\widehat\varepsilon^2\rangle-\langle(r_d^*)^2\rangle\right|
\le&2\langle(r_d^*)^2\rangle^{1/2}
\langle(\widehat\varepsilon-r_d^*)^2\rangle^{1/2}
+\langle(\widehat\varepsilon-r_d^*)^2\rangle=o_p(1).
\end{align*}
Consequently,
\begin{align*}
\widehat S_{t,j,d}^2=\langle\widehat\varepsilon^2\rangle
=&\langle(r_d^*)^2\rangle+o_p(1)
\to_p S_{j,d}^2,
\end{align*}
where Lemma~\ref{lem:adaptive-lln} gives $\langle(r_d^*)^2\rangle\to_p S_{j,d}^2<\infty$.

For the Objective-II allocation update, $\widehat\mu_{t,j,d}^{\mathsf F}$ averages bounded unfavorable-outcome indicators. Lemma~\ref{lem:adaptive-lln} therefore gives
\begin{align*}
\widehat\mu_{t,j,d}^{\mathsf F}&\to_p\mu_{j,d}^{\mathsf F}.
\end{align*}

For the marginal arm means, combine $\widehat p_{t,j}\to_p p_j$ in Eq.~\eqref{eq:prefix-count-laws} with the intercept limit~\eqref{eq:sample-intercept}. There are finitely many strata, so continuous mapping gives
\begin{align*}
\widehat\mu_{t,d}=\sum_j\widehat p_{t,j}\widehat\alpha_{t,j,d}
&\to_p\sum_jp_j\mu_{j,d}=\mu_d.
\end{align*}
Because $\psi$ is continuously differentiable near $\boldsymbol\mu$, this convergence makes the estimated gradient defined with probability tending to one and gives
\begin{align*}
\nabla \psi(\widehat{\boldsymbol\mu}_t)&\to_p\nabla \psi(\boldsymbol\mu).
\end{align*}

A $\mathtt{REG}$ fit to any procedure's history has the same limits because each history satisfies the fresh-enrollment and predictable-allocation conditions of Lemma~\ref{lem:adaptive-lln}. The preceding moment and regression arguments therefore apply to each such history.
\end{proof}

For the two-arm interacted fit, Section~4 gives the slope reparameterization after relabeling the arms as $0,1$. Evaluating both fitted arm means at $\bar W_{t,j}$ yields
\begin{equation}
\widehat\tau_{t,j}
= \widehat\alpha_{t,j,1}-\widehat\alpha_{t,j,0},\qquad \widehat\gamma_{t,j}
= \widehat\beta_{t,j,1}-\widehat\beta_{t,j,0}.
\label{eq:exact-twoarm-reparameterization}
\end{equation}
This reparameterization preserves fitted values and residual variances. Its population counterpart is $\gamma_j^*=\beta_{j,1}^*-\beta_{j,0}^*$, the interaction coefficient in Eq.~\textup{(7)}.

The allocation and gain proofs also need a comparison between population covariance matrices. The next lemma shows how a larger explained outcome covariance changes the estimator variance. Collect the slopes in $\boldsymbol\beta_j^*=(\beta_{j,1}^*,\ldots,\beta_{j,K}^*)$ and the stratum-specific means in $\boldsymbol\mu_j=(\mu_{j,1},\ldots,\mu_{j,K})^\top$. Let $\boldsymbol V^{\mathsf P}(\bm e)$ denote the covariance functional in Eq.~\textup{(17)} with procedure $\mathsf P$'s population projections, and write its explained outcome covariance as
\begin{align*}
H_j^{\mathsf P}
=&(\boldsymbol\beta_j^{\mathsf P,*})^\top
\Sigma_{W,j}^{\mathsf P}\boldsymbol\beta_j^{\mathsf P,*}.
\end{align*}
In this notation, the covariance formula is
\begin{align*}
\boldsymbol V^{\mathsf P}(\bm e)
=&\sum_jp_j\left[\operatorname{diag}\left\{\frac{S_{j,d}^{2,\mathsf P}}{e_{j,d}}\right\}_{d=1}^K
+H_j^{\mathsf P}
+(\boldsymbol\mu_j-\boldsymbol\mu)(\boldsymbol\mu_j-\boldsymbol\mu)^\top\right].
\end{align*}

\begin{lemma}[Covariance comparison between adjustments]
\label{lem:projection-comparison}
Consider two procedures $\mathsf P,\mathsf Q$ with finite second moments and well-defined population projections. Put $\Gamma_j=H_j^{\mathsf Q}-H_j^{\mathsf P}$. For every $\bm e\in\mathcal E_{\delta,K}$,
\begin{equation}
S_{j,d}^{2,\mathsf P}-S_{j,d}^{2,\mathsf Q}
= (\Gamma_j)_{dd},\qquad \boldsymbol V^{\mathsf P}(\bm e)-\boldsymbol V^{\mathsf Q}(\bm e)
= \sum_jp_j\left[
\operatorname{diag}\left\{\frac{(\Gamma_j)_{dd}}{e_{j,d}}\right\}_{d=1}^K
-\Gamma_j\right].
\label{eq:pairwise-projection-gain}
\end{equation}
If $\Gamma_j\succeq0$ for every stratum, then $\boldsymbol V^{\mathsf Q}(\bm e)\preceq\boldsymbol V^{\mathsf P}(\bm e)$ for every admissible allocation. This condition holds when the adjustment space of $\mathsf P$ is contained in that of $\mathsf Q$. In particular,
\begin{equation}
\boldsymbol V^{\mathtt{ZS}}(\bm e)
 \preceq\boldsymbol V^{\mathtt{REG}}(\bm e)
\preceq\boldsymbol V^{\mathtt{DM}}(\bm e),\qquad \boldsymbol V^{\mathtt{LEAP}}(\bm e)
 \preceq\boldsymbol V^{\mathtt{REG}}(\bm e)
\preceq\boldsymbol V^{\mathtt{DM}}(\bm e).
\label{eq:nested-efficiency-orders}
\end{equation}
\end{lemma}

\begin{proof}[Proof of Lemma~\ref{lem:projection-comparison}]
The comparison follows by tracking how additional explained outcome covariance reduces the residual variances. We first derive the covariance difference, then show that it is positive semidefinite when $\Gamma_j\succeq0$. For each method, the projection residual is orthogonal to the fitted adjustment by Eq.~\eqref{eq:projection-identities}. Taking the conditional variance in
$Y(d)-\mu_{j,d}=r_d^{\mathsf P,*}+(\beta_{j,d}^{\mathsf P,*})^\top(W^{\mathsf P,*}-\omega_j^{\mathsf P})$
therefore gives
\begin{align*}
\var\{Y(d)\mid Z=j\}=&S_{j,d}^{2,\mathsf P}+(H_j^{\mathsf P})_{dd}.
\end{align*}
Subtracting these variance decompositions gives $S_{j,d}^{2,\mathsf P}-S_{j,d}^{2,\mathsf Q}=(\Gamma_j)_{dd}$. In the estimator covariance, the common stratum-composition terms cancel, leaving
\begin{align*}
\boldsymbol V^{\mathsf P}(\bm e)-\boldsymbol V^{\mathsf Q}(\bm e)
=&\sum_jp_j\left[\operatorname{diag}\left\{
\frac{S_{j,d}^{2,\mathsf P}-S_{j,d}^{2,\mathsf Q}}{e_{j,d}}
\right\}_{d=1}^K+H_j^{\mathsf P}-H_j^{\mathsf Q}\right]\\*
=&\sum_jp_j\left[\operatorname{diag}\left\{\frac{(\Gamma_j)_{dd}}{e_{j,d}}\right\}_{d=1}^K-\Gamma_j\right].
\end{align*}
To prove the covariance order when $\Gamma_j\succeq0$, write $\Gamma_j=\sum_\ell\bm r_\ell\bm r_\ell^\top$. For any $\bm v$, weighted Cauchy--Schwarz and $\sum_de_{j,d}=1$ give
\begin{equation*}
\bm v^\top\Gamma_j\bm v
= \sum_\ell\left(\sum_d\sqrt{e_{j,d}}\frac{v_dr_{\ell,d}}{\sqrt{e_{j,d}}}\right)^2 \le \sum_\ell\left(\sum_de_{j,d}\right)
\left(\sum_d\frac{v_d^2r_{\ell,d}^2}{e_{j,d}}\right)
=\sum_d\frac{v_d^2(\Gamma_j)_{dd}}{e_{j,d}}.
\end{equation*}
Thus each bracket in Eq.~\eqref{eq:pairwise-projection-gain} is positive semidefinite. Summing with $p_j>0$ proves the covariance order.

For nested adjustment spaces within stratum $j$, the additional fitted component in arm $d$ is
\begin{align*}
q_d
=&(\beta_{j,d}^{\mathsf Q,*})^\top(W^{\mathsf Q,*}-\omega_j^{\mathsf Q})
-(\beta_{j,d}^{\mathsf P,*})^\top(W^{\mathsf P,*}-\omega_j^{\mathsf P}).
\end{align*}
It is orthogonal to the smaller adjustment space because projecting the larger fit onto that space gives the smaller fit. Thus the cross moments between $q_d$ and every smaller fitted component vanish. Expanding the covariance difference gives, for all arms $d,v$,
\begin{align*}
(\Gamma_j)_{dv}
=&(\beta_{j,d}^{\mathsf P,*})^\top
\Expectation\{(W^{\mathsf P,*}-\omega_j^{\mathsf P})q_v\mid Z=j\}\\
&+(\beta_{j,v}^{\mathsf P,*})^\top
\Expectation\{(W^{\mathsf P,*}-\omega_j^{\mathsf P})q_d\mid Z=j\}
+\Expectation(q_dq_v\mid Z=j)\\
=&\Expectation(q_dq_v\mid Z=j).
\end{align*}
The products are integrable by the assumed second moments. Hence, for every $\bm v$,
\begin{align*}
\bm v^\top\Gamma_j\bm v
=&\Expectation\left\{\left(\sum_dv_dq_d\right)^2\mid Z=j\right\}\ge0,
\end{align*}
which proves $\Gamma_j\succeq0$.

For the procedures in Eq.~\eqref{eq:nested-efficiency-orders}, Lemma~\ref{lem:oracle-moments} supplies finite second moments. The $\mathtt{DM}$ space contains only the stratum intercept, $\mathtt{REG}$ adds $X$, and the augmented spaces of $\mathtt{ZS}$ and $\mathtt{LEAP}$ both include $X$. These inclusions, specified in Remark~1 and Eq.~\textup{(24)}, give the stated covariance orderings.
\end{proof}

\section{Consistency of the allocation rules}
\label{ssec:design-consistency}

To prove Theorem~1, we show that minimizing the estimated criteria approaches the corresponding population optimum. The allocations are selected using the same data as the criteria, so we need estimation error to vanish uniformly over admissible allocations. Under Objective I, uniqueness then gives allocation convergence. Under Objective II, the estimated precision constraint also changes with the data. A strictly feasible allocation lets us approximate population optima by allocations that remain feasible after estimation.

\subsection{Uniform convergence of allocation criteria}
\label{ssec:uniform-criteria}

\begin{proof}[Proof of Theorem~1]
The bound $e_{j,d}\ge\delta$ turns consistency of the regression quantities into uniform convergence of the variance criterion. For $g\in\{\mathtt{REG},\mathtt{ZS},\mathtt{LEAP}_f,\mathtt{LEAP}_r\}$, Eq.~\textup{(17)} gives
\begin{align*}
\mathcal V^{g}(\bm e)
=&\sum_{j,d}\frac{p_j\xi_d^2S_{j,d}^{2,g}}{e_{j,d}}
+\sum_jp_j\left[\bm\xi^\top H_j^g\bm\xi
+\{\bm\xi^\top(\boldsymbol\mu_j-\boldsymbol\mu)\}^2\right].
\end{align*}
Only the first sum depends on the allocation. The second sum contains the adjustment and stratum-composition contributions. Suppressing the method superscript on estimates from procedure $g$'s history, the full plug-in criterion is
\begin{equation}
\widehat{\mathcal V}^{g}_{t}(\bm e) = \sum_{j,d}\frac{\widehat p_{t,j}\widehat\xi_{t,d}^{\,2}\widehat S_{t,j,d}^{2}}{e_{j,d}} +\sum_j\widehat p_{t,j}\left[ \widehat{\bm\xi}_t^\top\widehat{\boldsymbol\beta}_{t,j}^{\top} \widehat\Sigma_{t,W,j}\widehat{\boldsymbol\beta}_{t,j}\widehat{\bm\xi}_t +\{\widehat{\bm\xi}_t^\top(\widehat{\boldsymbol\alpha}_{t,j} -\widehat{\boldsymbol\mu}_t)\}^2\right],
\label{eq:supp-plugin-variance}
\end{equation}
where $\widehat{\bm\xi}_t=\nabla \psi(\widehat{\boldsymbol\mu}_t)$,
$\widehat{\boldsymbol\beta}_{t,j}=(\widehat\beta_{t,j,1},\ldots,\widehat\beta_{t,j,K})$, and
$\widehat{\boldsymbol\alpha}_{t,j}=(\widehat\alpha_{t,j,1},\ldots,\widehat\alpha_{t,j,K})^\top$.
Both criteria use the variance scale of $\sqrt{N_t}\{\psi(\widehat{\boldsymbol\mu}_t)-\psi(\boldsymbol\mu)\}$.

Lemma~\ref{lem:coefficient-consistency} gives joint consistency of the quantities in these sums without requiring an allocation limit. Continuous mapping therefore makes the absolute difference between the allocation-independent sums $o_p(1)$. For the remaining terms, $1/e_{j,d}\le1/\delta$ uniformly, so
\begin{align}
\sup_{\bm e\in\mathcal E_{\delta,K}}
|\widehat{\mathcal V}^{g}_{t}(\bm e)-\mathcal V^{g}(\bm e)|
\le&o_p(1)+\frac1\delta\sum_{j,d}
|\widehat p_{t,j}\widehat\xi_{t,d}^{\,2}\widehat S_{t,j,d}^{2}
-p_j\xi_d^2S_{j,d}^{2,g}|
\to_p0.
\label{eq:uniform-objective-one}
\end{align}
The same bound without the allocation-independent contribution gives uniform convergence of the Objective-I criterion. Objective II retains the full criterion because it constrains the variance level.

For Objective II, we also need uniform convergence of the estimated unfavorable-outcome risk,
\begin{align*}
\widehat{\mathcal L}_{t}^{\mathsf F,(g)}(\bm e)
=&\sum_j\widehat p_{t,j}\sum_d e_{j,d}\widehat\mu_{t,j,d}^{\mathsf F},
\end{align*}
where the method superscript is suppressed on the accrued-data estimates. The consistency of the stratum proportions and stratum--arm risks in Lemma~\ref{lem:coefficient-consistency} likewise gives
\begin{align}
\sup_{\bm e\in\mathcal E_{\delta,K}}
|\widehat{\mathcal L}_{t}^{\mathsf F,(g)}(\bm e)-\mathcal L^{\mathsf F}(\bm e)|
\le&\sum_{j,d}\left|\widehat p_{t,j}\widehat\mu_{t,j,d}^{\mathsf F}
-p_j\mu_{j,d}^{\mathsf F}\right|\to_p0.
\label{eq:uniform-objective-two}
\end{align}
Equations~\eqref{eq:uniform-objective-one} and~\eqref{eq:uniform-objective-two} hold when cell counts are positive, sample Gram matrices are invertible, and $\nabla \psi(\widehat{\boldsymbol\mu}_t)$ is defined. This event has probability tending to one by Lemmas~\ref{lem:adaptive-lln} and~\ref{lem:coefficient-consistency}. Section~\ref{ssec:safeguards-stabilization} handles the complementary event.

\subsection{Statistical efficiency under Objective I}
\label{ssec:objective-one-proof}
For the two-arm ATE, consistency of the residual standard deviations and continuity of the truncated Neyman rule in Eq.~\textup{(8)} imply allocation convergence. We establish the result for any fixed number of arms by identifying the unique population minimizer and applying the uniform bound above.

Minimization separates across strata because $p_j>0$. Fix stratum $j$ and suppress $j$ only in the allocation coordinates $e_d$. The positive-sum condition in Assumption~1 gives $\sum_d\xi_d^2S_{j,d}^2>0$. At an optimum, every arm with $\xi_d^2S_{j,d}^2=0$ receives allocation $\delta$. Indeed, if such an arm had $e_d>\delta$, we could move $0<\epsilon<e_d-\delta$ of its allocation to an arm $v$ with $\xi_v^2S_{j,v}^2>0$. This preserves the simplex and lower-bound constraints but changes the objective by
\begin{align*}
\xi_v^2S_{j,v}^2\left\{\frac1{e_v+\epsilon}-\frac1{e_v}\right\}<0,
\end{align*}
contradicting optimality.

After setting those zero-weight coordinates to $\delta$, the objective is strictly convex in the remaining coordinates, since
\begin{equation*}
\nabla^2\left(\sum_{d:\xi_d^2S_{j,d}^2>0}\frac{\xi_d^2S_{j,d}^2}{e_d}\right)
=\operatorname{diag}\left\{\frac{2\xi_d^2S_{j,d}^2}{e_d^3}\right\}_{d:\xi_d^2S_{j,d}^2>0}\succ0.
\end{equation*}
Continuity on the compact feasible set gives existence, and strict convexity gives uniqueness. Write $\bm e^{\mathrm I}$ for the resulting population allocation over all strata.

The constrained solution also clarifies its relation to the Neyman rule. Let $\nu_j$ be the multiplier for $\sum_de_d=1$. Differentiating $\xi_d^2S_{j,d}^2/e_d$ gives the KKT conditions
\begin{equation*}
\frac{\xi_d^2S_{j,d}^2}{e_d^2}=\nu_j\quad\text{if }e_d>\delta,
\qquad
\frac{\xi_d^2S_{j,d}^2}{\delta^2}\le\nu_j\quad\text{if }e_d=\delta.
\end{equation*}
Thus
\begin{align*}
e_d=&\max\left\{\delta,\frac{|\xi_d|S_{j,d}}{\sqrt{\nu_j}}\right\},
\qquad
\sum_d\max\left\{\delta,\frac{|\xi_d|S_{j,d}}{\sqrt{\nu_j}}\right\}=1.
\end{align*}
The normalization determines $\nu_j>0$. When all coordinates exceed $\delta$, this is the population analogue of Eq.~\textup{(19)}. For the two-arm ATE, it reduces to the population counterpart of Eq.~\textup{(8)}.

To connect criterion convergence to allocation convergence, fix $\epsilon>0$. Continuity, compactness, and uniqueness imply a strictly positive loss from staying at least $\epsilon$ away from $\bm e^{\mathrm I}$,
\begin{align*}
\min_{\substack{\bm e\in\mathcal E_{\delta,K}\\
\|\bm e-\bm e^{\mathrm I}\|\ge\epsilon}}
\{\mathcal V^{\mathtt{LEAP}}(\bm e)-\mathcal V^{\mathtt{LEAP}}(\bm e^{\mathrm I})\}>0,
\end{align*}
whenever the restricted set is nonempty. On the event where the required estimates exist, adding and subtracting the estimated criteria gives
\begin{align*}
&\mathcal V^{\mathtt{LEAP}}(\widehat{\bm e}_{t+1}^{\mathrm I})
-\mathcal V^{\mathtt{LEAP}}(\bm e^{\mathrm I})\\
=&\left\{\mathcal V^{\mathtt{LEAP}}(\widehat{\bm e}_{t+1}^{\mathrm I})
-\widehat{\mathcal V}_{t}^{\mathtt{LEAP}}(\widehat{\bm e}_{t+1}^{\mathrm I})\right\}+\left\{\widehat{\mathcal V}_{t}^{\mathtt{LEAP}}(\widehat{\bm e}_{t+1}^{\mathrm I})
-\widehat{\mathcal V}_{t}^{\mathtt{LEAP}}(\bm e^{\mathrm I})\right\}\\
&+\left\{\widehat{\mathcal V}_{t}^{\mathtt{LEAP}}(\bm e^{\mathrm I})
-\mathcal V^{\mathtt{LEAP}}(\bm e^{\mathrm I})\right\}\\
\le&2\sup_{\bm e\in\mathcal E_{\delta,K}}
|\widehat{\mathcal V}_{t}^{\mathtt{LEAP}}(\bm e)-\mathcal V^{\mathtt{LEAP}}(\bm e)|
=o_p(1).
\end{align*}
The middle difference is nonpositive by sample optimality, and each remaining difference is bounded by the uniform estimation error. An allocation outside the $\epsilon$-neighborhood would incur the fixed positive gap above, whereas the displayed upper bound tends to zero. The probability of unavailable estimates also tends to zero. Hence
\begin{align}
\widehat{\bm e}_{t+1}^{\mathrm I}
&\to_p\bm e^{\mathrm I}.
\label{eq:objective-one-consistency}
\end{align}
If the restricted set is empty, the allocation is already within $\epsilon$ of $\bm e^{\mathrm I}$. Replacing $\mathtt{LEAP}$ by procedure $g$ gives its point convergence whenever $\sum_d\xi_d^2S_{j,d}^{2,g}>0$ for every $j$.

\subsection{Participant welfare under Objective II}
\label{ssec:objective-two-proof}

For Objective II, both the variance criterion and its budget must converge before we can compare estimated and population feasible sets. The $\mathtt{REG}$-relative budget specified after Eq.~\textup{(21)}, computed on procedure $g$'s history through stage $t$, is
\begin{align*}
C_{t,g}=&(1+\kappa)\min_{\bm e\in\mathcal E_{\delta,K}}
\widehat{\mathcal V}_{t}^{\mathtt{REG},(g)}(\bm e),\qquad\kappa>0.
\end{align*}
By Lemma~\ref{lem:coefficient-consistency}, the $\mathtt{REG}$ fit to procedure $g$'s history has the same population limits as a fit to $\mathtt{REG}$'s own history. For nonlinear $\psi$, this fit also supplies its own marginal mean and gradient estimates. Lemma~\ref{lem:coefficient-consistency} and Eq.~\eqref{eq:uniform-objective-one} imply
\begin{align}
\left|\min_{\bm e}\widehat{\mathcal V}_{t}^{\mathtt{REG},(g)}(\bm e)
-\min_{\bm e}\mathcal V^{\mathtt{REG}}(\bm e)\right|
\le&\sup_{\bm e}
|\widehat{\mathcal V}_{t}^{\mathtt{REG},(g)}(\bm e)
-\mathcal V^{\mathtt{REG}}(\bm e)|\to_p0.
\label{eq:uniform-reg-benchmark}
\end{align}
Consequently $C_{t,g}\to_p C=(1+\kappa)\min_{\bm e}\mathcal V^{\mathtt{REG}}(\bm e)$, without requiring a unique $\mathtt{REG}$ minimizer.

\Needspace{7\baselineskip}
\begin{samepage}
\begingroup\interlinepenalty=10000
\textit{Strict feasibility.}
An allocation with variance strictly below $C$ remains feasible when estimation errors are sufficiently small. The $\mathtt{REG}$ variance minimizer provides such an allocation because the budget includes a positive margin $\kappa$. Choose any $\bm e^{\mathtt{REG},\mathrm I}\in\operatorname*{arg\,min}_{\bm e\in\mathcal E_{\delta,K}}\mathcal V^{\mathtt{REG}}(\bm e)$. Taking quadratic forms with $\bm\xi$ in the covariance orderings~\eqref{eq:nested-efficiency-orders}, and using $\min_{\bm e}\mathcal V^{\mathtt{REG}}(\bm e)>0$ from Assumption~1, gives
\par\endgroup
\begin{align}
\mathcal V^{g}(\bm e^{\mathtt{REG},\mathrm I})
\le&\min_{\bm e}\mathcal V^{\mathtt{REG}}(\bm e)
<C,
\quad g\in\{\mathtt{REG},\mathtt{ZS},\mathtt{LEAP}\}.
\label{eq:supp-derived-strict-feasibility}
\end{align}
\end{samepage}

The strict margin at the benchmark allocation also makes the estimated feasible set nonempty with probability tending to one. On the event
\begin{equation*}
\sup_{\bm e\in\mathcal E_{\delta,K}}
|\widehat{\mathcal V}_t^g(\bm e)-\mathcal V^g(\bm e)|+|C_{t,g}-C| < C-\mathcal V^g(\bm e^{\mathtt{REG},\mathrm I}),
\end{equation*}
we have $\widehat{\mathcal V}_t^g(\bm e^{\mathtt{REG},\mathrm I})<C_{t,g}$. Equations~\eqref{eq:uniform-objective-one} and~\eqref{eq:uniform-reg-benchmark} make this event's probability tend to one. Thus the benchmark allocation satisfies the estimated constraint for each procedure $g$ with probability tending to one.

\textit{Limits of empirical optimizers.}
We now use strict feasibility to prove convergence to the population optimizer set. Fix $g=\mathtt{LEAP}$ through Eq.~\eqref{eq:objective-two-consistency}, so both $C_{t,g}$ and $\widehat{\mathcal L}_t^{\mathsf F,(g)}$ are computed on the LEAP history. Define
\begin{equation*}
\mathcal E^{\mathtt{LEAP},\mathrm{II}}(C)
= \{\bm e\in\mathcal E_{\delta,K}:\mathcal V^{\mathtt{LEAP}}(\bm e)\le C\},\qquad \mathcal M_C
= \operatorname*{arg\,min}_{\bm e\in\mathcal E^{\mathtt{LEAP},\mathrm{II}}(C)}
\mathcal L^{\mathsf F}(\bm e).
\end{equation*}
The variance criterion $\mathcal V^{\mathtt{LEAP}}$ is continuous and convex. Its feasible set $\mathcal E^{\mathtt{LEAP},\mathrm{II}}(C)$ is therefore closed in the compact allocation set $\mathcal E_{\delta,K}$, and Eq.~\eqref{eq:supp-derived-strict-feasibility} makes it nonempty. The welfare loss $\mathcal L^{\mathsf F}$ is linear and hence continuous, so $\mathcal M_C$ is nonempty and compact.

A population optimizer on the constraint boundary need not satisfy the estimated constraint. We therefore compare sample optimizers with nearby strictly feasible points. To approximate any $\bm e^0\in\mathcal M_C$ by such points, set $\bm e_\eta=(1-\eta)\bm e^0+\eta\bm e^{\mathtt{REG},\mathrm I}$ for $0<\eta<1$. Convexity gives
\begin{align}
\mathcal V^{\mathtt{LEAP}}(\bm e_\eta)
\le& C-\eta\{C-\mathcal V^{\mathtt{LEAP}}(\bm e^{\mathtt{REG},\mathrm I})\}<C.
\label{eq:c3-convex-mixture-bound}
\end{align}
For each fixed $\eta$, Eqs.~\eqref{eq:uniform-objective-one} and~\eqref{eq:uniform-reg-benchmark} imply $\widehat{\mathcal V}_t^{\mathtt{LEAP}}(\bm e_\eta)\le C_{t,g}$ with probability tending to one. Thus $\bm e_\eta$ also satisfies the estimated precision constraint.

We next show that every limit of sample optimizers is feasible and has loss no larger than that of $\bm e_\eta$. This requires the uniform bounds, since the optimizing allocation is itself random. Extend undefined criteria and budgets by fixed finite values only for this argument. Their probability of being undefined tends to zero, so these extensions preserve the limits above and do not change the actual safeguards.

From any subsequence of growing prefixes, choose a further subsequence $t_k$ on which both uniform errors in Eqs.~\eqref{eq:uniform-objective-one}--\eqref{eq:uniform-objective-two} and $|C_{t_k,g}-C|$ converge to zero almost surely, and all required estimates eventually exist. To justify this choice, select the $k$th index so that the probability of any error exceeding $2^{-k}$, or of an unavailable estimate, is at most $2^{-k}$. These probabilities are summable, so Borel--Cantelli gives the asserted pathwise properties on the product probability space of the trials. Fix a path with these properties and a deterministic $\bm e^0\in\mathcal M_C$.

Compactness gives a convergent subsubsequence of any sequence of sample optimizers $\widehat{\bm e}_{t_k+1}^{\mathrm{II}}$. Denote its limit by $\bar{\bm e}$ and retain the index $t_k$. Strict feasibility makes the estimated feasible set nonempty for all sufficiently large $k$. The sample precision constraint then gives
\begin{align*}
\mathcal V^{\mathtt{LEAP}}(\widehat{\bm e}_{t_k+1}^{\mathrm{II}})
\le&C_{t_k,g}
+\sup_{\bm e\in\mathcal E_{\delta,K}}
|\widehat{\mathcal V}_{t_k}^{\mathtt{LEAP}}(\bm e)-\mathcal V^{\mathtt{LEAP}}(\bm e)|
\longrightarrow C.
\end{align*}
By continuity, $\mathcal V^{\mathtt{LEAP}}(\bar{\bm e})\le C$, so the limiting allocation is population-feasible.

To establish its optimality, fix a rational $\eta\in(0,1)$. The strict margin in Eq.~\eqref{eq:c3-convex-mixture-bound} makes $\bm e_\eta$ estimated-feasible for all sufficiently large $k$. Sample optimality therefore gives
\begin{align*}
\widehat{\mathcal L}_{t_k}^{\mathsf F,(g)}
(\widehat{\bm e}_{t_k+1}^{\mathrm{II}})
\le&\widehat{\mathcal L}_{t_k}^{\mathsf F,(g)}(\bm e_\eta).
\end{align*}
Adding the estimation error at the two allocations yields
\begin{align*}
\mathcal L^{\mathsf F}(\widehat{\bm e}_{t_k+1}^{\mathrm{II}})
\le&\mathcal L^{\mathsf F}(\bm e_\eta)
+2\sup_{\bm e\in\mathcal E_{\delta,K}}
|\widehat{\mathcal L}_{t_k}^{\mathsf F,(g)}(\bm e)-\mathcal L^{\mathsf F}(\bm e)|.
\end{align*}
Taking the limit gives $\mathcal L^{\mathsf F}(\bar{\bm e})\le\mathcal L^{\mathsf F}(\bm e_\eta)$. Let rational $\eta\downarrow0$. Since $\bm e_\eta\to\bm e^0$, continuity implies $\mathcal L^{\mathsf F}(\bar{\bm e})\le\mathcal L^{\mathsf F}(\bm e^0)$. The reverse inequality follows from feasibility of $\bar{\bm e}$ and optimality of $\bm e^0$. Thus every cluster point belongs to $\mathcal M_C$.

Suppose $\operatorname{dist}\{\widehat{\bm e}_{t_k+1}^{\mathrm{II}},\mathcal M_C\}$ did not tend to zero on this path. Then compactness would give a cluster point at a fixed positive distance from the closed set $\mathcal M_C$. This contradicts the membership of every cluster point in $\mathcal M_C$. Thus $\operatorname{dist}\{\widehat{\bm e}_{t_k+1}^{\mathrm{II}},\mathcal M_C\}\to0$ almost surely on the further subsequence. The characterization of convergence in probability by almost-sure further subsequences yields
\begin{align}
\operatorname{dist}\{\widehat{\bm e}_{t+1}^{\mathrm{II}},\mathcal M_C\}
&\to_p0.
\label{eq:objective-two-consistency}
\end{align}
The welfare loss $\mathcal L^{\mathsf F}$ is linear, and its nonnegative coefficients sum to at most $K$ because $0\le\mu_{j,d}^{\mathsf F}\le1$ and $\sum_jp_j=1$. Comparing the selected allocation with a nearest point in the compact set $\mathcal M_C$, where the welfare loss equals $\mathcal L^{\mathsf F}(\bm e^0)$, gives
\begin{align*}
|\mathcal L^{\mathsf F}(\widehat{\bm e}_{t+1}^{\mathrm{II}})-\mathcal L^{\mathsf F}(\bm e^0)|
\le&K\operatorname{dist}(\widehat{\bm e}_{t+1}^{\mathrm{II}},\mathcal M_C)
\to_p0.
\end{align*}
A singleton $\mathcal M_C$ gives point convergence.

\begingroup\emergencystretch=2em
For every $g\in\{\mathtt{REG},\mathtt{ZS},\mathtt{LEAP}_f,\mathtt{LEAP}_r\}$, the uniform limits~\eqref{eq:uniform-objective-one} and~\eqref{eq:uniform-objective-two}, the budget limit~\eqref{eq:uniform-reg-benchmark}, and the strict margin~\eqref{eq:supp-derived-strict-feasibility} hold with that procedure's adjustment vectors. Replacing the LEAP criterion and optimizer set by those for $g$ therefore gives its distance-to-set limit~\eqref{eq:objective-two-consistency}.
\par\endgroup

The tie rule selects the welfare minimizer with the smallest estimated variance and resolves remaining ties deterministically. This gives an empirical optimizer in Eq.~\textup{(21)}. The proved limit remains convergence to $\mathcal M_C$, without identifying a particular point when that set is not a singleton.

For a prespecified budget $C$, the proof requires an admissible point with $\mathcal V^{\mathtt{LEAP}}(\bm e)<C$ to form the strictly feasible mixtures. Eq.~\eqref{eq:supp-derived-strict-feasibility} gives that condition for the $\mathtt{REG}$-relative budget. The condition need not hold for an arbitrary prespecified budget.

\subsection{Allocation safeguards and stabilization}
\label{ssec:safeguards-stabilization}
We now show that the finite-sample safeguards do not affect the allocation limits. Unavailable denominators, singular regression matrices, and undefined gradients trigger the exploration allocation $1/K$ for each arm. Lemmas~\ref{lem:adaptive-lln} and~\ref{lem:coefficient-consistency}, together with $\Sigma_{W,j}\succ0$, make this event's probability tend to zero.

For the two-arm Neyman rule~\textup{(8)}, a zero denominator $\widehat S_{t,j,1}+\widehat S_{t,j,0}=0$ also triggers exploration. The positive-sum condition gives $S_{j,1}+S_{j,0}>0$, and consistency implies
\begin{align*}
\Prob\{\widehat S_{t,j,1}+\widehat S_{t,j,0}=0\}
\le&\Prob\left\{\left|\widehat S_{t,j,1}+\widehat S_{t,j,0}-(S_{j,1}+S_{j,0})\right|
\ge S_{j,1}+S_{j,0}\right\}\longrightarrow0.
\end{align*}

The multi-arm Objective-I rule minimizes a continuous criterion on the compact allocation set and therefore always has a minimizer when its estimates are defined. This includes the case where all estimated weights $\widehat p_{t,j}\widehat\xi_{t,d}^{\,2}\widehat S_{t,j,d}^{2}$ vanish and the criterion is constant. The proof of Eq.~\eqref{eq:objective-one-consistency} uses only sample optimality, so it covers every measurable selection among these minimizers.

For the $\mathtt{REG}$-relative rule, an empty Objective-II estimated feasible set triggers the $\mathtt{REG}$ variance-minimizing allocation fitted to the same history. At this fallback allocation $\bm e$, the benchmark satisfies $\widehat{\mathcal V}_{t}^{\mathtt{REG},(g)}(\bm e)\le C_{t,g}$ because its nonnegative minimum is multiplied by $1+\kappa$ to form the budget. This does not require the failed procedure's estimated constraint to hold. Equation~\eqref{eq:supp-derived-strict-feasibility} and the argument after it make the probability of this fallback tend to zero.

Outside these events, the actual rules select the sample optimizers analyzed above. Since the safeguard events have vanishing probability, Eqs.~\eqref{eq:objective-one-consistency} and~\eqref{eq:objective-two-consistency} hold for the actual allocations, proving Theorem~1.
\end{proof}

The following lemma connects the allocation limits just proved to the average stabilization used for asymptotic normality.

\begin{lemma}[Average allocation stabilization]
\label{lem:allocation-stabilization}
Under Assumptions~1 and~2, suppose $\widehat{\bm e}_t\to_p\bm e^*\in\mathcal E_{\delta,K}$ along every growing prefix, with deterministic $\bm e^*$. Then, along every growing prefix,
\begin{equation*}
\frac1{N_t}\sum_{s\le t}n_s\|\widehat{\bm e}_s-\bm e^*\|\to_p0,
\qquad \widehat\pi_{t,j,d}\to_p e_{j,d}^*.
\end{equation*}
In particular, terminal average stabilization~\textup{(27)} holds.
\end{lemma}

\begin{proof}[Proof of Lemma~\ref{lem:allocation-stabilization}]
We first convert stagewise convergence into convergence of the enrollment-weighted average. Each coordinate of the allocation error is bounded by one. For any $\epsilon>0$,
\begin{align*}
\Expectation|\widehat e_{s,j,d}-e_{j,d}^*|
\le&\epsilon+\Prob\{|\widehat e_{s,j,d}-e_{j,d}^*|>\epsilon\}.
\end{align*}
The assumed convergence in probability, followed by $\epsilon\downarrow0$, gives $\Expectation|\widehat e_{s,j,d}-e_{j,d}^*|\to0$ along every growing prefix $s=s_N$. Consequently,
\begin{align*}
\lim_{r\to\infty}\limsup_{N\to\infty}
\sup_{r\le s\le T_N}\Expectation|\widehat e_{s,j,d}-e_{j,d}^*|=&0.
\end{align*}
Indeed, if this uniform tail limit failed, there would be increasing trial sizes $N_k$ and stages $k\le s_k\le T_{N_k}$ with
\begin{equation*}
\liminf_{k\to\infty}\Expectation|\widehat e_{s_k,j,d}-e_{j,d}^*|>0.
\end{equation*}
Choose prefix $s_N=s_k$ when $N=N_k$ and $s_N=T_N$ otherwise. This is a growing prefix because $N_{s_k}\ge s_k\ge k$ and $N_{T_N}=N$. It contradicts the convergence of expected errors along every growing prefix.

Now split the weighted average into the first $r-1$ stages and the remaining stages. Since $n_s\le\bar n$ and the weights $n_s/N_t$ sum to one,
\begin{align*}
\Expectation\left\{\frac1{N_t}\sum_{s\le t}n_s
|\widehat e_{s,j,d}-e_{j,d}^*|\right\}
\le&\frac{r\bar n}{N_t}
+\sup_{r\le s\le T_N}\Expectation|\widehat e_{s,j,d}-e_{j,d}^*|.
\end{align*}
For fixed $r$, the first term vanishes along a growing prefix. Taking $r\to\infty$ then makes the second term vanish by the uniform tail limit. Markov's inequality yields
\begin{align}
\frac1{N_t}\sum_{s\le t}n_s|\widehat e_{s,j,d}-e_{j,d}^*|
&\to_p0.
\label{eq:allocation-stabilization}
\end{align}

The count laws~\eqref{eq:prefix-count-laws} and Eq.~\eqref{eq:allocation-stabilization} now give
\begin{align}
\widehat\pi_{t,j,d}
=&\frac{p_jN_t^{-1}\sum_{s\le t}n_s\widehat e_{s,j,d}+O_p(N_t^{-1/2})}
{N_{t,j}/N_t}
\to_p e_{j,d}^*.
\label{eq:realized-design-proportions}
\end{align}
Since $J$ and $K$ are fixed, summing the coordinatewise bounds in Eq.~\eqref{eq:allocation-stabilization} gives the vector assertion. Taking $t=T$ proves terminal average stabilization.
\end{proof}

The lemma applies under Objective I by Eq.~\eqref{eq:objective-one-consistency} and, under Objective II, when $\mathcal M_C$ is a singleton. Convergence in distance to a nonsingleton optimizer set alone does not identify a deterministic allocation limit.

\section{LEAP estimation and inference}
\label{ssec:asymptotic-linearity}

This section proves Theorem~2 in three steps. We first show that replacing stored predictions by population mean predictions has negligible effect at the $N^{-1/2}$ scale. We then replace fitted slopes by their population limits and apply a martingale central limit theorem to the resulting estimator. Finally, we prove consistency of its variance estimator. Throughout, $\bm e^*=(e^*_{j,d})\in\mathcal E_{\delta,K}$ is the deterministic allocation in Eq.~\textup{(27)}. For deterministic $\mathtt{ZS}$ and $\mathtt{REG}$, $W_{it}=W_{it}^*$, so the first replacement is unnecessary.

For the asymptotic statements, terminal estimators and covariance estimates are extended by fixed finite values whenever a required regression fit, denominator, or evaluation of $\psi$ is undefined. The probability of this event tends to zero by Lemmas~\ref{lem:adaptive-lln} and~\ref{lem:coefficient-consistency}. Therefore the choice of extension does not affect any probability or distributional limit.

\subsection{Comparing stored and population adjustment vectors}
\label{ssec:prediction-balance}

To replace stored adjustments by their population counterparts in the final estimator, we need the mean discrepancy $W-W^*$ in each stratum--arm cell to differ from its stratum average by $o_p(N^{-1/2})$. Recall $\Delta_{it}=W_{it}-W_{it}^*$. Its cell and stratum means are denoted by $\bar\Delta_{t,j,d}$ and $\bar\Delta_{t,j}$, respectively. For weights $|w_{it}|\le1$, Cauchy--Schwarz and Eq.~\eqref{eq:average-l2-bound} give only
\begin{align*}
\left\|\frac1{\sqrt N}\sum_{t,i}w_{it}\Delta_{it}\right\|
\le&\sqrt N\left\{\frac1N\sum_{t,i}\|\Delta_{it}\|^2\right\}^{1/2}
=o_p(\sqrt N).
\end{align*}
To establish the required rate, we use the separate properties of the errors in Section~\ref{ssec:integrated-mse}. Replication error is conditionally centered, historical-pool error has second moment of order $(1+N_{t-1})^{-1}$, and exploration and fallback have bounded total contribution. We combine these properties with treatment randomization in the following lemma.

\begin{lemma}[Negligible differences in mean prediction errors]
\label{lem:prediction-error-balance}
Under Assumptions~1--3 and terminal average allocation stabilization~\textup{(27)}, for every $j,d$,
\begin{align}
\frac1{\sqrt N}\sum_{t,i}\Indicator(Z_{it}=j)
\{\Indicator(D_{it}=d)-\widehat\pi_{T,j,d}\}\Delta_{it}
=&o_p(1).
\label{eq:rootn-prediction-treatment-balance}
\end{align}
Consequently,
\begin{align}
\sqrt N(\bar\Delta_{T,j,d}-\bar\Delta_{T,j})=&o_p(1).
\label{eq:delta-balance}
\end{align}
The lemma requires no convergence rate in Eq.~\textup{(27)} and no relative rate between $B$ and $N$.
\end{lemma}

\begin{proof}[Proof of Lemma~\ref{lem:prediction-error-balance}]
We first express the difference between the cell and stratum means as a weighted sum. Using $N_{T,j,d}=N\widehat p_j\widehat\pi_{T,j,d}$ and $N_{T,j}=N\widehat p_j$ gives
\begin{align}
&\sqrt N(\bar\Delta_{T,j,d}-\bar\Delta_{T,j})\nonumber\\
=&\frac{1}{\sqrt N\widehat p_j\widehat\pi_{T,j,d}}
\sum_{t,i}\Indicator(Z_{it}=j,D_{it}=d)\Delta_{it}
-\frac{1}{\sqrt N\widehat p_j}\sum_{t,i}\Indicator(Z_{it}=j)\Delta_{it}
\nonumber\\
=&\frac{1}{\widehat p_j\widehat\pi_{T,j,d}}
\frac1{\sqrt N}\sum_{t,i}\Indicator(Z_{it}=j)
\{\Indicator(D_{it}=d)-\widehat\pi_{T,j,d}\}\Delta_{it}.
\label{eq:prediction-balance-identity}
\end{align}
We will show that $\widehat p_j\widehat\pi_{T,j,d}$ has a positive limit and the weighted sum is $o_p(1)$. For these two steps, we first derive a mean squared allocation-error bound and convergence of the realized treatment proportions from average allocation stabilization. Since $|\widehat e_{t,j,d}-e_{j,d}^*|\le\|\widehat{\bm e}_t-\bm e^*\|$ and $|\widehat e_{t,j,d}-e_{j,d}^*|\le1$, Eq.~\textup{(27)} gives
\begin{equation}
\frac1N\sum_{t=1}^{T}n_t|\widehat e_{t,j,d}-e_{j,d}^*|^2
\le \frac1N\sum_{t=1}^{T}n_t|\widehat e_{t,j,d}-e_{j,d}^*|
\to_p0,\qquad \frac1N\sum_{t=1}^{T}n_t\Expectation|\widehat e_{t,j,d}-e_{j,d}^*|^2
 \longrightarrow0.
\label{eq:average-squared-allocation-error}
\end{equation}
The average squared error is bounded by one, so convergence in probability implies convergence of its expectation. Linearity of expectation gives the second limit. The count law~\eqref{eq:prefix-count-laws} and average stabilization~\textup{(27)} then give
\begin{align}
\widehat\pi_{T,j,d}
=&\frac{p_jN^{-1}\sum_{t=1}^{T}n_t\widehat e_{t,j,d}+O_p(N^{-1/2})}
{N_{T,j}/N}
\to_p e_{j,d}^*.
\label{eq:terminal-realized-proportions}
\end{align}
Thus $\widehat\pi_{T,j,d}\to_p e_{j,d}^*\ge\delta>0$ follows from terminal average stabilization alone, without Eq.~\eqref{eq:allocation-stabilization} along every growing prefix.

The denominator satisfies $\widehat p_j\widehat\pi_{T,j,d}\to_p p_je_{j,d}^*>0$ by Eqs.~\eqref{eq:prefix-count-laws} and~\eqref{eq:terminal-realized-proportions}. It therefore remains to prove that the numerator is $o_p(1)$, as asserted in Eq.~\eqref{eq:rootn-prediction-treatment-balance}.

Using the errors $\varepsilon_{it,d}$ and $h_{it,d}$ in Eq.~\eqref{eq:prediction-two-errors} and the exceptional indicator $E_{it}$ from Section~\ref{ssec:integrated-mse}, write
\begin{align*}
\varepsilon_{it}=&(1-E_{it})(0_p^\top,\varepsilon_{it,1},\ldots,\varepsilon_{it,K})^\top,
\quad h_{it}=(1-E_{it})(0_p^\top,h_{it,1},\ldots,h_{it,K})^\top,\\
\Delta_{it}=&\varepsilon_{it}+h_{it}+E_{it}\Delta_{it}.
\end{align*}
The shared coordinates $X_{it}$ of $W_{it}$ and $W_{it}^*$ cancel, so this decomposition contains only prediction errors. Equations~\eqref{eq:aggregation-bound} and~\eqref{eq:historical-mse} give the integrated bounds
\begin{align}
\Expectation(\varepsilon_{it}\mid\mathcal H_{t-1},V_{it})=&0,
\quad\Expectation\|\varepsilon_{it}\|^2\le C_0/B,
\quad\Expectation\|h_{it}\|^2\le\frac{C_0}{1+N_{t-1}}.
\label{eq:local-error-bounds}
\end{align}
The mask $1-E_{it}$ and retrieved contexts are determined by $\mathcal H_{t-1},V_{it}$. Multiplication by the mask therefore preserves the conditional centering in Eq.~\eqref{eq:aggregation-bound}.

Lemma~\ref{lem:exceptional-contributions} controls every weighting $|w_{it}|\le1$ of the exploration and fallback errors because
\begin{align*}
\frac1{\sqrt N}\sum_{t,i}E_{it}\|\Delta_{it}\|
\le&\frac1{\sqrt N}
\left(\sum_{t,i}E_{it}\right)^{1/2}
\left(\sum_{t,i}E_{it}\|\Delta_{it}\|^2\right)^{1/2}
=O_p(N^{-1/2}).
\end{align*}

\Needspace{7\baselineskip}
\begin{samepage}
\begingroup\interlinepenalty=10000
\textit{1. Treatment-randomization term.}
We first separate treatment-randomization noise from errors in the allocation and observed treatment proportions. Decompose the weight in Eq.~\eqref{eq:prediction-balance-identity} as
\par\endgroup
\begin{align}
\Indicator(D_{it}=d)-\widehat\pi_{T,j,d}
=&\{\Indicator(D_{it}=d)-\widehat e_{t,j,d}\}
+(\widehat e_{t,j,d}-e_{j,d}^*)
-(\widehat\pi_{T,j,d}-e_{j,d}^*).
\label{eq:three-balance-sources}
\end{align}
\end{samepage}
The first weight is conditionally centered and can be handled for the full error $\Delta_{it}$. The other two weights require the separate bounds for $\varepsilon_{it}$ and $h_{it}$, since only the replication error is conditionally centered.

For the first weight, condition on the history, current profiles, and stored predictions. Every $\Delta_{it}$ is then fixed, while the treatment assignments remain independent with the prescribed probabilities. The stage contribution
\begin{align*}
R_t=&\sum_i\Indicator(Z_{it}=j)
\{\Indicator(D_{it}=d)-\widehat e_{t,j,d}\}\Delta_{it}
\end{align*}
therefore satisfies, by Assumption~2,
\begin{align*}
\Expectation\left(R_t\mid\mathcal H_{t-1},\{V_{it}\}_i,
\{\widetilde Y_{it}(d')\}_{i,d'}\right)=&0,\\
\Expectation\left(\|R_t\|^2\mid\mathcal H_{t-1},\{V_{it}\}_i,
\{\widetilde Y_{it}(d')\}_{i,d'}\right)
=&\sum_i\Indicator(Z_{it}=j)\widehat e_{t,j,d}(1-\widehat e_{t,j,d})\|\Delta_{it}\|^2
\le\sum_i\|\Delta_{it}\|^2.
\end{align*}
Conditional independence removes the cross-participant products. Iterated expectation gives $\Expectation(R_t\mid\mathcal H_{t-1})=0$, and $R_t$ is $\mathcal H_t$-measurable. Thus cross-stage products also vanish, giving
\begin{align*}
\Expectation\left\|\frac1{\sqrt N}\sum_tR_t\right\|^2
=&\frac1N\sum_t\Expectation\|R_t\|^2
\le\frac1N\sum_{t,i}\Expectation\|\Delta_{it}\|^2=o(1),
\end{align*}
where the last step uses Eq.~\eqref{eq:average-l2-bound}.

\textit{2. Replication-error terms.}
For the second and third weights in Eq.~\eqref{eq:three-balance-sources}, we first handle $\varepsilon_{it}$. Conditional centering in Eq.~\eqref{eq:local-error-bounds} gives
\begin{equation*}
\Expectation\left\{\sum_i\Indicator(Z_{it}=j)\varepsilon_{it} \,\middle|\,\mathcal H_{t-1}\right\} = \sum_i\Expectation\left[\Indicator(Z_{it}=j) \Expectation(\varepsilon_{it}\mid\mathcal H_{t-1},V_{it}) \mid\mathcal H_{t-1}\right]=0.
\end{equation*}
Multiplication by the predictable factor $\widehat e_{t,j,d}-e_{j,d}^*$ preserves this zero conditional mean. Both stage sums are $\mathcal H_t$-measurable. Their second moments are bounded by $C_0n_t/B$, since $|\widehat e_{t,j,d}-e_{j,d}^*|\le1$ and
\begin{align*}
\Expectation\left\|\sum_i\Indicator(Z_{it}=j)\varepsilon_{it}\right\|^2
\le&n_t\sum_i\Expectation\|\varepsilon_{it}\|^2
\le C_0n_t/B,
\end{align*}
where $n_t\le\bar n$ is absorbed into $C_0$. Orthogonality across stages now yields
\begin{align*}
\Expectation\left\|\frac1{\sqrt N}\sum_{t,i}\Indicator(Z_{it}=j)
(\widehat e_{t,j,d}-e_{j,d}^*)\varepsilon_{it}\right\|^2
\le&C_0/B=o(1),\\
\Expectation\left\|\frac1{\sqrt N}\sum_{t,i}\Indicator(Z_{it}=j)
\varepsilon_{it}\right\|^2
\le&C_0/B=o(1).
\end{align*}
The first bound handles the second weight. For the third weight, multiply the second sum by the bounded quantity $\widehat\pi_{T,j,d}-e_{j,d}^*$. This argument uses the bounded stage sizes and does not require independent prediction errors within a stage.

\textit{3. Historical-pool terms.}
The historical-pool error $h_{it}$ need not be centered, so we control its magnitude using the size of the accumulated history. Cauchy--Schwarz and Eq.~\eqref{eq:local-error-bounds} yield
\begin{align}
\Expectation\left\|\frac1{\sqrt N}\sum_{t,i}\Indicator(Z_{it}=j)
(\widehat e_{t,j,d}-e_{j,d}^*)h_{it}\right\|
\le&\frac{C_0}{\sqrt N}\sum_t
\frac{n_t\{\Expectation|\widehat e_{t,j,d}-e_{j,d}^*|^2\}^{1/2}}
{\sqrt{1+N_{t-1}}}.
\label{eq:historical-weighted-bound}
\end{align}
Early-stage allocation probabilities need not be close to $\bm e^*$, and their historical pools are small. To control these stages separately from those with larger histories, fix $0<\eta<1$ and split the sum at $N_{t-1}=\eta N$. For $N_{t-1}<\ell\le N_t$, $\ell\le\bar n(1+N_{t-1})$, so a sum through any prefix $u$ obeys
\begin{align*}
\sum_{t\le u}\frac{n_t}{\sqrt{1+N_{t-1}}}
\le&\sqrt{\bar n}\sum_{\ell\le N_u}\ell^{-1/2}
\le2\sqrt{\bar n N_u}.
\end{align*}
For the early stages $\{t:N_{t-1}<\eta N\}$, the last included stage ends by $\eta N+\bar n$. The prefix bound and $|\widehat e_{t,j,d}-e_{j,d}^*|\le1$ therefore give
\begin{align*}
\frac1{\sqrt N}\sum_{t:N_{t-1}<\eta N}
\frac{n_t\{\Expectation|\widehat e_{t,j,d}-e_{j,d}^*|^2\}^{1/2}}
{\sqrt{1+N_{t-1}}}
\le&C_0\sqrt{\eta+\bar n/N}.
\end{align*}
For the late stages $\{t:N_{t-1}\ge\eta N\}$, the larger history makes the denominator at least $\sqrt{\eta N}$. Weighted Cauchy--Schwarz then gives
\begin{align*}
\frac1{\sqrt N}\sum_{t:N_{t-1}\ge\eta N}
\frac{n_t\{\Expectation|\widehat e_{t,j,d}-e_{j,d}^*|^2\}^{1/2}}
{\sqrt{1+N_{t-1}}}
\le&\frac1{N\sqrt\eta}\sum_tn_t
\{\Expectation|\widehat e_{t,j,d}-e_{j,d}^*|^2\}^{1/2}\\
\le&\left\{\frac1{\eta N}\sum_t n_t
\Expectation|\widehat e_{t,j,d}-e_{j,d}^*|^2\right\}^{1/2}=o(1).
\end{align*}
\Needspace{7\baselineskip}
\begin{samepage}
\begingroup\interlinepenalty=10000
For fixed $\eta$, Eq.~\eqref{eq:average-squared-allocation-error} makes the late-stage term vanish. Substituting the two bounds into Eq.~\eqref{eq:historical-weighted-bound} gives
\par\endgroup
\begin{equation*}
\limsup_{N\to\infty}
\Expectation\left\|\frac1{\sqrt N}\sum_{t,i}\Indicator(Z_{it}=j)
(\widehat e_{t,j,d}-e_{j,d}^*)h_{it}\right\|
\le C_0\sqrt\eta.
\end{equation*}
\end{samepage}
Letting $\eta\downarrow0$ makes this expectation tend to zero. Markov's inequality gives $o_p(1)$ without an allocation-convergence rate.

For the third term of Eq.~\eqref{eq:three-balance-sources}, Cauchy--Schwarz, the bound $\Expectation\|h_{it}\|^2\le C_0/(1+N_{t-1})$ in Eq.~\eqref{eq:local-error-bounds}, and the prefix-sum bound $\sum_{t\le u}n_t/\sqrt{1+N_{t-1}}\le2\sqrt{\bar nN_u}$ give
\begin{align*}
\Expectation\left\|\frac1{\sqrt N}\sum_{t,i}\Indicator(Z_{it}=j)h_{it}\right\|
\le&\frac{C_0}{\sqrt N}\sum_t\frac{n_t}{\sqrt{1+N_{t-1}}}\le C_0.
\end{align*}
Markov's inequality makes this sum $O_p(1)$, while Eq.~\eqref{eq:terminal-realized-proportions} gives $\widehat\pi_{T,j,d}-e_{j,d}^*=o_p(1)$. Their product is $o_p(1)$. Combining all three terms of Eq.~\eqref{eq:three-balance-sources} with the exploration and fallback bound proves Eq.~\eqref{eq:rootn-prediction-treatment-balance}. Substituting this result into Eq.~\eqref{eq:prediction-balance-identity} proves Eq.~\eqref{eq:delta-balance}.
\end{proof}

\subsection{Approximation using population regressions}
\label{ssec:oracle-replacement}

\begin{proof}[Proof of Theorem~2]
Lemma~\ref{lem:prediction-error-balance} shows that replacing $W$ by $W^*$ changes each cell's centered adjustment mean by $o_p(N^{-1/2})$. Together with coefficient consistency, this bound reduces the estimator to one using population regressions. Using the same outcomes and assignments, define
\begin{align}
\widehat\alpha_{T,j,d}^*
=&\bar Y_{T,j,d}
-\beta_{j,d}^{*\top}(\bar W_{T,j,d}^*-\bar W_{T,j}^*).
\label{eq:oracle-intercept}
\end{align}
Equation~\eqref{eq:oracle-moment-bounds} gives
$\sqrt N(\bar W_{T,j,d}^*-\bar W_{T,j}^*)=O_p(1)$.
Since $\bar W_{T,j,d}-\bar W_{T,j}=(\bar W_{T,j,d}^*-\bar W_{T,j}^*)+(\bar\Delta_{T,j,d}-\bar\Delta_{T,j})$, Eq.~\eqref{eq:delta-balance} then gives $\sqrt N(\bar W_{T,j,d}-\bar W_{T,j})=O_p(1)$. Subtracting Eq.~\eqref{eq:oracle-intercept} from the exact OLS identity~\eqref{eq:sample-intercept} yields
\begin{align}
\sqrt N(\widehat\alpha_{T,j,d}-\widehat\alpha_{T,j,d}^*)
=&-(\widehat\beta_{T,j,d}-\beta_{j,d}^*)^\top
\sqrt N(\bar W_{T,j,d}-\bar W_{T,j})
-\beta_{j,d}^{*\top}\sqrt N(\bar\Delta_{T,j,d}-\bar\Delta_{T,j})
=o_p(1).
\label{eq:oracle-equivalence}
\end{align}
In the first product, coefficient consistency multiplies an $O_p(1)$ adjustment imbalance by an $o_p(1)$ slope error. The second is $o_p(1)$ by Eq.~\eqref{eq:delta-balance}, so Eq.~\eqref{eq:oracle-equivalence} follows. For $\mathtt{REG}$ and deterministic $\mathtt{ZS}$, $\Delta=0$ and the mean bounds for the population adjustment vectors give the same conclusion.

The marginal arm means average the fitted intercepts across strata. Since $J$ is fixed and $0\le\widehat p_j\le1$, summing Eq.~\eqref{eq:oracle-equivalence} with weights $\widehat p_j$ gives the same approximation for $\widehat\mu_d=\sum_j\widehat p_j\widehat\alpha_{T,j,d}$.

\subsection{Asymptotic normality}
\label{ssec:clt-variance}

To obtain the normal limit, we express the estimator as a sum of conditionally centered stage contributions, then verify their covariance limit and Lindeberg condition. The approximation using population regressions separates each contribution into a residual, an adjustment term, and a stratum-composition term. Substituting the population residual~\eqref{eq:population-residual} into Eq.~\eqref{eq:oracle-intercept} gives
\begin{align*}
\widehat\alpha_{T,j,d}^*-\mu_{j,d}
=&\frac1{N_{T,j,d}}\sum_{t,i}\Indicator(Z_{it}=j,D_{it}=d)r_{it,d}^*
+\beta_{j,d}^{*\top}(\bar W_{T,j}^*-\omega_j).
\end{align*}
The residual sum is centered by Eq.~\eqref{eq:projection-identities} and is $O_p(\sqrt N)$ by Eq.~\eqref{eq:prefix-centered-law}. After weighting by $\widehat p_j$, its coefficient is $\widehat p_j/N_{T,j,d}=1/(N\widehat\pi_{T,j,d})$. To obtain a sum with fixed coefficients, replace $\widehat\pi_{T,j,d}$ by $e_{j,d}^*$. Equation~\eqref{eq:terminal-realized-proportions} makes the replacement error negligible at the $N^{-1/2}$ scale,
\begin{equation*}
\frac1N\left(\frac1{\widehat\pi_{T,j,d}}-\frac1{e_{j,d}^*}\right)
\sum_{t,i}\Indicator(Z_{it}=j,D_{it}=d)r_{it,d}^*
=\frac1N o_p(1)O_p(\sqrt N)=o_p(N^{-1/2}).
\end{equation*}

The adjustment and stratum-composition terms are already exact participant averages. Since $\widehat p_j=N_{T,j}/N$,
\begin{equation*}
\sum_j\widehat p_j\beta_{j,d}^{*\top}(\bar W_{T,j}^*-\omega_j) = \frac1N\sum_{t,i}\beta_{Z_{it},d}^{*\top}(W_{it}^*-\omega_{Z_{it}}),\quad \sum_j\widehat p_j\mu_{j,d}-\mu_d = \frac1N\sum_{t,i}(\mu_{Z_{it},d}-\mu_d).
\end{equation*}
Collect these three contributions into $\boldsymbol\varphi_{it}=(\varphi_{it,1},\ldots,\varphi_{it,K})^\top$, where
\begin{align}
\varphi_{it,d}
=&\sum_j\Indicator(Z_{it}=j)\left[
\frac{\Indicator(D_{it}=d)}{e_{j,d}^*}r_{it,d}^*
+\beta_{j,d}^{*\top}(W_{it}^*-\omega_j)
+\mu_{j,d}-\mu_d\right].
\label{eq:influence-function}
\end{align}
Combining these three contributions with the intercept approximation~\eqref{eq:oracle-equivalence} gives
\begin{align}
\sqrt N(\widehat{\boldsymbol\mu}-\boldsymbol\mu)
=&\frac1{\sqrt N}\sum_{t,i}\boldsymbol\varphi_{it}+o_p(1).
\label{eq:fact-linear-representation}
\end{align}

The summands $\boldsymbol\varphi_{it}$ are measurable with respect to the observed history. Although $r_{it,d}^*$ uses potential-outcome notation, multiplication by the assignment indicator gives
\begin{align*}
\Indicator(D_{it}=d)r_{it,d}^*
=&\Indicator(D_{it}=d)\{Y_{it}-\mu_{Z_{it},d}
-\beta_{Z_{it},d}^{*\top}(W_{it}^*-\omega_{Z_{it}})\}.
\end{align*}
The map $W^*$ is a deterministic function of the observed profile $V_{it}$, so $W_{it}^*$ is $\mathcal H_t$-measurable even though unknown population constants enter its definition. Thus $M_{N,t}=\sum_i\boldsymbol\varphi_{it}$ is $\mathcal H_t$-measurable.

To show that these stage sums are martingale differences, we next verify conditional centering. Lemma~\ref{lem:oracle-moments} supplies the required finite second moments. Stagewise randomization and Eq.~\eqref{eq:projection-identities} give
\begin{align*}
\Expectation(\varphi_{it,d}\mid\mathcal H_{t-1})
=&\sum_jp_j\left[\frac{\widehat e_{t,j,d}}{e_{j,d}^*}\Expectation(r_d^*\mid Z=j)
+\beta_{j,d}^{*\top}\Expectation(W^*-\omega_j\mid Z=j)+\mu_{j,d}-\mu_d\right]=0.
\end{align*}
The residual and adjustment means vanish within each stratum, and $\sum_jp_j\mu_{j,d}=\mu_d$ cancels the composition term. Summing over participants gives $\Expectation(M_{N,t}\mid\mathcal H_{t-1})=0$.

The stage product law~\eqref{eq:c1-stage-law} also makes the current tuples and assignments independent across participants conditional on $\mathcal H_{t-1}$. Each $\boldsymbol\varphi_{it}$ depends only on its own tuple and assignment and has conditional mean zero. Hence
\begin{align*}
\Expectation(\boldsymbol\varphi_{it}\boldsymbol\varphi_{kt}^\top\mid\mathcal H_{t-1})=&0,
\qquad i\ne k.
\end{align*}
The conditional covariance of $M_{N,t}$ is therefore the sum of the participant covariances.

The participant covariance separates into the same three components as the estimator because their cross products vanish. For the residual terms, a participant can receive only one arm, so cross-arm products are zero. Within an arm, averaging the assignment indicator and squared residual gives
\begin{align*}
\Expectation\left\{
\frac{\Indicator(D_{it}=d)r_{it,d}^*}{e_{j,d}^*}
\frac{\Indicator(D_{it}=v)r_{it,v}^*}{e_{j,v}^*}
\,\middle|\,\mathcal H_{t-1},Z_{it}=j\right\}
=&\Indicator(d=v)\frac{\widehat e_{t,j,d}S_{j,d}^2}{(e_{j,d}^*)^2}.
\end{align*}
The residual is orthogonal to every linear combination of $W^*-\omega_j$ by Eq.~\eqref{eq:projection-identities}. Thus its cross products with the adjustment terms vanish,
\begin{equation*}
\Expectation\left\{ \frac{\Indicator(D_{it}=d)r_{it,d}^*}{e_{j,d}^*} \beta_{j,v}^{*\top}(W_{it}^*-\omega_j) \,\middle|\,\mathcal H_{t-1},Z_{it}=j\right\} = \frac{\widehat e_{t,j,d}}{e_{j,d}^*} \beta_{j,v}^{*\top}\Expectation\{(W^*-\omega_j)r_d^*\mid Z=j\}=0.
\end{equation*}
Both the residual and adjustment terms also have conditional mean zero given $\mathcal H_{t-1},Z_{it}=j$, removing their cross products with $\mu_{j,d}-\mu_d$. The adjustment covariance is $(\boldsymbol\beta_j^*)^\top\Sigma_{W,j}\boldsymbol\beta_j^*$, and the composition contribution is $(\boldsymbol\mu_j-\boldsymbol\mu)(\boldsymbol\mu_j-\boldsymbol\mu)^\top$.

Averaging over strata and adding the $n_t$ participant covariances therefore recovers $\boldsymbol V(\bm e^*)$, except that the residual term uses $\widehat e_{t,j,d}/(e_{j,d}^*)^2$ in place of $1/e_{j,d}^*$. Subtracting these two coefficients gives
\begin{align}
\Expectation(M_{N,t}M_{N,t}^\top\mid\mathcal H_{t-1})
=&n_t\left[\boldsymbol V(\bm e^*)
+\sum_jp_j\operatorname{diag}\left\{
\frac{(\widehat e_{t,j,d}-e_{j,d}^*)S_{j,d}^2}{(e_{j,d}^*)^2}
\right\}_{d=1}^K\right].
\label{eq:stage-conditional-covariance}
\end{align}
The correction in Eq.~\eqref{eq:stage-conditional-covariance} is linear in the allocation error. Since $e_{j,d}^*\ge\delta$, summing over stages gives
\begin{align*}
\left\|\frac1N\sum_t\Expectation(M_{N,t}M_{N,t}^\top\mid\mathcal H_{t-1})
-\boldsymbol V(\bm e^*)\right\|
\le&\frac{C_0}{N}\sum_t n_t\|\widehat{\bm e}_t-\bm e^*\|\to_p0.
\end{align*}
The last limit is precisely the average stabilization condition~\textup{(27)}, so the predictable covariance sum has the required limit.

It remains to verify conditional Lindeberg. For every $\epsilon>0$, we need
\begin{align*}
\frac1N\sum_t\Expectation\left\{
\|M_{N,t}\|^2\Indicator(\|M_{N,t}\|>\epsilon\sqrt N)
\mid\mathcal H_{t-1}\right\}\to_p0.
\end{align*}
We bound this sum by the tail expectation of a fixed integrable envelope. Because $J,K$ and all population slopes $\beta_{j,d}^*$ are fixed and $e_{j,d}^*\ge\delta$, choose a deterministic $C_0$ such that
\begin{align*}
\|\boldsymbol\varphi_{it}\|^2
\le&\mathcal R_{it}:=C_0\left(1+\|W_{it}^*\|^2+\sum_{d=1}^K|Y_{it}(d)|^2\right),
\qquad\Expectation\mathcal R_{it}=\Expectation\mathcal R<\infty.
\end{align*}
The envelope $\mathcal R$ has a fixed population law at every stage and for every trial size $N$, including for deterministic $\mathtt{ZS}$. To control a large stage sum, use
\begin{equation*}
\|M_{N,t}\|^2\le\bar n^2\max_i\mathcal R_{it},\qquad
\{\|M_{N,t}\|>\epsilon\sqrt N\}
\subseteq\{\max_i\mathcal R_{it}>\epsilon^2N/\bar n^2\}.
\end{equation*}
On the event on the right, at least one maximizing term appears in the sum below. Thus
\begin{equation*}
\|M_{N,t}\|^2\Indicator(\|M_{N,t}\|>\epsilon\sqrt N) \le \bar n^2\max_i\mathcal R_{it}\, \Indicator\{\max_i\mathcal R_{it}>\epsilon^2N/\bar n^2\} \le \bar n^2\sum_i\mathcal R_{it} \Indicator\{\mathcal R_{it}>\epsilon^2N/\bar n^2\}.
\end{equation*}
Iterated expectation and $\sum_t n_t=N$ give
\begin{align*}
\Expectation\left[\frac1N\sum_t\Expectation\left\{\|M_{N,t}\|^2
\Indicator(\|M_{N,t}\|>\epsilon\sqrt N)\mid\mathcal H_{t-1}\right\}\right]
\le&\bar n^2\Expectation\left[\mathcal R\Indicator\{\mathcal R>\epsilon^2N/\bar n^2\}\right]\longrightarrow0.
\end{align*}
The right side tends to zero by dominated convergence with integrable envelope $\mathcal R$. Markov's inequality therefore makes the nonnegative conditional Lindeberg sum converge to zero in probability, as required.
For a fixed vector $\bm v$, the bound $|\bm v^\top M_{N,t}|\le\|\bm v\|\|M_{N,t}\|$ transfers this condition to the scalar array $\bm v^\top M_{N,t}$.

Put $\sigma_{\bm v}^2=\bm v^\top\boldsymbol V(\bm e^*)\bm v$. If $\sigma_{\bm v}^2>0$, the normalized increments $\bm v^\top M_{N,t}/(\sqrt N\sigma_{\bm v})$ are adapted and conditionally centered. The covariance calculation gives predictable variance tending to one, and the preceding bound gives conditional Lindeberg. The scalar martingale-array CLT therefore yields\footnote{See P. Major, \href{https://www.renyi.hu/~major/probability/martingale.pdf}{\emph{Central limit theorems for martingales}}, the martingale difference array theorem on p.~3, with its proof in Section~2.}
\begin{align*}
\frac1{\sqrt N}\sum_t\bm v^\top M_{N,t}
&\xrightarrow{d}\mathcal N(0,\sigma_{\bm v}^2).
\end{align*}

When $\sigma_{\bm v}^2=0$, normalization by $\sigma_{\bm v}$ is unavailable. Instead, we show that the projected sum converges to zero in mean square. Martingale orthogonality and Eq.~\eqref{eq:stage-conditional-covariance} leave only the allocation-error contribution,
\begin{equation*}
\Expectation\left|\frac1{\sqrt N}\sum_t\bm v^\top M_{N,t}\right|^2 \le \frac{C_0}{N}\sum_{t,j,d}n_t\Expectation|\widehat e_{t,j,d}-e_{j,d}^*| \le C_0\sum_{j,d}\left\{\frac1N\sum_t n_t\Expectation|\widehat e_{t,j,d}-e_{j,d}^*|^2\right\}^{1/2}\longrightarrow0.
\end{equation*}
The second inequality is weighted Cauchy--Schwarz, and Eq.~\eqref{eq:average-squared-allocation-error} gives the limit. Chebyshev's inequality then yields $N^{-1/2}\sum_t\bm v^\top M_{N,t}\to_p0$.

Thus every scalar projection has its corresponding normal limit, including projections with zero variance. Cram\'er--Wold and Slutsky's theorem applied to Eq.~\eqref{eq:fact-linear-representation} give the vector limit $\sqrt N(\widehat{\boldsymbol\mu}-\boldsymbol\mu)\xrightarrow{d}\mathcal N\{0,\boldsymbol V(\bm e^*)\}$. 

\subsection{Consistent variance estimation}
\label{ssec:covariance-contrasts}

The covariance estimator is consistent because each of its three components estimates the corresponding term in the limiting covariance. Recalling Eq.~\textup{(22)},
\begin{equation*}
N\widehat{\var}(\widehat{\boldsymbol\mu}) =\sum_j\widehat p_j\Bigg[ \operatorname{diag}\left\{\frac{\widehat S_{T,j,d}^2}{\widehat\pi_{T,j,d}}\right\}_{d=1}^K +\widehat{\boldsymbol\beta}_{T,j}^\top\widehat\Sigma_{T,W,j}\widehat{\boldsymbol\beta}_{T,j} +(\widehat{\boldsymbol\alpha}_{T,j}-\widehat{\boldsymbol\mu})(\widehat{\boldsymbol\alpha}_{T,j}-\widehat{\boldsymbol\mu})^\top\Bigg].
\end{equation*}
Lemma~\ref{lem:coefficient-consistency} and Eq.~\eqref{eq:terminal-realized-proportions} give the limits of the three components,
\begin{align*}
\frac{\widehat S_{T,j,d}^2}{\widehat\pi_{T,j,d}}
&\to_p\frac{S_{j,d}^2}{e_{j,d}^*},\\*
\widehat{\boldsymbol\beta}_{T,j}^\top\widehat\Sigma_{T,W,j}\widehat{\boldsymbol\beta}_{T,j}
&\to_p(\boldsymbol\beta_j^*)^\top\Sigma_{W,j}\boldsymbol\beta_j^*,\\*
(\widehat{\boldsymbol\alpha}_{T,j}-\widehat{\boldsymbol\mu})(\widehat{\boldsymbol\alpha}_{T,j}-\widehat{\boldsymbol\mu})^\top
&\to_p(\boldsymbol\mu_j-\boldsymbol\mu)(\boldsymbol\mu_j-\boldsymbol\mu)^\top.
\end{align*}
The first limit uses $e_{j,d}^*\ge\delta>0$ to justify division. The other two follow by continuity of matrix products. Using covariance divisor $N_{T,j}-1$ instead of $N_{T,j}$ multiplies that estimate by $N_{T,j}/(N_{T,j}-1)\to_p1$.

These limits hold jointly with $\widehat p_j\to_p p_j$. Summing over the fixed number of strata therefore gives
\begin{align}
N\widehat{\var}(\widehat{\boldsymbol\mu})
&\to_p\boldsymbol V(\bm e^*).
\label{eq:variance-consistency}
\end{align}

\Needspace{7\baselineskip}
\begin{samepage}
\begingroup\interlinepenalty=10000
For the target estimand $\tau=\psi(\boldsymbol\mu)$, differentiability transfers the vector limit to $\psi(\widehat{\boldsymbol\mu})$. The vector normal limit gives $\widehat{\boldsymbol\mu}\to_p\boldsymbol\mu$ and $\sqrt N\|\widehat{\boldsymbol\mu}-\boldsymbol\mu\|=O_p(1)$. Differentiability therefore implies
\par\endgroup
\begin{equation*}
\sqrt N\left|\psi(\widehat{\boldsymbol\mu})-\psi(\boldsymbol\mu) -\bm\xi^\top(\widehat{\boldsymbol\mu}-\boldsymbol\mu)\right| = \sqrt N\|\widehat{\boldsymbol\mu}-\boldsymbol\mu\|\,o_p(1) =O_p(1)o_p(1)=o_p(1).
\end{equation*}
\end{samepage}
Combining this remainder bound with the vector normal limit gives
\begin{align*}
\sqrt N\{\psi(\widehat{\boldsymbol\mu})-\psi(\boldsymbol\mu)\}
=&\bm\xi^\top\sqrt N(\widehat{\boldsymbol\mu}-\boldsymbol\mu)+o_p(1)
\xrightarrow{d}\mathcal N\{0,\bm\xi^\top\boldsymbol V(\bm e^*)\bm\xi\}.
\end{align*}

The delta-method variance estimator for $\widehat\tau$ uses the estimated gradient in the corresponding quadratic form. Gradient consistency and Eq.~\eqref{eq:variance-consistency} give
\begin{equation*}
N\widehat{\var}(\widehat\tau)
= \nabla \psi(\widehat{\boldsymbol\mu})^\top
\{N\widehat{\var}(\widehat{\boldsymbol\mu})\}
\nabla \psi(\widehat{\boldsymbol\mu}) \to_p\bm\xi^\top\boldsymbol V(\bm e^*)\bm\xi.
\end{equation*}
These limits also hold when the asymptotic variance is zero. For the standardized estimator, assume $\bm\xi^\top\boldsymbol V(\bm e^*)\bm\xi>0$. Then $\widehat{\var}(\widehat\tau)>0$ with probability tending to one, and Slutsky's theorem gives
\begin{align*}
\frac{\widehat\tau-\psi(\boldsymbol\mu)}{\sqrt{\widehat{\var}(\widehat\tau)}}
&\xrightarrow{d}\mathcal N(0,1).
\end{align*}
\begingroup\emergencystretch=2em
Consequently the usual normal-quantile interval has nominal asymptotic coverage. When $\bm\xi^\top\boldsymbol V(\bm e^*)\bm\xi=0$, the limits of $\sqrt N\{\psi(\widehat{\boldsymbol\mu})-\psi(\boldsymbol\mu)\}$ and $N\widehat{\var}(\widehat\tau)$ alone do not justify the normal limit for the standardized estimator.
\par\endgroup

For $\mathtt{DM}$, take the cell intercept $\bar Y_{T,j,d}$ and residual $r_d^*=Y(d)-\mu_{j,d}$, and omit adjustment terms. Lemma~\ref{lem:adaptive-lln}, the martingale calculation, and the same plug-in argument give $\boldsymbol V^{\mathtt{DM}}(\bm e^*)$ without an adjustment rank condition.

For the two-arm ATE with arms labeled $0,1$, the vector $(-1,1)^\top$ takes the difference of the two columns of $\boldsymbol\beta_j^*$ and of the two components of $\boldsymbol\mu_j-\boldsymbol\mu$. Using $\gamma_j^*=\beta_{j,1}^*-\beta_{j,0}^*$ and $e_{j,0}^*=1-e_{j,1}^*$ gives
\begin{align*}
(-1,1)\boldsymbol V(\bm e^*)(-1,1)^\top
=&\sum_jp_j\left[
\frac{S_{j,1}^2}{e_{j,1}^*}+\frac{S_{j,0}^2}{1-e_{j,1}^*}
+\gamma_j^{*\top}\Sigma_{W,j}\gamma_j^*
+(\tau_j-\tau)^2\right].
\end{align*}
This is Eq.~\textup{(7)} with $e_j=e_{j,1}^*$. Applying the same calculation to the sample covariance in Eq.~\textup{(22)}, with the fitted coefficient differences in Eq.~\eqref{eq:exact-twoarm-reparameterization}, recovers Eq.~\textup{(15)}.
\end{proof}

\section{Efficiency and welfare gains}
\label{ssec:comparison-proofs}

This section proves Theorems~3 and~4 by applying the covariance comparison in Lemma~\ref{lem:projection-comparison}. At a common allocation, a smaller covariance gives a smaller variance for the target estimand. Minimizing this variance yields the efficiency comparison, while the corresponding expansion of the precision-constrained feasible set yields the welfare comparison. Assumptions~1--3, including rank conditions, apply to each implementation separately. We restore procedure superscripts for these comparisons.

Nested adjustment spaces give the structural orderings~\eqref{eq:nested-efficiency-orders} relative to $\mathtt{REG}$ and $\mathtt{DM}$. The spaces for $\mathtt{ZS}$, LEAP with few-shot learning, and LEAP with RAG need not be nested. Even at $\lambda=-1$, RAG retains external context, so its population mean predictions need not coincide with those of few-shot learning. With $\Gamma_j=H_j^{\mathsf Q}-H_j^{\mathsf P}$ as in Lemma~\ref{lem:projection-comparison}, marginal residual-variance reductions $S_{j,d}^{2,\mathsf P}-S_{j,d}^{2,\mathsf Q}\ge0$ give only $(\Gamma_j)_{dd}\ge0$, which does not imply $\Gamma_j\succeq0$. The additional condition in Eq.~\textup{(28)} requires
\begin{align*}
H_j^{\mathtt{LEAP}_r}\succeq H_j^{\mathtt{LEAP}_f}\succeq H_j^{\mathtt{ZS}},
\quad j=1,\ldots,J.
\end{align*}
It supplies the full covariance order needed to compare these three procedures.

\subsection{Efficiency gains}
\label{ssec:efficiency-proof}

\begin{proof}[Proof of Theorem~3]
We first compare variances at the same allocation, then minimize over the common allocation set. This separates improvement from the adjustment from improvement due to allocation. Taking quadratic forms with the common gradient $\bm\xi$ in the structural projection inequalities~\eqref{eq:nested-efficiency-orders} gives the first chain of Theorem~3 for every admissible allocation.

Under condition~\textup{(28)}, apply Lemma~\ref{lem:projection-comparison} first with $(\mathsf P,\mathsf Q)=(\mathtt{ZS},\mathtt{LEAP}_f)$ and then with $(\mathsf P,\mathsf Q)=(\mathtt{LEAP}_f,\mathtt{LEAP}_r)$. This gives
\begin{align}
\mathcal V^{\mathtt{LEAP}_r}(\bm e)
\le&\mathcal V^{\mathtt{LEAP}_f}(\bm e)
\le\mathcal V^{\mathtt{ZS}}(\bm e),
\quad \bm e\in\mathcal E_{\delta,K}.
\label{eq:fs-variance-dominance}
\end{align}
Every variance criterion $\mathcal V^{\mathsf P}$ is continuous on the compact allocation set $\mathcal E_{\delta,K}$, so population minimizers $\bm e^{\mathsf P,\mathrm I}\in\operatorname*{arg\,min}_{\bm e\in\mathcal E_{\delta,K}}\mathcal V^{\mathsf P}(\bm e)$ exist. For $K=2$, these are the minimizers in Eq.~\textup{(6)}. For either ordered pair $(\mathsf P,\mathsf Q)$ above, optimality of $\bm e^{\mathsf Q,\mathrm I}$ and fixed-allocation dominance $\mathcal V^{\mathsf Q}\le\mathcal V^{\mathsf P}$ give
\begin{align*}
\mathcal V^{\mathsf Q}(\bm e^{\mathsf Q,\mathrm I})
=&\min_{\bm e\in\mathcal E_{\delta,K}}\mathcal V^{\mathsf Q}(\bm e)
\le\mathcal V^{\mathsf Q}(\bm e^{\mathsf P,\mathrm I})
\le\mathcal V^{\mathsf P}(\bm e^{\mathsf P,\mathrm I}).
\end{align*}
This step does not require unique minimizers.

These optimized orders also identify the four gains in Eq.~\textup{(29)}. The structural comparison between $\mathtt{REG}$ and $\mathtt{ZS}$ applies at $\bm e^{\mathtt{REG},\mathrm I}$, and minimizing the $\mathtt{ZS}$ variance can only reduce it further. Combining these two comparisons with the optimized few-shot and RAG orders gives the second chain of Theorem~3,
\begin{align*}
\mathcal V^{\mathtt{LEAP}_r}(\bm e^{\mathtt{LEAP}_r,\mathrm I})
\le&\mathcal V^{\mathtt{LEAP}_f}(\bm e^{\mathtt{LEAP}_f,\mathrm I})
\le\mathcal V^{\mathtt{ZS}}(\bm e^{\mathtt{ZS},\mathrm I})
\le\mathcal V^{\mathtt{ZS}}(\bm e^{\mathtt{REG},\mathrm I})
\le\mathcal V^{\mathtt{REG}}(\bm e^{\mathtt{REG},\mathrm I}).
\end{align*}
Reading this chain from right to left gives the LLM-enhanced, design-enhanced, few-shot-enhanced, and RAG-enhanced efficiency gains, respectively. Each difference is nonnegative. Adding the consecutive differences cancels the intermediate values and leaves $\mathcal V^{\mathtt{REG}}(\bm e^{\mathtt{REG},\mathrm I})-\mathcal V^{\mathtt{LEAP}_r}(\bm e^{\mathtt{LEAP}_r,\mathrm I})$, proving the decomposition.

\end{proof}

\subsection{Welfare gains}
\label{ssec:welfare-proof}

\begin{proof}[Proof of Theorem~4]
A smaller variance permits at least the same allocations under a common precision budget. Since all procedures minimize the same unfavorable-outcome loss, this inclusion of feasible sets yields the welfare comparison. Fix a population budget $C$ for which $\mathcal E^{\mathtt{REG},\mathrm{II}}(C)$ is nonempty. For any $\bm e$ in this set, the structural variance order gives
\begin{align*}
\mathcal V^{\mathsf P}(\bm e)\le\mathcal V^{\mathtt{REG}}(\bm e)\le C,
\qquad\mathsf P\in\{\mathtt{ZS},\mathtt{LEAP}_f,\mathtt{LEAP}_r\}.
\end{align*}
Thus every $\mathtt{REG}$-feasible allocation is also feasible for these procedures, proving
\begin{align*}
\mathcal E^{\mathtt{REG},\mathrm{II}}(C)
\subseteq&\mathcal E^{\mathsf P,\mathrm{II}}(C),
\qquad \mathsf P\in\{\mathtt{ZS},\mathtt{LEAP}_f,\mathtt{LEAP}_r\}.
\end{align*}
Continuity of $\mathcal V^{\mathsf P}$ makes each feasible set closed in the compact set $\mathcal E_{\delta,K}$, and the inclusions ensure that it is nonempty. The common continuous loss therefore attains its minimum on each set, and set inclusion gives
\begin{align*}
\min_{\bm e\in\mathcal E^{\mathsf P,\mathrm{II}}(C)}\mathcal L^{\mathsf F}(\bm e)
\le&\min_{\bm e\in\mathcal E^{\mathtt{REG},\mathrm{II}}(C)}\mathcal L^{\mathsf F}(\bm e).
\end{align*}

Under Eq.~\textup{(28)}, Eq.~\eqref{eq:fs-variance-dominance} gives the complete chain
\begin{align*}
\mathcal E^{\mathtt{REG},\mathrm{II}}(C)
&\subseteq\mathcal E^{\mathtt{ZS},\mathrm{II}}(C)
\subseteq\mathcal E^{\mathtt{LEAP}_f,\mathrm{II}}(C)
\subseteq\mathcal E^{\mathtt{LEAP}_r,\mathrm{II}}(C).
\end{align*}
Minimizing the same loss over these sets yields
\begin{align}
\min_{\bm e\in\mathcal E^{\mathtt{LEAP}_r,\mathrm{II}}(C)}\mathcal L^{\mathsf F}(\bm e)
\le&\min_{\bm e\in\mathcal E^{\mathtt{LEAP}_f,\mathrm{II}}(C)}\mathcal L^{\mathsf F}(\bm e)
\nonumber\\
\le&\min_{\bm e\in\mathcal E^{\mathtt{ZS},\mathrm{II}}(C)}\mathcal L^{\mathsf F}(\bm e)
\le\min_{\bm e\in\mathcal E^{\mathtt{REG},\mathrm{II}}(C)}\mathcal L^{\mathsf F}(\bm e).
\label{eq:welfare-value-order}
\end{align}
The three consecutive differences in Eq.~\eqref{eq:welfare-value-order} are nonnegative. Adding them cancels the intermediate minima, leaving the total risk reduction from $\mathtt{REG}$ to $\mathtt{LEAP}_r$ in Eq.~\textup{(30)}. These differences are the design-enhanced, few-shot-enhanced, and RAG-enhanced welfare gains. The separate LLM-enhanced precision gain is not added on the welfare scale.

This comparison uses set inclusion and attainment of the minima. It requires neither unique optimizers nor the strict feasibility used to prove allocation consistency in Theorem~1.

The comparisons above use a common population budget $C$. For the $\mathtt{REG}$-relative choice $C=(1+\kappa)\min_{\bm e\in\mathcal E_{\delta,K}}\mathcal V^{\mathtt{REG}}(\bm e)$, Eq.~\eqref{eq:uniform-reg-benchmark} shows that the empirical budgets $C_{t,g}$ converge to $C$. They may differ at finite sample sizes because they are computed on different adaptive histories.
\end{proof}

\section{Additional numerical evidence}
\label{ssec:numerical-evidence}

This section gives the calculation details and additional results for the precision and welfare comparisons in Section~6. We first define the reported gains, then examine stagewise precision and unfavorable outcomes at $N=1000$, finite-sample performance at $N=500$, and sensitivity to larger stages.

\subsection{Simulation details and gain calculations}
\label{ssec:numerical-conventions}

The simulations use the BRIGHTEN-calibrated synthetic population in Section~6, with end-of-study PHQ-9 score as the outcome. Potential outcomes are generated once for each synthetic participant, and each replication samples participants without replacement from this fixed population. Thus the simulations evaluate performance in a calibrated finite population, while the theoretical results use the population sampling law in Assumption~1.

The primary setting has $R=200$ replications, $N=1000$ participants in $100$ stages of size $10$, and five initial exploration stages with equal allocation. Subsequent treatment assignment probabilities are stratified by gender and bounded in $[\delta,1-\delta]$, with $\delta=0.1$. LEAP uses Qwen3-8B with $M=3$ demonstrations and $B=5$ predictions per aggregate, with demonstration threshold $\lambda=0.99$ for RAG. The asymptotic analysis in Assumption~3(d) instead lets $B_N\to\infty$ without a relative-rate restriction.

Zero-shot and few-shot predictions use the same clinical psychologist role prompt. Of the $11$ external evidence passages, $10$ are eligible for both arms and the passage on internet-based problem-solving therapy is eligible only for treatment. Retrieval uses cosine similarity between all-MiniLM-L6-v2 sentence embeddings. The prompt includes up to two of the highest-ranked eligible passages with cosine similarity above approximately $0.3$. This fixed external-knowledge threshold is distinct from the demonstration threshold $\lambda=0.99$. If no passage exceeds it, $\mathcal K_{it}(d)=\emptyset$. For $\mathtt{LEAP}_r$, retrieved context is also used during exploration and zero-shot fallback. For the fallback using the $M$ most similar participants, demonstrations are ordered by decreasing similarity, with ties broken by arrival order.

The true ATE is the synthetic population mean of $Y(1)-Y(0)$, approximately $1.2786$. The terminal estimate in Eq.~\textup{(14)} is $\widehat\tau=\sum_j\widehat p_j\widehat\tau_j$, where each $\widehat\tau_j$ is the fitted treatment coefficient using that method's stored adjustments. Methods share participant sequences and the uniform random draws used for treatment assignment, while applying their own allocation probabilities.

The implementation uses covariance divisor $N_{t,j}-1$, residual sums of squares divided by the arm-cell count with a $10^{-8}$ floor, and arm-mean fits for cells with fewer than five observations. Observed treatment proportions used in terminal variance estimates are clipped to $[10^{-3},1-10^{-3}]$. The theory uses the unfloored residual variances and unclipped proportions.

Under the theoretical sampling law and allocation stabilization, the probability of using a small-cell fit at a growing prefix or clipping at the terminal stage tends to zero. This follows because cell counts diverge by Eq.~\eqref{eq:prefix-count-laws}, and the limiting treatment proportions lie in $[0.1,0.9]$ by Eq.~\eqref{eq:terminal-realized-proportions}. The covariance divisor is asymptotically equivalent because $N_{t,j}/(N_{t,j}-1)\to_p1$. The fixed residual-variance floor instead has limit $\max\{S_{j,d}^2,10^{-8}\}$ and preserves the theoretical limit only when $S_{j,d}^2\ge10^{-8}$.

\paragraph{Variance gains under Objective I.}
The four variance gains follow the decomposition in Eq.~\textup{(29)}, using estimated variance criteria and observed treatment proportions from the final trial data in each replication. Suppressing the replication index, write $\widehat{\bm\pi}^{h}$ for method $h$'s observed treatment proportions from Eq.~\textup{(15)}, with the terminal clipping described above. The criterion $\widehat{\mathcal V}^{g}$ is the plug-in version of Eq.~\textup{(7)} for adjustment method $g$. In this comparison, each term $\widehat{\mathcal V}^{g}(\widehat{\bm\pi}^{h})$ uses method $h$'s final trial data to estimate method $g$'s variance criterion, on the $N\widehat{\var}(\widehat\tau)$ scale.

All four percentage gains use the same positive reference variance, $\widehat{\mathcal V}^{\mathtt{REG}}(\widehat{\bm\pi}^{\mathtt{REG}})$. The LLM-enhanced, design-enhanced, few-shot-enhanced, and RAG-enhanced gains are, respectively,
\begin{align*}
\text{Layer 1}=&100\frac{\widehat{\mathcal V}^{\mathtt{REG}}(\widehat{\bm\pi}^{\mathtt{REG}})-\widehat{\mathcal V}^{\mathtt{ZS}}(\widehat{\bm\pi}^{\mathtt{REG}})}{\widehat{\mathcal V}^{\mathtt{REG}}(\widehat{\bm\pi}^{\mathtt{REG}})},\quad
\text{Layer 2}=100\frac{\widehat{\mathcal V}^{\mathtt{ZS}}(\widehat{\bm\pi}^{\mathtt{REG}})-\widehat{\mathcal V}^{\mathtt{ZS}}(\widehat{\bm\pi}^{\mathtt{ZS}})}{\widehat{\mathcal V}^{\mathtt{REG}}(\widehat{\bm\pi}^{\mathtt{REG}})},\\*
\text{Layer 3}=&100\frac{\widehat{\mathcal V}^{\mathtt{ZS}}(\widehat{\bm\pi}^{\mathtt{ZS}})-\widehat{\mathcal V}^{\mathtt{LEAP}_f}(\widehat{\bm\pi}^{\mathtt{LEAP}_f})}{\widehat{\mathcal V}^{\mathtt{REG}}(\widehat{\bm\pi}^{\mathtt{REG}})},\quad
\text{Layer 4}=100\frac{\widehat{\mathcal V}^{\mathtt{LEAP}_f}(\widehat{\bm\pi}^{\mathtt{LEAP}_f})-\widehat{\mathcal V}^{\mathtt{LEAP}_r}(\widehat{\bm\pi}^{\mathtt{LEAP}_r})}{\widehat{\mathcal V}^{\mathtt{REG}}(\widehat{\bm\pi}^{\mathtt{REG}})}.
\end{align*}
Layer~1 adds zero-shot predictions while holding the history and observed allocation proportions fixed. Layers~2--4 compare the methods on their respective adaptive histories, so these finite-sample comparisons also reflect the data collected under each allocation rule. The gains in Layers~1--4 sum to the total percentage reduction,
\begin{equation*}
100\left\{1-\frac{\widehat{\mathcal V}^{\mathtt{LEAP}_r}(\widehat{\bm\pi}^{\mathtt{LEAP}_r})}{\widehat{\mathcal V}^{\mathtt{REG}}(\widehat{\bm\pi}^{\mathtt{REG}})}\right\}.
\end{equation*}
These gains use fitted variance criteria and can differ from reductions in the empirical variance of ATE estimates across replications. The population order in Theorem~3 does not imply a nonnegative difference in every finite-sample replication.

\paragraph{Precision and welfare gains under Objective II.}
Under Objective II, an unfavorable outcome is a PHQ-9 score of at least $15$. The welfare gains follow the optimized-risk comparisons in Eq.~\textup{(30)}, using estimates from the final trial data. For each evaluation dataset, the estimated risk and common precision budget, with $\kappa=0.10$ as in the main text, are
\begin{align*}
\widehat{\mathcal L}_T^{\mathsf F}(\bm e)=&\sum_j\widehat p_j\left\{e_j\widehat\mu_{T,j,1}^{\mathsf F}+(1-e_j)\widehat\mu_{T,j,0}^{\mathsf F}\right\},\\*
C_T=&(1+\kappa)\min_{\bm e\in\mathcal E_\delta}\widehat{\mathcal V}^{\mathtt{REG}}(\bm e).
\end{align*}
The corresponding estimated feasible set for method $g$ is
\begin{equation*}
\widehat{\mathcal E}^{g,\mathrm{II}}(C_T)=\{\bm e\in\mathcal E_\delta:\widehat{\mathcal V}^{g}(\bm e)\le C_T\}.
\end{equation*}
Within each evaluation, all estimates use the same trial data, so methods share the estimated risks and precision budget while their variance criteria determine their feasible allocations. This is the terminal version of Eqs.~\textup{(10)}--\textup{(11)}. All reported terminal problems are feasible.

Layers~1--3 use the final $\mathtt{LEAP}_f$ trial data. Let $\widehat{\bm e}^{\mathtt{REG},\mathrm{II}}$ minimize $\widehat{\mathcal L}_T^{\mathsf F}(\bm e)$ over $\widehat{\mathcal E}^{\mathtt{REG},\mathrm{II}}(C_T)$. The LLM-enhanced precision gain holds this allocation fixed,
\begin{equation*}
\text{Layer 1}=100\frac{\widehat{\mathcal V}^{\mathtt{REG}}(\widehat{\bm e}^{\mathtt{REG},\mathrm{II}})-\widehat{\mathcal V}^{\mathtt{ZS}}(\widehat{\bm e}^{\mathtt{REG},\mathrm{II}})}{\widehat{\mathcal V}^{\mathtt{REG}}(\widehat{\bm e}^{\mathtt{REG},\mathrm{II}})}.
\end{equation*}
The design-enhanced and few-shot-enhanced welfare gains compare optimized risks under the common budget. With positive reference values in every replication,
\begin{align*}
\text{Layer 2}=&100\frac{\min_{\bm e\in\widehat{\mathcal E}^{\mathtt{REG},\mathrm{II}}(C_T)}\widehat{\mathcal L}_T^{\mathsf F}(\bm e)-\min_{\bm e\in\widehat{\mathcal E}^{\mathtt{ZS},\mathrm{II}}(C_T)}\widehat{\mathcal L}_T^{\mathsf F}(\bm e)}{\min_{\bm e\in\widehat{\mathcal E}^{\mathtt{REG},\mathrm{II}}(C_T)}\widehat{\mathcal L}_T^{\mathsf F}(\bm e)},\\*
\text{Layer 3}=&100\frac{\min_{\bm e\in\widehat{\mathcal E}^{\mathtt{ZS},\mathrm{II}}(C_T)}\widehat{\mathcal L}_T^{\mathsf F}(\bm e)-\min_{\bm e\in\widehat{\mathcal E}^{\mathtt{LEAP}_f,\mathrm{II}}(C_T)}\widehat{\mathcal L}_T^{\mathsf F}(\bm e)}{\min_{\bm e\in\widehat{\mathcal E}^{\mathtt{REG},\mathrm{II}}(C_T)}\widehat{\mathcal L}_T^{\mathsf F}(\bm e)}.
\end{align*}
The RAG-enhanced welfare gain compares normalized risks from the two LEAP trials, each using its own estimated risks, budget, and $\mathtt{REG}$ reference,
\begin{equation*}
\text{Layer 4}=100\left\{
\underbrace{\frac{\min_{\bm e\in\widehat{\mathcal E}^{\mathtt{LEAP}_f,\mathrm{II}}(C_T)}\widehat{\mathcal L}_T^{\mathsf F}(\bm e)}{\min_{\bm e\in\widehat{\mathcal E}^{\mathtt{REG},\mathrm{II}}(C_T)}\widehat{\mathcal L}_T^{\mathsf F}(\bm e)}}_{\text{evaluated on }\mathtt{LEAP}_f\text{ trial data}}
-\underbrace{\frac{\min_{\bm e\in\widehat{\mathcal E}^{\mathtt{LEAP}_r,\mathrm{II}}(C_T)}\widehat{\mathcal L}_T^{\mathsf F}(\bm e)}{\min_{\bm e\in\widehat{\mathcal E}^{\mathtt{REG},\mathrm{II}}(C_T)}\widehat{\mathcal L}_T^{\mathsf F}(\bm e)}}_{\text{evaluated on }\mathtt{LEAP}_r\text{ trial data}}
\right\}.
\end{equation*}
Thus the welfare gains in Layers~2--4 sum to
\begin{equation*}
100\left\{1-\frac{\min_{\bm e\in\widehat{\mathcal E}^{\mathtt{LEAP}_r,\mathrm{II}}(C_T)}\widehat{\mathcal L}_T^{\mathsf F}(\bm e)}{\min_{\bm e\in\widehat{\mathcal E}^{\mathtt{REG},\mathrm{II}}(C_T)}\widehat{\mathcal L}_T^{\mathsf F}(\bm e)}\right\},
\end{equation*}
where all quantities are evaluated using the final $\mathtt{LEAP}_r$ trial data. Layer~4 includes both demonstration and external knowledge retrieval and the resulting changes in allocations and observed data. Layer~1 measures precision at a fixed allocation and is not added to the welfare gains.

For the reported gains, ratios are calculated within each replication and then averaged over the $R$ replications. Monte Carlo standard errors (MCSEs) are the standard deviations of replication-level quantities divided by $\sqrt R$. Differences and ratios are computed before rounding.

\renewcommand{\topfraction}{0.9}
\renewcommand{\bottomfraction}{0.8}
\renewcommand{\textfraction}{0.1}
\renewcommand{\floatpagefraction}{0.75}
\setlength{\textfloatsep}{12pt plus 2pt minus 2pt}
\setlength{\floatsep}{12pt plus 2pt minus 2pt}
\setlength{\intextsep}{12pt plus 2pt minus 2pt}
\makeatletter
\setlength{\@fptop}{0pt}
\setlength{\@fpsep}{12pt}
\renewcommand{\paragraph}{\@startsection{paragraph}{4}{\z@}%
  {2ex \@plus .5ex \@minus .2ex}{-1em}{\normalfont\normalsize\bfseries}}
\makeatother

\subsection{Results at \texorpdfstring{$N=1000$}{N=1000}}
\label{ssec:primary-n1000}

The results at $N=1000$ supplement the main-text comparisons with precision trajectories, observed unfavorable-outcome rates, optimized risks, and retrieval costs. At each checkpoint, empirical variance is the sample variance of the ATE estimates across replications.

\begin{figure}[!htb]
\centering
\IfFileExists{Figures/fig_stagewise_precision_N1000.pdf}{%
\includegraphics[width=0.45\linewidth]{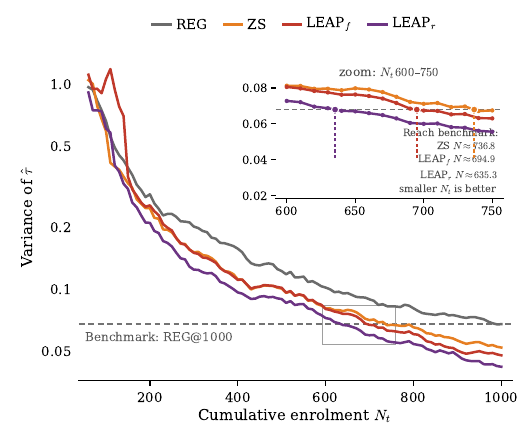}%
}{%
\fbox{\small Image omitted in single-file preview.}%
}
\caption{Stagewise empirical ATE variance under Objective I for trials with $N=1000$, $T=100$, and $n_t=10$, over $R=200$ replications. The inset compares the LLM-based methods at the terminal precision of $\mathtt{REG}$.}
\label{fig:stagewise-precision-n1000}
\end{figure}

\paragraph{Stagewise precision under Objective I.}
The LLM-based methods reach $\mathtt{REG}$'s terminal empirical variance of $0.0679$ before $N=1000$, as shown in Figure~\ref{fig:stagewise-precision-n1000}. Linear interpolation at the first downward crossing between consecutive $10$-participant checkpoints gives approximately $737$, $695$, and $635$ participants for $\mathtt{ZS}$, $\mathtt{LEAP}_f$, and $\mathtt{LEAP}_r$, respectively. These crossing points correspond to $26.3\%$, $30.5\%$, and $36.5\%$ fewer participants. The comparison describes empirical variance trajectories after exploration, with all $200$ replications retained at each checkpoint.

\paragraph{Observed unfavorable outcomes and optimized risk under Objective II.}
The observed unfavorable-outcome rate in each replication is $N^{-1}\sum_{t,i}\Indicator(Y_{it}\ge15)$, including exploration. Its mean is $0.1127$, $0.0983$, $0.0969$, and $0.0926$ for $\mathtt{REG}$, $\mathtt{ZS}$, $\mathtt{LEAP}_f$, and $\mathtt{LEAP}_r$, respectively. The paired reduction from $\mathtt{REG}$ to $\mathtt{LEAP}_r$ is $20.05$ unfavorable outcomes per $1000$ participants, with Monte Carlo standard error $0.45$. 

The terminal optimized risk is obtained by reoptimizing allocation using the risks and variance criteria estimated from the final trial data, as defined in Section~\ref{ssec:numerical-conventions}. Its mean is $96.1932$ and $90.7770$ per $1000$ participants for $\mathtt{LEAP}_f$ and $\mathtt{LEAP}_r$, respectively, with a paired difference of $5.42$ and Monte Carlo standard error $0.21$. The observed rate above averages outcomes under all allocations used during the trial.

\paragraph{Retrieval cost.}
Adding external knowledge to demonstration retrieval requires an average of $205{,}052$ additional input tokens per trial at $N=1000$, pooled over the $200$ replications under each objective. The token count includes retrieved context in calls made during exploration, demonstration-based prediction, and fallback. Counts use the Qwen3-8B tokenizer on the full chat-formatted input. Retrieval also requires similarity calculations for participant examples and external knowledge.

\subsection{Results at \texorpdfstring{$N=500$}{N=500}}
\label{ssec:smaller-sample-n500}

The $N=500$ analysis examines estimation precision, welfare gains, and confidence interval coverage with fewer trial participants. It uses the first $50$ stages of the $N=1000$ trials, including the same initial $50$ exploration participants. All other settings for the four adjusted methods are unchanged. Estimates, variance criteria, precision budgets, and optimized risks are recomputed from the $500$ accumulated records in each replication.

Empirical SD is the standard deviation of ATE estimates across replications. Average SE is the mean estimated standard error. Coverage is the proportion of nominal $95\%$ confidence intervals containing the true ATE.

\paragraph{Operating characteristics.}
At $N=500$, all three LLM-based methods have lower empirical SDs than $\mathtt{REG}$ under Objective I, with $\mathtt{LEAP}_r$ having the smallest (Table~\ref{tab:operating-n500}). Absolute biases are below $0.04$ under Objective I and $0.07$ under Objective II. Coverage ranges from $93.5\%$ to $95.0\%$ under Objective I and from $90.5\%$ to $94.5\%$ under Objective II. In the latter setting, empirical SDs exceed average SEs by approximately $5\%$--$11\%$, indicating some underestimation of sampling variability at $N=500$. The Monte Carlo standard errors of the reported coverage estimates range from $1.5$ to $2.1$ percentage points.

\begin{table}[!htb]
\centering
\caption{Finite-sample performance of the four adjusted estimators at $N=500$, $T=50$, and $n_t=10$, over $R=200$ replications. SD denotes empirical standard deviation, SE denotes estimated standard error, and coverage is for nominal $95\%$ confidence intervals.}
\label{tab:operating-n500}
\begin{tabular}{lccccc}
\toprule
Method & $|\mathrm{Bias}|$ & Empirical SD & Average SE & SD/SE & Coverage \\
\midrule
\multicolumn{6}{l}{\textit{Objective I (statistical efficiency)}} \\
$\mathtt{REG}$ & 0.0391 & 0.3513 & 0.3484 & 1.0083 & 0.9500 \\
$\mathtt{ZS}$ & 0.0367 & 0.3183 & 0.3063 & 1.0391 & 0.9350 \\
$\mathtt{LEAP}_f$ & 0.0233 & 0.3198 & 0.2997 & 1.0672 & 0.9400 \\
$\mathtt{LEAP}_r$ & 0.0277 & 0.3001 & 0.2871 & 1.0455 & 0.9400 \\
\midrule
\multicolumn{6}{l}{\textit{Objective II (participant welfare)}} \\
$\mathtt{REG}$ & 0.0648 & 0.3841 & 0.3646 & 1.0536 & 0.9300 \\
$\mathtt{ZS}$ & 0.0664 & 0.4035 & 0.3634 & 1.1104 & 0.9050 \\
$\mathtt{LEAP}_f$ & 0.0632 & 0.3912 & 0.3609 & 1.0841 & 0.9450 \\
$\mathtt{LEAP}_r$ & 0.0696 & 0.3967 & 0.3574 & 1.1098 & 0.9200 \\
\bottomrule
\end{tabular}
\end{table}

\begin{figure}[!htb]
\centering
\IfFileExists{Figures/fig_layer_gains_N500.pdf}{%
\includegraphics[width=0.45\linewidth]{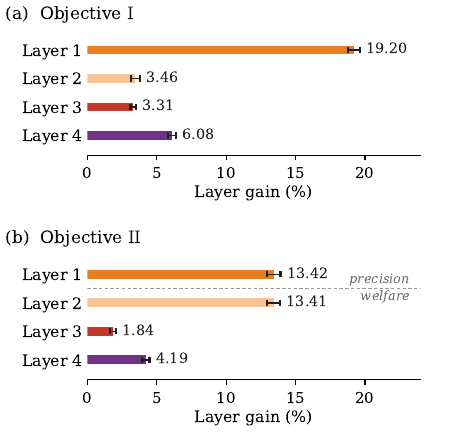}%
}{%
\fbox{\small Image omitted in single-file preview.}%
}
\caption{Four-layer gains at $N=500$. (a) Efficiency gains under Objective I. (b) Layer~1 precision gain and Layers~2--4 welfare gains under Objective II. Gains are percentages of the corresponding $\mathtt{REG}$ variance or unfavorable-outcome risk defined in Section~\ref{ssec:numerical-conventions}. Bars show means $\pm1.96$ Monte Carlo standard errors over $R=200$ replications.}
\label{fig:layer-gains-n500}
\end{figure}

\paragraph{Layer gains.}
All four layers have positive mean gains in Figure~\ref{fig:layer-gains-n500}. Under Objective I, the total variance reductions relative to $\mathtt{REG}$ are $25.97\%$ for $\mathtt{LEAP}_f$ and $32.05\%$ for $\mathtt{LEAP}_r$. Under Objective II, Layer~1 provides a $13.42\%$ precision gain, while the welfare gains are $15.25\%$ for $\mathtt{LEAP}_f$ and $19.44\%$ for $\mathtt{LEAP}_r$. These gains use the fitted criteria and normalization in Section~\ref{ssec:numerical-conventions}. In particular, a positive mean few-shot gain need not imply a lower empirical SD than $\mathtt{ZS}$ in Table~\ref{tab:operating-n500}.

\begin{figure}[!htb]
\centering
\IfFileExists{Figures/fig_stagewise_precision_N500.pdf}{%
\includegraphics[width=0.45\linewidth]{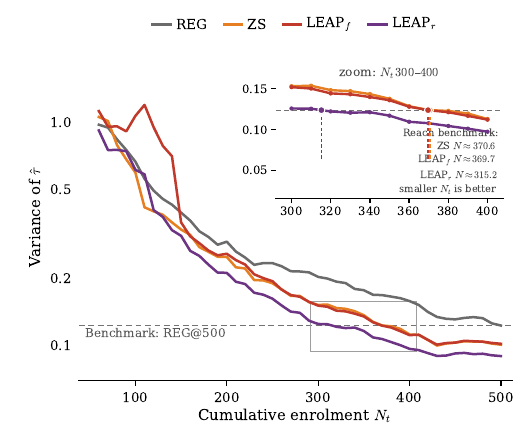}%
}{%
\fbox{\small Image omitted in single-file preview.}%
}
\caption{Stagewise empirical ATE variance under Objective I for trials with $N=500$, $T=50$, and $n_t=10$, over $R=200$ replications. The main panel uses a logarithmic vertical axis. The inset compares the LLM-based methods at the terminal precision of $\mathtt{REG}$.}
\label{fig:stagewise-precision}
\end{figure}

\begingroup\interlinepenalty=10000
\paragraph{Residual variances.}
As in Figure~3, the stratum-weighted residual variance $\sum_j\hat p_j\hat S_{T,j,d}^{2,\mathsf P}$ describes the outcome variation remaining after method $\mathsf P$'s final regression under Objective I. Across $\mathtt{REG}$, $\mathtt{ZS}$, $\mathtt{LEAP}_f$, and $\mathtt{LEAP}_r$, mean residual variances decrease from $7.84$ to $2.96$, $2.59$, and $2.16$ in control and from $22.03$ to $21.27$, $20.96$, and $19.90$ in treatment. These reductions help explain the precision gains because residual variances enter the ATE estimator's asymptotic variance.
\par\endgroup
\paragraph{Stagewise precision under Objective I.}
In Figure~\ref{fig:stagewise-precision}, $\mathtt{ZS}$, $\mathtt{LEAP}_f$, and $\mathtt{LEAP}_r$ reach $\mathtt{REG}$'s terminal empirical variance at approximately $371$, $370$, and $315$ participants, respectively. Using the unrounded crossing points, these correspond to $25.88\%$, $26.07\%$, and $36.95\%$ fewer participants than $500$. The comparison uses empirical variance across replications, rather than the variance estimates used in the layer decomposition. Early-stage estimates are more variable, including the $\mathtt{LEAP}_f$ peak at $N_t=100$. All $200$ replications are retained at every checkpoint.

\begingroup\interlinepenalty=10000
\paragraph{Allocations and cell counts.}
Mean observed treatment proportions are lower under Objective II than Objective I in both strata for every method (Table~\ref{tab:allocation-cells-n500}). Each applicable safeguard for unavailable estimates or an empty estimated feasible set was used in fewer than $1\%$ of the $9000$ post-exploration updates per method and objective.
\par\endgroup

\begin{table}[!htb]
\centering
\caption{Allocation and cell counts at $N=500$, $T=50$, and $n_t=10$, over $R=200$ replications. Allocation entries are mean observed treatment proportions within strata. The last two columns give the mean and minimum male treatment-cell counts under Objective II.}
\label{tab:allocation-cells-n500}
\begin{tabular}{lcccccc}
\toprule
& \multicolumn{2}{c}{Objective I} & \multicolumn{2}{c}{Objective II} & \multicolumn{2}{c}{Male treatment count} \\
Method & Female & Male & Female & Male & Mean & Minimum \\
\midrule
$\mathtt{REG}$ & 0.6142 & 0.6103 & 0.4717 & 0.4426 & 54.7250 & 24 \\
$\mathtt{ZS}$ & 0.7047 & 0.7154 & 0.3973 & 0.3539 & 43.7250 & 13 \\
$\mathtt{LEAP}_f$ & 0.7120 & 0.7175 & 0.3918 & 0.3535 & 43.6350 & 12 \\
$\mathtt{LEAP}_r$ & 0.7229 & 0.7274 & 0.3735 & 0.3369 & 41.5950 & 11 \\
\bottomrule
\end{tabular}
\end{table}

\subsection{Larger stages at \texorpdfstring{$N=500$}{N=500}}
\label{ssec:coarse-n500}

The stage-size analysis examines whether the gains persist with fewer allocation updates at fixed $N=500$. The coarser setting uses $T=25$ stages of size $n_t=20$. The outcome models, prediction settings, knowledge base, and allocation objectives remain unchanged. Initial exploration uses three stages with $60$ participants, compared with five stages and $50$ participants in the $T=50$ setting.

Each mean layer gain changes by less than $0.3$ percentage points between these settings, as shown in Table~\ref{tab:stage-sensitivity}. The total variance reduction for $\mathtt{LEAP}_r$ is $31.72\%$ in the coarser setting, compared with $32.05\%$ in the finer setting. The corresponding welfare gains are $19.23\%$ and $19.44\%$. The positive gains therefore persist in this setting, with both larger stages and more exploration participants.

\begin{table}[!htb]
\centering
\caption{Mean layer gains at $N=500$ over $R=200$ replications. Entries are percentages, and the final column gives paired coarser-minus-finer differences in percentage points with Monte Carlo standard errors. Under Objective II, Layer~1 measures precision, while Layers~2--4 measure welfare. Exploration includes $50$ participants in the finer setting and $60$ in the coarser setting.}
\label{tab:stage-sensitivity}
\begin{tabular}{lccc}
\toprule
& $T=50,\ n_t=10$ & $T=25,\ n_t=20$ & Difference (MCSE) \\
\midrule
\multicolumn{4}{l}{\textit{Objective I}} \\
Layer 1 & 19.2002 & 19.0407 & $-0.1595$ (0.0283) \\
Layer 2 & 3.4629 & 3.5149 & $+0.0520$ (0.0538) \\
Layer 3 & 3.3060 & 3.2555 & $-0.0505$ (0.0935) \\
Layer 4 & 6.0826 & 5.9083 & $-0.1743$ (0.1117) \\
\midrule
\multicolumn{4}{l}{\textit{Objective II}} \\
Layer 1 & 13.4197 & 13.4838 & $+0.0641$ (0.0654) \\
Layer 2 & 13.4074 & 13.4745 & $+0.0671$ (0.0659) \\
Layer 3 & 1.8442 & 1.8266 & $-0.0176$ (0.0769) \\
Layer 4 & 4.1895 & 3.9241 & $-0.2654$ (0.1220) \\
\bottomrule
\end{tabular}
\end{table}